\pdfoutput=1
\documentclass[aps,pra,reprint,superscriptaddress,floatfix,amsmath,amssymb]{revtex4-2}
\usepackage[T1]{fontenc}
\usepackage{lmodern}
\usepackage{mathtools}
\usepackage{tikz}
\usepackage{xcolor}
\usetikzlibrary{arrows.meta}
\usepackage[colorlinks=true,allcolors=blue!42!black,bookmarksnumbered=true]{hyperref}
\hypersetup{pdftitle={Cubic and almost-linear light cones in lattice phi-four systems}}
\definecolor{coneBlue}{HTML}{235977}
\definecolor{coneRed}{HTML}{A54723}
\definecolor{ink}{HTML}{283238}
\definecolor{gridgrey}{HTML}{D2D9DB}
\newcommand{\tr}{\operatorname{tr}}
\newcommand{\ii}{\mathrm i}
\newcommand{\polylog}{\operatorname{polylog}}
\allowdisplaybreaks[2]
\usepackage{orcidlink}

\newtheorem{theorem}{Theorem}
\newtheorem{corollary}{Corollary}
\newtheorem{lemma}{Lemma}
\begin{document}
\title{Polynomial and almost-linear light cones in lattice \texorpdfstring{$\phi^4$}{phi-four} systems}
\newcommand{\rqc}{Analytical Quantum Complexity RIKEN Hakubi Research Team, RIKEN Center for Quantum Computing (RQC), Wako, Saitama 351-0198, Japan}
\author{Cheng Shang\,\orcidlink{0000-0001-8393-2329}}
\email[Contact author: ]{cheng.shang@riken.jp}
\affiliation{\rqc}
\author{Donghoon Kim\,\orcidlink{0009-0002-8358-5253}}
\email[Contact author: ]{donghoon.kim@riken.jp}
\affiliation{\rqc}
\author{Tomotaka Kuwahara\,\orcidlink{0000-0002-1612-3940}}
\email[Contact author: ]{tomotaka.kuwahara@riken.jp}
\affiliation{\rqc}
\affiliation{RIKEN Pioneering Research Institute (PRI), Wako, Saitama 351-0198, Japan}

\begin{abstract}
In this work, we investigate how fast local perturbations propagate in lattice $\phi^4$ systems. Both the onsite energy and the intersite coupling $\phi_i\phi_j$ are unbounded, so the standard Lieb-Robinson argument does not apply. Unlike in Bose-Hubbard-type models, the boson number cannot be used instead, because the quartic onsite term changes the harmonic occupation even of an isolated oscillator. We focus on initial states in which a large onsite energy is unlikely: the $s$th moment of every onsite energy is at most $(Bs^\kappa)^s$ for all integers $s\ge1$, with fixed $B$ and $\kappa$. Under this condition, we prove that a time-evolved local displacement operator is approximated by its evolution under the Hamiltonian restricted to a region of radius $O(t^3)$ at a fixed error. For stationary states with $\kappa=4$, including ground states without any assumption of a uniform spectral gap, the radius improves to the almost-linear form $O(t\log^2(t/\epsilon))$ at an error $\epsilon$. To prove these results, we track the onsite energy instead of the boson number. The energy current through a bond contains one momentum and one neighboring field, which scale as the $1/2$ and $1/4$ powers of the onsite energy, and these exponents add up to less than one. We keep this counting at every moment order by commuting the field and the momentum through powers of the onsite energy one at a time. As an application, we give a digital quantum simulation algorithm whose gate count is quasilinear in the system size and polylogarithmic in the inverse precision, for a supplied encoded initial state. The results extend to real onsite polynomials of arbitrary fixed even degree $2M\ge4$ with a uniformly positive leading coefficient.
\end{abstract}
\maketitle

\section{Introduction}
\label{sec:intro}

In nonrelativistic quantum many-body systems, the speed of information propagation is limited by the Lieb-Robinson bound~\cite{LR} (see Refs.~\cite{NSY19,CLY23} for recent overviews), which gives an effective light cone outside which the influence of a local operation rapidly decays with distance. After a quench, correlations spread inside such a light cone, as described by the quasiparticle picture~\cite{CC06}, and the spreading of correlations has been directly observed in cold atoms~\cite{Cheneau} and trapped ions~\cite{Richerme14,Jurcevic14}. As a fundamental restriction on quantum many-body dynamics, the Lieb-Robinson bound has been utilized to prove the exponential clustering of correlations in gapped ground states~\cite{HK,NS}, the area law of entanglement in one dimension~\cite{HastingsArea}, and the quasi-adiabatic continuation of quantum states~\cite{HW}. It also underlies efficient classical~\cite{Osborne} and quantum~\cite{HHKL} algorithms for the time evolution of lattice Hamiltonians, sample-efficient Hamiltonian learning~\cite{AAKS}, and the analysis of information scrambling~\cite{RS}. The standard proof of a linear light cone relies on two conditions: (i) the interactions are short-range, and (ii) the local terms are bounded~\cite{NS,BHV}. The resulting Lieb-Robinson velocity is proportional to the norm of the local interactions. When the first condition breaks down because of long-range interactions, the shape of the light cone has been largely clarified~\cite{FossFeig,Gong14,ChenLucas,Else20,KS20,Tran20,TranPRX}, and numerical studies have examined how correlations spread in this regime~\cite{HT13,Cevolani18}.

On the other hand, much less is known when the second condition breaks down, and interacting bosons are its representative example. Because an arbitrary number of bosons can clump together at one site, the onsite energy is unbounded, and the standard argument gives an infinitely large Lieb-Robinson velocity. Without interactions between the bosons, i.e., for harmonic lattices, the dynamics is linear, and a linear light cone can still be derived~\cite{CSE,NRSS}. Related bounds have been obtained for lattices of anharmonic oscillators under conditions on the potentials~\cite{Nac10,ALN10}, for Hamiltonians whose local terms have bounded commutators~\cite{PHKM10}, for spin-boson lattice models~\cite{Junemann13}, and for bosonic baths in open-system simulations~\cite{WCP15}. However, without further restrictions, Eisert and Gross constructed a one-dimensional boson system with nearest-neighbor interactions in which information propagates exponentially fast~\cite{EG}. Therefore, a Lieb-Robinson bound for interacting bosons inevitably requires a restriction on the Hamiltonian or on the initial state. Lattice $\phi^4$ theory has the same difficulty: even a single bond $J_{ij}\phi_i\phi_j$ has an infinite operator norm, and its effective strength depends on the field amplitudes reached by the state.

For interacting bosons, a well-studied restriction is the class of Bose-Hubbard-type models~\cite{FWGF89}, which typically describe cold atoms in optical lattices~\cite{Jaksch,Greiner02,BDZ08}. In these models, bosons hop between sites and interact through functions of the local boson numbers. Because the total boson number is conserved, only the hopping terms change the boson number on a site, and the number of bosons in a region can be controlled through the transport across its boundary~\cite{SHOE,FLS}. This control has led to Lieb-Robinson bounds for initial states with low boson density~\cite{KS,YL,KVS}. Lieb-Robinson bounds for Bose-Hubbard-type models have also been obtained with other techniques~\cite{FLSCMP,KL26,EL26} (see Ref.~\cite{LR26} for a review) and extended to long-range hopping~\cite{LRSZ23,LRZ25,RSK26}, dissipative dynamics~\cite{LM26}, and infinite systems~\cite{DLL25}. In addition, the quench dynamics of the Bose-Hubbard model has been extensively studied numerically~\cite{KLA07,LK08,BPCK12,NM13,Carleo14,Krutitsky14,FK18,Despres19}, where correlations have been found to spread within an effective light cone, and the spreading has also been measured in cold-atom experiments~\cite{Cheneau,Takasu20}.

However, lattice $\phi^4$ theory does not have this structure because the boson number is not conserved. In the harmonic basis, the quartic term $\phi_i^4$ changes the occupation by up to four with matrix elements of order $n^2$, and each bond $\phi_i\phi_j$ contains terms that create or annihilate a pair of quanta on its two sites. Hence, the occupation of even an isolated oscillator changes in time, and the transport argument for hopping models does not apply. Known general results do not cover the quartic potential either. The Lieb-Robinson bound of Nachtergaele \textit{et al.} for anharmonic lattices assumes an integrable derivative of the perturbing potential with additional Fourier decay~\cite{NRSS}, whereas the quartic force grows cubically. Also, the matrix elements of order $n^2$ exceed the sublinear growth treated in the Hilbert-space truncation theorem of Tong \textit{et al.}~\cite{Tong}.

Together with the Bose-Hubbard model, lattice $\phi^4$ theory is one of the most basic models of interacting bosons~\cite{Area}. Without the bonds, each site is an anharmonic oscillator, a classic problem in quantum mechanics~\cite{BW,BB}. With nearest-neighbor bonds, the model contains the lattice regularization of the scalar $\phi^4$ quantum field theory (see Sec.~\ref{sec:model-main}), which is a fundamental model of constructive and lattice field theory~\cite{GJ87} and a common target of quantum simulation~\cite{JLP,Preskill,Bauer,KlcoSavage19,Hari25}. In particular, Jordan, Lee, and Preskill used it to construct a quantum algorithm for scattering~\cite{JLP,JLP14}, and Jordan \textit{et al.} showed that this scattering problem is BQP-complete~\cite{JKLP18}. Its ground states and quench dynamics have been studied numerically with matrix product states~\cite{MHO13} and with self-consistent approximations~\cite{SC10}. Here, we fix the lattice spacing and aim to derive estimates that are uniform in the volume. At a finite energy density, the total energy grows with the number of sites, and hence a bound on the total energy does not control a particular bond. Therefore, we need local information on the state that remains available during the time evolution.

\begin{figure}[t]
\centering
\begin{tikzpicture}[x=0.94cm,y=0.187cm,font=\footnotesize,>=Stealth]
  \foreach \x/\l in {0/1,2/4,4/16,6/64}{
    \draw[gridgrey,very thin] (\x,0) -- (\x,18);
    \node[below=2pt] at (\x,0) {$\l$};
  }
  \foreach \y/\l in {0/1,6/{2^6},12/{2^{12}},18/{2^{18}}}{
    \draw[gridgrey,very thin] (0,\y) -- (6,\y);
    \node[left=2pt] at (0,\y) {$\l$};
  }
  \draw[->,ink] (0,0) -- (6.45,0) node[below=2pt] {$t$};
  \draw[->,ink] (0,0) -- (0,19.8) node[above right=-1pt] {$R$};
  \draw[coneRed,line width=1.25pt] (0,0) -- (6,18);
  \draw[coneBlue,line width=1.25pt,dash pattern=on 4pt off 1.8pt]
      plot[domain=0:6,samples=60] (\x,{\x+2*ln(1+ln(2)*\x)/ln(2)});
  \node[anchor=east,fill=white,inner sep=1.8pt,text=coneRed] at (4.99,16.3) {General $\rho$};
  \node[anchor=west,fill=white,inner sep=1.4pt,text=coneBlue] at (3.48,5.1) {Stationary $\rho$};
\end{tikzpicture}
\caption{Sufficient radius $R$ for the approximation of a local displacement operator in the quartic lattice, at a fixed accuracy and $\kappa=4$. The solid line is the cubic radius of Theorem~\ref{thm:general} for general initial states, and the dashed line is the almost-linear radius of Theorem~\ref{thm:stationary} for stationary states. Both axes are logarithmic, and the plotted functions $t^3$ and $t(1+\log t)^2$ are normalized at $t=1$.}
\label{fig:cones}
\end{figure}
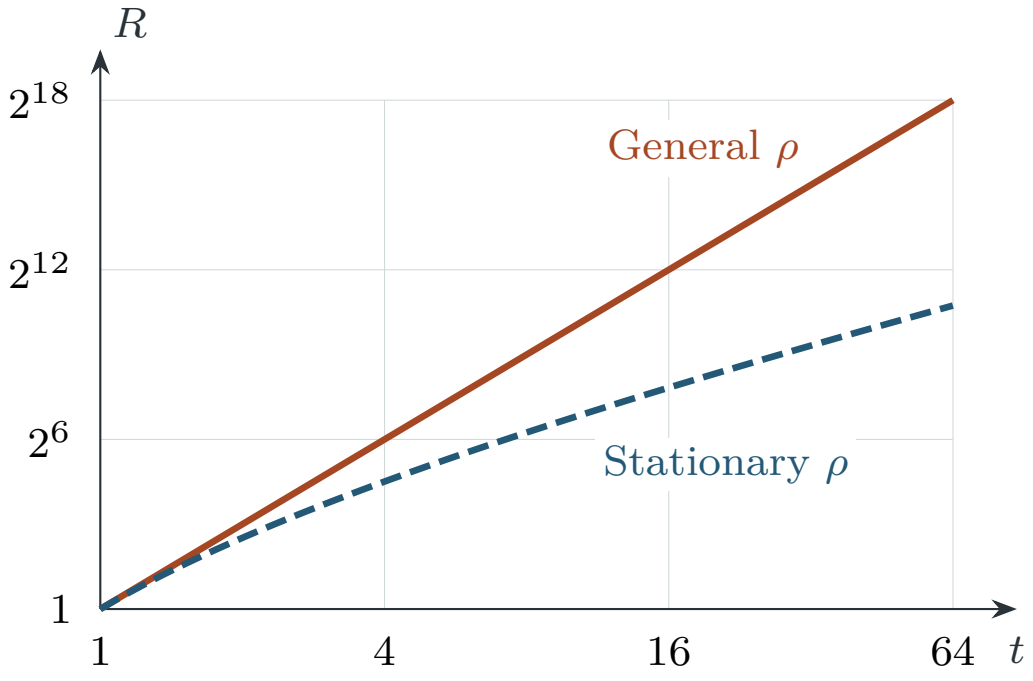

In this work, we establish Lieb-Robinson bounds for lattice $\phi^4$ systems by extending the framework developed for Bose-Hubbard-type models~\cite{KS,KVS}. The point here is that the condition on the initial state should be imposed on the onsite energy instead of the onsite boson number. In Bose-Hubbard-type models, the boson number on a site changes only through the hopping terms, and Refs.~\cite{KS,KVS} assume a low boson density in the initial state. In lattice $\phi^4$ theory, the onsite energy $h_i$ plays this role: an isolated oscillator conserves $h_i$, and only the bonds touching the site $i$ change it. Therefore, we assume that the $s$th moment of every onsite energy is at most $(Bs^\kappa)^s$ [see the condition~\eqref{eq:initial-moment}]. This condition has the same form as the low-boson-density condition of Ref.~\cite{KVS}, with the boson number replaced by the onsite energy. Note that it allows entangled initial states with an extensive total energy, and it holds for initial states with a low occupation in the harmonic basis (see Sec.~\ref{sec:harmonic-occupation}). Our main results are summarized as follows (see also Fig.~\ref{fig:cones}):

(i)\enspace
For arbitrary initial states satisfying this condition, we prove that a time-evolved local displacement operator is approximated by its evolution under the Hamiltonian restricted to a region of radius $O(t^3)$ at a fixed error (Theorem~\ref{thm:general}).

(ii)\enspace
For stationary states with $\kappa=4$, the radius is improved to $O(t\log^2(t/\epsilon))$ at an error $\epsilon$ (Theorem~\ref{thm:stationary}). At a fixed error, this is the same $t\log^2t$ growth as the light cone of Ref.~\cite{KS} for stationary states of Bose-Hubbard-type models. Ground states satisfy the condition with $\kappa=4$ without any assumption of a uniform spectral gap (Sec.~\ref{sec:applications}).

(iii)\enspace
As an application, we give a digital quantum simulation algorithm whose gate count is quasilinear in the number $N$ of sites, polynomial in the time, and polylogarithmic in the inverse precision, for a supplied encoded initial state (Sec.~\ref{sec:digital}).
These results extend to real onsite polynomials of arbitrary fixed even degree $2M\ge4$ with a uniformly positive leading coefficient (Corollary~\ref{cor:degree}).

The key point of our proof is the energy counting at a bond. Each bond contributes the energy current $\pi_i\phi_j$ to the change of $h_i$, and its two factors, i.e., a momentum at the site $i$ and a field at the neighboring site $j$, scale as $h_i^{1/2}$ and $h_j^{1/4}$, respectively. The total exponent $3/4$ is smaller than one, and hence the local energy grows at most polynomially in time. Following the high-moment strategy of Ref.~\cite{KVS}, we propagate high moments of $h_i$, which control the probability of large fields. In order to keep this counting at every moment order, we place the field and the momentum between powers of the shifted onsite energy and move them through these powers one by one using the canonical commutation relations. This gives a single operator inequality for the commutator of a bond with a power of the onsite energy [the inequality~\eqref{eq:bond-main}], from which both the polynomial growth and the spatial propagation of the moments follow (see Sec.~\ref{sec:energy-main}). The resulting moment bounds tell us how large the fields in a bond can be at a given accuracy. Then, we cut off the fields at this value and obtain bounded interactions, to which the standard Lieb-Robinson argument applies (see Sec.~\ref{sec:localization}). For stationary states, we connect short-time approximations step by step, following Ref.~\cite{KS}, and obtain the almost-linear light cone (see Sec.~\ref{sec:stationary-cone}). Finally, the same moment bounds allow us to apply the block decomposition of Haah \textit{et al.}~\cite{HHKL} to the digital simulation, as in Ref.~\cite{KVS} for Bose-Hubbard-type models.

The paper is organized as follows. In Sec.~\ref{sec:model-main}, we define the setup and state the main theorems, and we outline the proof in Sec.~\ref{sec:roadmap}. In Secs.~\ref{sec:energy-main}--\ref{sec:stationary-cone}, we prove the two light cones. In Sec.~\ref{sec:accuracy}, we estimate the error at a fixed distance, and in Sec.~\ref{sec:regional}, we bound energy moments in several regions. In Sec.~\ref{sec:applications}, we give examples of initial states and treat onsite polynomials of higher degree. Sections~\ref{sec:digital} and \ref{sec:chain-measurement} are devoted to the digital simulation. The technical details are given in the appendices.

\section{Setup and main results}
\label{sec:model-main}

\subsection{Hamiltonian}

We consider a quantum system on a finite graph with bounded degree. We denote by $\Lambda$ the set of all sites and by $d(i,j)$ the graph distance between sites $i$ and $j$. For an arbitrary subset $X\subseteq\Lambda$, we define the extended subset $X[r]$ by length $r$ as
\begin{equation}
 X[r]=\{i\in\Lambda:\min_{j\in X}d(i,j)\le r\}.
 \label{eq:neighborhood}
\end{equation}
We assume the polynomial volume growth $|\{i\}[r]|\le C_{\rm vol}(1+r)^D$, which holds for finite boxes in $\mathbb Z^D$. This assumption is used only when we sum small errors over a shell, whereas the moment estimates in Sec.~\ref{sec:energy-main} use only the strength and the range of the interactions. We denote the number of sites by $N=|\Lambda|$.

Each site carries one oscillator with the Hilbert space $L^2(\mathbb R)$, the field $\phi_i$, and the conjugate momentum $\pi_i$, which satisfy $[\phi_i,\pi_j]=\ii\delta_{ij}$ (we set $\hbar=1$). We consider the Hamiltonian on $\mathcal H_\Lambda=\bigotimes_{i\in\Lambda}L^2(\mathbb R)$ of the form
\begin{align}
 H&=\sum_{i\in\Lambda}h_i+\sum_{\{i,j\}\subset\Lambda}J_{ij}\phi_i\phi_j,\label{eq:model}\\
 h_i&=\mu_i\pi_i^2+V_i(\phi_i)+c_i,\quad
 V_i(q)=\lambda_{i,2}q^4+\lambda_{i,1}q^2,
 \label{eq:quartic}
\end{align}
where each unordered bond $\{i,j\}$ is counted once. The couplings $J_{ij}$ are real, vanish for $d(i,j)>r_*$, and satisfy $\sum_j|J_{ij}|\le g$. All the coefficients are bounded uniformly in the site and the volume, with $\inf_i\mu_i>0$ and $\inf_i\lambda_{i,2}>0$. The quadratic coefficient $\lambda_{i,1}$ and the couplings $J_{ij}$ may have either sign, and we do not assume translation invariance. Our proof uses only the finite range of the bonds, the bound $g$, and the growth of the quartic term at large fields. Therefore, linear and cubic onsite terms with uniformly bounded real coefficients can be added without changing the arguments. We state the main theorems for the quartic potential~\eqref{eq:quartic}. Section~\ref{sec:applications} treats onsite polynomials of arbitrary fixed even degree $2M\ge4$, and Appendix~\ref{app:locality} treats the quadratic case.

The standard lattice $\phi^4$ theory is included as follows. At unit lattice spacing, the gradient term reads
\begin{align}
 \tfrac12\sum_{\langle i,j\rangle}(\phi_i-\phi_j)^2
 =\tfrac12\sum_i\deg(i)\phi_i^2
       -\sum_{\langle i,j\rangle}\phi_i\phi_j,
 \label{eq:gradient-expansion}
\end{align}
where $\deg(i)$ is the number of nearest neighbors of site $i$. The first term on the right-hand side and a bare mass term are absorbed into the quadratic coefficient in Eq.~\eqref{eq:quartic}.

For a subset $Z\subseteq\Lambda$, we define the subset Hamiltonian $H_Z$ by keeping $h_i$ for $i\in Z$ and the bonds with both endpoints in $Z$. Thus, each site in $Z$ keeps its original onsite term, including the quadratic coefficient at the boundary of $Z$. We regard $H_Z$ as an operator on $\mathcal H_\Lambda$ that acts trivially outside $Z$. For an arbitrary operator $A$ and a generator $G$, we denote the time evolution by $\tau_G^t(A)=e^{\ii Gt}Ae^{-\ii Gt}$.

We choose the constants $c_i$ such that
\begin{equation}
 V_i(q)+c_i\ge1+c|q|^4,\quad h_i\ge1
 \label{eq:coercive-main}
\end{equation}
with a constant $c>0$ independent of $i$. We can choose such $c_i$ uniformly bounded, where we use $|\lambda_{i,1}|q^2\le (\lambda_{i,2}/2)q^4+C$ with $C$ determined by the coefficient bounds. In particular, double-well potentials with $\lambda_{i,1}<0$ are included. The constants $c_i$ shift $H$ only by a scalar, and they give the same local energy $h_i$ in every subset Hamiltonian. In finite volume, the bond terms are infinitesimally bounded with respect to $\sum_i h_i$. The construction of the Hamiltonians and the justification of the time derivatives below are given in Appendix~\ref{app:moments}.

\subsection{Initial states, local perturbations, and error}

We impose the following condition on the initial state $\rho$: for constants $B\ge1$ and $\kappa\ge4$ independent of the volume,
\begin{equation}
 \sup_{i\in\Lambda}\big[\tr(\rho h_i^s)\big]^{1/s}\le B s^\kappa,
 \quad s=1,2,\ldots .
 \label{eq:initial-moment}
\end{equation}
Note that the state $\rho$ may be entangled, and its total energy may be extensive. The lower limit $\kappa\ge4$ comes from the scalar shift that we use to treat high powers of $h_i$ in Sec.~\ref{sec:energy-main}. A state satisfying the condition~\eqref{eq:initial-moment} with a smaller exponent also satisfies it with $\kappa=4$.

Roughly speaking, the condition~\eqref{eq:initial-moment} means that a large onsite energy is unlikely to be observed. By using Markov's inequality, we obtain for $E>B$ and an arbitrary integer $s\ge1$
\begin{equation}
 \tr\big(\rho\,\Pi_{\{h_i>E\}}\big)
 \le \left(\frac{Bs^\kappa}{E}\right)^s .
 \label{eq:energy-tail-main}
\end{equation}
Here, $\Pi_{\{h_i>E\}}$ is the spectral projection of $h_i$ onto $(E,\infty)$, and we denote spectral projections by $\Pi$ throughout this paper. By choosing $s=\lfloor(E/(eB))^{1/\kappa}\rfloor$ for $E\ge eB$ and adjusting the prefactor for smaller $E$, we obtain the tail bound $C\exp[-c(E/B)^{1/\kappa}]$. Conversely, a uniform tail of this form implies the condition~\eqref{eq:initial-moment} with a different $B$ because integrating $s E^{s-1}$ against the tail gives a constant to the power $s$ times $\Gamma(1+\kappa s)$. We need the full sequence of moments for the logarithmic dependence on $1/\epsilon$ in our results, whereas a finite number of moments gives only a polynomial dependence (see Sec.~\ref{sec:accuracy}).

As a local perturbation, we consider the displacement operator, also called a Weyl operator,
\begin{equation}
 W_X=\exp\!\left[\ii\sum_{i\in X}(u_i\phi_i+v_i\pi_i)\right]
 \label{eq:Weyl}
\end{equation}
on a subset $X$ contained in a ball of radius $r_0$, where the real amplitudes $u_i,v_i$ are bounded by a fixed constant. It shifts the local fields and momenta as $W_X^\dagger\phi_i W_X=\phi_i-v_i$ and $W_X^\dagger\pi_i W_X=\pi_i+u_i$ for $i\in X$. As a result, a single insertion of $W_X$ increases the local energy moments only by a bounded factor at each site of $X$ (see Sec.~\ref{sec:energy-main}). On the other hand, a general bounded operator of norm one can map a low-occupation vector to an arbitrarily excited one, after which no moment condition survives. Therefore, the dependence of our bounds on the maximal amplitude specifies how the perturbation acts on high local energies.

We measure the approximation error by the state-weighted norm
\begin{equation}
 \|A\|_{\rho,2}^2=\tr(\rho A^\dagger A)=\|A\rho^{1/2}\|_2^2 .
 \label{eq:error-norm}
\end{equation}
For a purification $|\Psi\rangle$ of $\rho$, it is equal to $\|(A\otimes I)|\Psi\rangle\|$. It also bounds the trace norm used for bosonic light cones in Refs.~\cite{KS,KVS}, where we use $\|A\rho\|_1\le\|A\rho^{1/2}\|_2\|\rho^{1/2}\|_2=\|A\|_{\rho,2}$.

Throughout the paper, $c$ and $C$ denote positive constants whose values may change from line to line. Unless stated otherwise, they depend only on the following fixed quantities: the bounds on the coefficients in Eq.~\eqref{eq:model}, namely the upper bounds on $\mu_i$, $|\lambda_{i,1}|$, $\lambda_{i,2}$, and the coefficients of any added linear and cubic terms, the lower bounds $\inf_i\mu_i$ and $\inf_i\lambda_{i,2}$, the interaction range $r_*$, and the coupling bound $g$; the volume-growth constants $C_{\rm vol}$ and $D$; the constants $B$ and $\kappa$ in the condition~\eqref{eq:initial-moment}; and the bound on the displacement amplitudes $u_i,v_i$. For the onsite polynomials of degree $2M$ in Sec.~\ref{sec:applications}, they also depend on $M$ and on the bounds on the coefficients of the polynomial, including the lower bound on its leading coefficient. In particular, they are independent of the time $t$, the radius $R$, the error $\epsilon$, the support radius $r_0$, the moment order $s$, and the number $N$ of sites, which we keep explicit. Exceptions, such as the dependence on the cost of computing the coefficients in Sec.~\ref{sec:digital} and on a fixed moment order in Appendix~\ref{app:accuracy}, are stated where they occur. We summarize the notation in Tables~\ref{tab:notation} and \ref{tab:proof-symbols} of Appendix~\ref{app:moments}.

\subsection{Main results: two light cones}

Let $0<\epsilon<1/2$ be the target error, and define
\begin{equation}
 \mathcal L_{\epsilon,t}=\log\frac{C(2+|t|)(2+r_0)}{\epsilon},
 \label{eq:log}
\end{equation}
where the constant $C$ is chosen such that $\mathcal L_{\epsilon,t}\ge1$. The subscripts show the dependence on the target error and the time; $\mathcal L_{\epsilon,t}$ also depends on the support radius $r_0$, which is fixed. Note that $\mathcal L_{\epsilon,t}$ does not depend on $N$: the finite shells used to approximate a local operator contain a number of bonds independent of the distant part of the lattice.

\begin{theorem}[General initial states]\label{thm:general}
Let $H$ be given by Eqs.~\eqref{eq:model} and \eqref{eq:quartic}, and let $\rho$ satisfy Eq.~\eqref{eq:initial-moment}. For a displacement operator~\eqref{eq:Weyl}, there is an integer $R$ such that
\begin{align}
 &\big\|\tau_H^t(W_X)-\tau_{H_{X[R]}}^t(W_X)\big\|_{\rho,2}\le\epsilon,\label{eq:main-general}\\
 &R\le C(1+|t|)\big[1+|t|+\mathcal L_{\epsilon,t}^{\kappa/4}\big]^2.
 \label{eq:main-cubic}
\end{align}
\end{theorem}
The approximation in Theorem~\ref{thm:general} is the time evolution under the subset Hamiltonian $H_{X[R]}$, and no truncation of the oscillator Hilbert spaces is involved. From the theorem, we can see that the radius grows as $O(t^3)$ for fixed $X$ and $\epsilon$, and as a power of $\log(1/\epsilon)$ for fixed $t$. We note that Theorem~\ref{thm:general} gives an upper bound on the region needed for the approximation and does not imply that a signal actually propagates with a cubic light cone.

\begin{theorem}[Stationary states]\label{thm:stationary}
In addition to the assumptions of Theorem~\ref{thm:general}, suppose that $e^{-\ii H u}\rho e^{\ii H u}=\rho$ for every $u$. There exists a unitary $\mathcal U_R$ supported on $X[R]$ such that
\begin{align}
 &\big\|\tau_H^t(W_X)-\mathcal U_R^\dagger W_X\mathcal U_R\big\|_{\rho,2}\le\epsilon,\label{eq:main-stationary}\\
 &R\le C(1+|t|)\mathcal L_{\epsilon,t}^{\kappa/2}.
 \label{eq:main-almost}
\end{align}
\end{theorem}
Unlike the approximation in Theorem~\ref{thm:general}, the unitary $\mathcal U_R$ is a product of time evolutions under subset Hamiltonians on increasing neighborhoods of $X$, with an explicit time step and radius increment (Sec.~\ref{sec:stationary-cone}). We use stationarity to add the errors of the short steps in a norm preserved by the full time evolution, so that each step can be restricted separately.

Both theorems hold for either sign of $t$, and the same approximating unitary works for $W_X$ and $W_X^\dagger$. As a consequence, for an arbitrary bounded operator $B_Y$ supported on $Y$ with $Y\cap X[R]=\varnothing$, we obtain
\begin{equation}
 \big|\tr\rho[\tau_H^t(W_X),B_Y]\big|\le 2\epsilon\|B_Y\|
 \label{eq:main-comm}
\end{equation}
(see Sec.~\ref{sec:stationary-cone}). Note that the inequality~\eqref{eq:main-comm} bounds the expectation value of the commutator, not its norm. A norm bound on the commutator itself would involve $B_Y\rho^{1/2}$ and would require control of the state after the action of $B_Y$. Finite linear combinations of displacement operators are treated by the triangle inequality.

In order to see where the two radii come from, let us consider the case $\kappa=4$, which holds for product states with an exponential occupation tail and for ground states (Sec.~\ref{sec:applications}). The moment bounds of Sec.~\ref{sec:energy-main} show that, at the accuracy of interest, the field at every site is bounded by a constant times $|t|$ plus a power of $\mathcal L_{\epsilon,t}$. If we cut off the fields at this value, the norm of each bond grows at most quadratically in time, and the propagation under these bounded bonds over a time $|t|$ gives the cubic radius. On the other hand, in a stationary state, the unperturbed fields have the same distribution at the beginning of each time step. Then, far from the current support of the approximation, the field during one short step is bounded by a power of the moment order alone, and enlarging the support by a corresponding width at each step gives the almost-linear radius (see Fig.~\ref{fig:cones}). In Secs.~\ref{sec:localization} and \ref{sec:stationary-cone}, we make these arguments rigorous without assuming any occupation cutoff for the actual dynamics.

\subsection{Condition in terms of the harmonic occupation}
\label{sec:harmonic-occupation}

In quench setups, the initial state is often specified in the harmonic basis, although the Hamiltonian contains the quartic potential. We define $b_i=(\phi_i+\ii\pi_i)/\sqrt2$ and the harmonic occupation
\begin{equation}
 n_i=b_i^\dagger b_i=(\pi_i^2+\phi_i^2-1)/2 .
\end{equation}
Let us assume that $\sup_i[\tr\rho(n_i+1)^p]^{1/p}\le B_n p^{\kappa_n}$ for all integers $p\ge1$, with $\kappa_n\ge1$. Then, the condition~\eqref{eq:initial-moment} holds with
\begin{equation}
 \kappa=2\max\{\kappa_n,2\}.
 \label{eq:kappa-main}
\end{equation}
For example, a uniform exponential tail of the initial occupation gives $\kappa_n=1$ and $\kappa=4$, and so does a uniform upper bound on the initial occupation. Note that these conditions concern only the initial state, and the time evolution does not need to preserve any occupation cutoff.

Here, the factor two in Eq.~\eqref{eq:kappa-main} comes from the quartic potential. From $\phi=(b+b^\dagger)/\sqrt2$, a term of degree four in $\phi$ is of order $n^2$ at occupation $n$. For instance, we have
\begin{equation}
 \langle n|\phi^4|n\rangle=\tfrac34(2n^2+2n+1).
 \label{eq:fock-exact}
\end{equation}
Therefore, the quartic energy cannot be bounded by a constant times $n+1$ as a quadratic form. Instead, by expanding $h_i^r$ into products of at most $4r$ ladder operators, we obtain $\|h_i^r\psi\|\le C^r\|(n_i+4r+1)^{2r}\psi\|$, and squaring it and interpolating by operator-monotone fractional powers yield, also for odd $s$,
\begin{equation}
 h_i^s\preceq C^s(n_i+C s)^{2s}.
 \label{eq:fock-bridge-main}
\end{equation}
Here, $\preceq$ denotes the operator inequality in the sense of quadratic forms, on the form domain of the right-hand side. The right-hand side is a function of $n_i$, and hence the bound uses only the diagonal occupation distribution of the state, even if the state has coherences in the harmonic basis. The inequality~\eqref{eq:fock-bridge-main} gives the exponent $2\kappa_n$, which we increase to four when $\kappa_n<2$ to absorb the scalar shift of Sec.~\ref{sec:energy-main}. We prove this bound in Appendix~\ref{app:moments}, together with the converse comparison in Sec.~\ref{sec:energy-main}, which converts the propagated energy moments into a cutoff on the occupation.

\subsection{Application to digital quantum simulation}

Our third result concerns the digital quantum simulation of the entire lattice. Let $\Lambda$ be a rectangular box with $N$ sites. We approximate the time evolution of the full state, including its correlations with a reference system, within a trace-norm error $\epsilon$. For this purpose, we replace the Hamiltonian once by a regularized one with bounded intersite terms, and we evaluate the error of this replacement on the actual trajectory of the initial state. Then, the block decomposition of Haah, Hastings, Kothari, and Low (HHKL)~\cite{HHKL} applies to the regularized Hamiltonian in operator norm, and the errors of all blocks, including the inverse evolutions on the overlapping regions, can be summed. For an explicit circuit, we project $H$ onto the harmonic levels $|0\rangle,\ldots,|n_c\rangle$ at every site. Although the matrix elements at high occupation are large, the quartic onsite term connects only levels at most four apart, and hence the leakage of the projected dynamics is controlled by the probability in a narrow band at the cutoff. Given the encoded projection of the initial state, the number of elementary gates is quasilinear in $N$, polynomial in the time $T$, and polylogarithmic in $1/\epsilon$ [the bound~\eqref{eq:main-gates}]. For stationary inputs, the occupation cutoff is polylogarithmic in $N(T+2)/\epsilon$, and the gate count reduces to $N(1+T)\operatorname{polylog}[N(T+2)/\epsilon]$ (Sec.~\ref{sec:digital}).

\section{Outline of the proof}
\label{sec:roadmap}

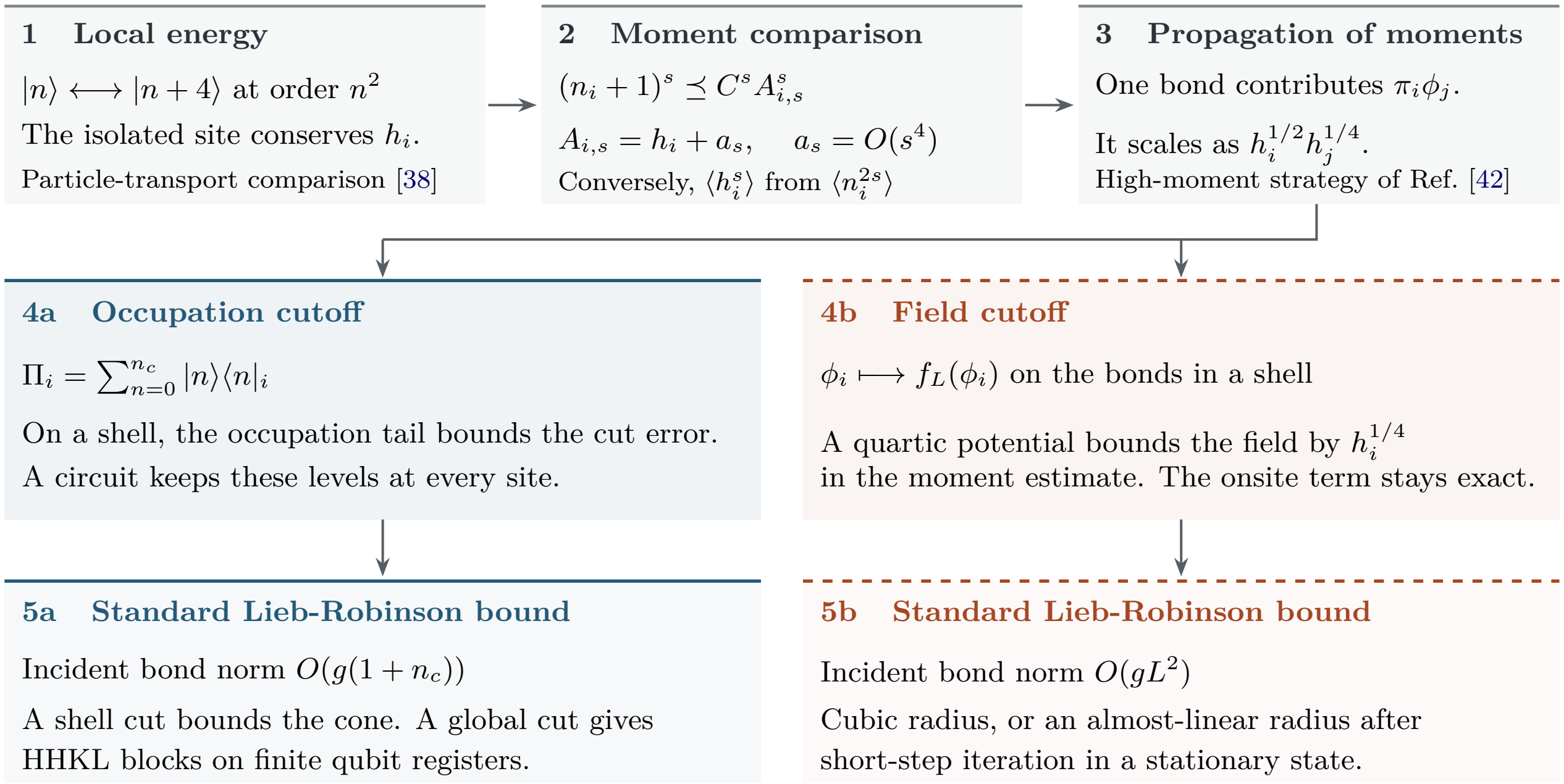
\begin{figure*}[t]
\centering
\begin{tikzpicture}[x=1cm,y=1cm,font=\small,>=Stealth,
  stage/.style={anchor=north west,inner sep=0pt,font=\small\bfseries,text=ink},
  blurb/.style={anchor=north west,inner sep=0pt,align=left,font=\small},
  wire/.style={draw=ink!78,line width=.75pt,-{Stealth[length=2.0mm]}},
  branch/.style={draw=ink!78,line width=.75pt}]
  \foreach \x in {0,5.75,11.5}{
    \fill[ink!4] (\x,6.20) rectangle +(5.15,2.12);
    \draw[ink!60,line width=.85pt] (\x,8.32)--+(5.15,0);
  }
  \node[stage] at (.17,8.15) {1\quad Local energy};
  \node[blurb] at (.17,7.61) {$|n\rangle\longleftrightarrow|n+4\rangle$ at order $n^2$};
  \node[blurb] at (.17,7.07) {The isolated site conserves $h_i$.};
  \node[stage] at (5.92,8.15) {2\quad Moment comparison};
  \node[blurb] at (5.92,7.61) {$(n_i+1)^s\preceq C^s A_{i,s}^s$};
  \node[blurb] at (5.92,7.07) {$A_{i,s}=h_i+a_s$, \quad $a_s=O(s^4)$};
  \node[stage] at (11.67,8.15) {3\quad Propagation of moments};
  \node[blurb] at (11.67,7.61) {One bond contributes $\pi_i\phi_j$.};
  \node[blurb] at (11.67,7.07) {It scales as $h_i^{1/2}h_j^{1/4}$.};
  \node[blurb,font=\footnotesize] at (.17,6.59) {Particle-transport comparison~\cite{SHOE}};
  \node[blurb,font=\footnotesize] at (5.92,6.59) {Conversely, $\langle h_i^s\rangle$ from $\langle n_i^{2s}\rangle$};
  \node[blurb,font=\footnotesize] at (11.67,6.59) {High-moment strategy of Ref.~\cite{KVS}};
  \draw[wire] (5.18,7.26)--(5.70,7.26);
  \draw[wire] (10.93,7.26)--(11.45,7.26);
  \draw[branch] (14.05,6.20)--(14.05,5.82)--(4.05,5.82);
  \draw[wire] (4.05,5.82)--(4.05,5.41);
  \draw[wire] (12.6,5.82)--(12.6,5.41);

  \fill[coneBlue!7] (0,2.82) rectangle (8.10,5.38);
  \fill[coneRed!6] (8.55,2.82) rectangle (16.65,5.38);
  \draw[coneBlue,line width=1pt] (0,5.38)--(8.10,5.38);
  \draw[coneRed,line width=1pt,dashed] (8.55,5.38)--(16.65,5.38);
  \node[stage,text=coneBlue] at (.18,5.17) {4a\quad Occupation cutoff};
  \node[blurb] at (.18,4.53) {$\Pi_i=\sum_{n=0}^{n_c}|n\rangle\langle n|_i$};
  \node[blurb] at (.18,3.87) {On a shell, the occupation tail bounds the cut error.};
  \node[blurb] at (.18,3.40) {A circuit keeps these levels at every site.};
  \node[stage,text=coneRed] at (8.73,5.17) {4b\quad Field cutoff};
  \node[blurb] at (8.73,4.53) {$\phi_i\longmapsto f_L(\phi_i)$ on the bonds in a shell};
  \node[blurb] at (8.73,3.87) {A quartic potential bounds the field by $h_i^{1/4}$};
  \node[blurb] at (8.73,3.40) {in the moment estimate. The onsite term stays exact.};
  \draw[wire] (4.05,2.82)--(4.05,2.21);
  \draw[wire] (12.60,2.82)--(12.60,2.21);

  \fill[coneBlue!4] (0,0) rectangle (8.10,2.16);
  \fill[coneRed!3] (8.55,0) rectangle (16.65,2.16);
  \draw[coneBlue,line width=1pt] (0,2.16)--(8.10,2.16);
  \draw[coneRed,line width=1pt,dashed] (8.55,2.16)--(16.65,2.16);
  \node[stage,text=coneBlue] at (.18,1.96) {5a\quad Standard Lieb-Robinson bound};
  \node[blurb] at (.18,1.36) {Incident bond norm $O(g(1+n_c))$};
  \node[blurb] at (.18,.80) {A shell cut bounds the cone. A global cut gives};
  \node[blurb] at (.18,.37) {HHKL blocks on finite qubit registers.};
  \node[stage,text=coneRed] at (8.73,1.96) {5b\quad Standard Lieb-Robinson bound};
  \node[blurb] at (8.73,1.36) {Incident bond norm $O(gL^2)$};
  \node[blurb] at (8.73,.80) {Cubic radius, or an almost-linear radius after};
  \node[blurb] at (8.73,.37) {short-step iteration in a stationary state.};
\end{tikzpicture}
\caption{Outline of the proof for the lattice $\phi^4$ model. Steps 1--3 convert an initial bound on the local energy, or on the occupation, into time-dependent tails of the occupation and of the field. Step 4a cuts the occupation and gives finite-dimensional oscillators, while step 4b cuts off only the fields in the intersite bonds. In both cases, the intersite terms become bounded, and the standard Lieb-Robinson argument applies (steps 5a and 5b). At a fixed accuracy, the occupation cutoff gives a sufficient radius $O(t^5)$, whereas the field cutoff gives $O(t^3)$. The occupation cutoff on the whole lattice also provides the finite registers for the digital circuit.}
\label{fig:roadmap}
\end{figure*}

In this section, we outline the proof of Theorems~\ref{thm:general} and \ref{thm:stationary} and of the simulation result in five steps (see Fig.~\ref{fig:roadmap}). Throughout this section, $n_i$ denotes the harmonic occupation, $h_i$ the positive onsite energy, and $s$ the moment order.

\smallskip\noindent\textit{Step 1: local energy.}---In number-conserving hopping models, Schuch, Harrison, Osborne, and Eisert bounded the change of the expected local particle number by the densities on the adjacent sites~\cite{SHOE}. However, such a bound fails for the quartic oscillator even at an isolated site. With $\lambda$ the quartic coefficient, we have
\begin{equation}
 \langle n+4|h_i|n\rangle=
 \tfrac{\lambda}{4}\sqrt{(n+1)(n+2)(n+3)(n+4)} .
 \label{eq:offdiag-main}
\end{equation}
In the state $(|n\rangle+\ii|n+4\rangle)/\sqrt{2}$, the initial rate of change of $\langle n_i\rangle=n+2$ is four times this matrix element in absolute value. For $(n_i+1)^s$, the factor four is replaced by $(n+5)^s-(n+1)^s$, and the rate grows as $n^{s+1}$, i.e., one power faster than the moment itself. Therefore, we use the onsite energy $h_i$ instead of $n_i$. The great merit of this choice is that the onsite contribution to the time derivative of $h_i$ and its powers vanishes, and only the bonds touching the site $i$ contribute.

\smallskip\noindent\textit{Step 2: moment comparison.}---For each $s$, by introducing a scalar shift $a_s=O(s^4)$, we obtain the operator inequality $(n_i+1)^s\preceq C^s(h_i+a_s)^s$, which converts a bound on the energy moments into a tail bound for the measurement of $n_i$ even if the state has coherences in the harmonic basis. Conversely, for an initial state specified by its occupation, the energy moment of order $s$ is bounded by the occupation moment of order $2s$ [the inequality~\eqref{eq:fock-bridge-main}]. The factor two reflects the quadratic growth of the quartic energy with the occupation.

\smallskip\noindent\textit{Step 3: propagation of moments.}---Therefore, our primary task is to propagate the moments of $(h_i+a_s)^s$. Following the high-moment strategy of Ref.~\cite{KVS}, which controls rare, densely occupied regions in hopping models, we rely on the energy counting at the two ends of the bond current: a momentum at site $i$ costs half an energy power, and a field at site $j$ costs a quarter, so that one quarter of an energy power remains when we differentiate the $s$th moment. The key point is to keep this counting at every order $s$. For this purpose, we bound the field and the momentum placed between powers of the shifted energy $A_{i,s}=h_i+a_s$, uniformly in $s$ (Lemma~\ref{lem:weighted}). This local energy calculus gives a single operator inequality for every bond,
\begin{equation*}
 \pm\ii[J_{ij}\phi_i\phi_j,A_{i,s}^s]
 \preceq Cs|J_{ij}|\,A_{i,s}^{s-1/2}A_{j,s}^{1/4},
\end{equation*}
which is the central estimate of this work [the inequality~\eqref{eq:bond-main}]. From this inequality, we obtain two estimates: a polynomial growth of the largest moment over long times, and, for a disturbance over short times, a spatial bound whose propagation matrix does not depend on $s$ [the inequalities~\eqref{eq:global-nonlinear} and \eqref{eq:single-kernel}].

\smallskip\noindent\textit{Step 4: occupation cutoff and field cutoff.}---The propagated occupation moments bound the probability of $n_i>n_c$. Keeping the levels $|0\rangle,\ldots,|n_c\rangle$ in a shell suffices for a local estimate, and keeping them on the whole lattice gives a finite quantum register for every oscillator. In the latter case, the error also contains transitions across $n_c$ during the time evolution. The quartic onsite term connects levels at most four apart, and hence the same tail controls this leakage. For a sharper spatial bound, we use the field tail directly and cut off only the fields entering the bonds in the shell at $|\phi_i|=L$.

\smallskip\noindent\textit{Step 5: standard Lieb-Robinson bound.}---Our final task is to apply the standard Lieb-Robinson argument to the bounded bonds. In the interaction picture of the onsite terms, the propagation across the shell is governed by the bounded bonds. The occupation cutoff gives the bond norm $O(|J_{ij}|(1+n_c))$ and a sufficient radius of order $t^5$ at a fixed accuracy (see Appendix~\ref{app:fock-shell}), while the field cutoff gives the bond norm $O(|J_{ij}|L^2)$ and the radius $O(t^3)$ of Theorem~\ref{thm:general}. On a stationary background, we apply the same argument to short time steps and add their errors in a norm preserved by the time evolution (Theorem~\ref{thm:stationary}). For the digital circuit, the same estimate controls the error of splitting the global evolution into overlapping blocks~\cite{HHKL}.

\smallskip
Note that these estimates use only local moments of the onsite energies, and the total energy, which grows with $N$, never enters.

\section{Propagation of the local energy}
\label{sec:energy-main}

In this section, we derive the two energy estimates that are used in Secs.~\ref{sec:localization} and \ref{sec:stationary-cone}. At a given onsite energy, the quartic potential bounds the field amplitude, which determines the effective strength of a bond. For each integer $s\ge1$, we use the shifted onsite energy
\begin{equation}
 A_{i,s}=h_i+a_s,\quad a_s=(C_*s^2)^2,
 \label{eq:shift-main}
\end{equation}
where the constant $C_*$ is fixed in Sec.~\ref{sec:calculus} by the uniform bounds on the onsite coefficients. The whole analysis rests on the following operator inequality for every bond $\{i,j\}$:
\begin{equation}
 \boxed{\;\pm\ii[J_{ij}\phi_i\phi_j,A_{i,s}^s]
 \preceq Cs|J_{ij}|\,A_{i,s}^{s-1/2}A_{j,s}^{1/4}\;}
 \label{eq:bond-main}
\end{equation}
with a constant $C$ independent of $s$, the sites, and the volume. It states that the energy counting of the bond current, i.e., one momentum at the site $i$ and one field at the site $j$, survives at every moment order with a prefactor only linear in $s$. The right-hand side contains $s-1/4$ powers of the onsite energies in total, one quarter less than the differentiated power $s$. The key point of this section is to prove the inequality~\eqref{eq:bond-main}. For this purpose, we give in Lemma~\ref{lem:weighted} a local energy calculus, which bounds a field or a momentum placed between powers of $A_{i,s}$, and we derive the inequality~\eqref{eq:bond-main} from it in Sec.~\ref{sec:key-bound}. Once the inequality~\eqref{eq:bond-main} is established, the polynomial growth of the moments in time and their spatial propagation follow from standard comparison arguments (see Sec.~\ref{sec:two-bounds}). Given these two estimates, the remaining steps follow the strategy developed for Bose-Hubbard-type models in Refs.~\cite{KS,KVS}, with the onsite energy in place of the boson number. Throughout this section, we compute the time derivatives in finite-dimensional projections onto bounded onsite energies, and we extend the integrated inequalities to the full dynamics in Appendix~\ref{app:moments} for every fixed degree $2M\ge4$.

\begin{figure}[tb]
\centering
\begin{tikzpicture}[x=1.05cm,y=.82cm,>=Stealth,font=\footnotesize]
  \draw[->,ink!75] (-2.38,0)--(2.45,0) node[right] {$q$};
  \draw[->,ink!75] (0,-2.32)--(0,2.52) node[right] {$p$};
  \draw[coneBlue,line width=1.2pt] plot[domain=0:360,samples=161,smooth,variable=\a]
  ({1.58*sign(cos(\a))*sqrt(abs(cos(\a)))},{2.02*sin(\a)});
  \draw[coneRed,line width=1.0pt,dashed] plot[domain=0:360,samples=161,smooth,variable=\a]
  ({1.58/sqrt(2)*sign(cos(\a))*sqrt(abs(cos(\a)))},{1.01*sin(\a)});
  \draw[<-,thin,ink] (1.59,-.02)--(1.84,-.37);
  \node[anchor=west,inner sep=1pt] at (1.69,-.58) {$E^{1/4}$};
  \draw[thin,ink] (.06,2.02)--(.49,2.34);
  \node[anchor=west,inner sep=1pt] at (.48,2.35) {$E^{1/2}$};
  \draw[coneBlue,line width=1pt] (-1.73,-2.84)--(-1.17,-2.84);
  \node[anchor=west] at (-1.16,-2.84) {$E$};
  \draw[coneRed,line width=1pt,dashed] (.10,-2.84)--(.66,-2.84);
  \node[anchor=west] at (.67,-2.84) {$E/4$};
\end{tikzpicture}
\caption{Energy contours of the classical quartic oscillator $e(q,p)=p^2+q^4$ at the energies $E$ (solid) and $E/4$ (dashed). The field intercept scales as $E^{1/4}$ and the momentum intercept as $E^{1/2}$; at $E/4$, they shrink by the factors $\sqrt{2}$ and $2$, respectively. These two powers enter the two ends of the current $\pi_i\phi_j$ in Eq.~\eqref{eq:current}. The same powers appear in Lemma~\ref{lem:weighted}, which bounds $\phi_i$ and $\pi_i$ placed between powers of the onsite energy.}
\label{fig:current}
\end{figure}
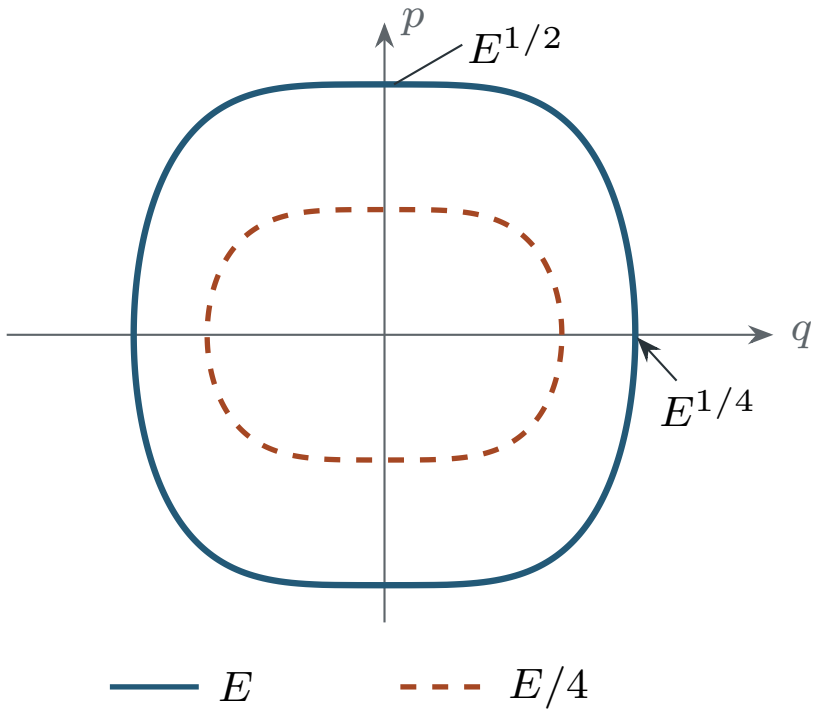

\subsection{Energy current through a bond}

Let us first consider an isolated oscillator starting from the harmonic vacuum. From Eq.~\eqref{eq:offdiag-main}, the probability of finding the level four is $(3/2)\lambda_{i,2}^2 t^2+o(t^2)$, whereas the onsite energy is conserved. In the presence of the bonds, by using the commutation relation $[\phi_i,\pi_i^2]=2\ii\pi_i$, we obtain the exact identity
\begin{equation}
 \ii[H,h_i]=-2\mu_i\sum_j J_{ij}\pi_i\phi_j.
 \label{eq:current}
\end{equation}
Equation~\eqref{eq:current} describes the change of the onsite energy through the bonds. Note that the contributions of a bond at its two endpoints need not cancel because the bond energy is not included in $h_i$. On the other hand, $h_i$ acts on a single site, and hence we can use the same $h_i$ after an arbitrary set of bonds is removed.

Let us begin with the first moment $E_i(t)=\tr[\rho(t)h_i]$ with $\rho(t)=e^{-\ii Ht}\rho e^{\ii Ht}$. From the lower bound~\eqref{eq:coercive-main}, we have $\langle\pi_i^2\rangle\le C E_i$ and $\langle\phi_j^2\rangle\le\langle\phi_j^4\rangle^{1/2}\le C E_j^{1/2}$ in a normalized state. Then, by applying the Cauchy--Schwarz inequality to Eq.~\eqref{eq:current}, we obtain
\begin{equation}
 |\dot E_i(t)|\le C\sum_j |J_{ij}| E_i(t)^{1/2} E_j(t)^{1/4}.
 \label{eq:energy-first-main}
\end{equation}
At a site where $E_i$ is maximal, the right-hand side is at most $Cg(\max_j E_j)^{3/4}$, and hence by dividing it by the same power of the maximum and integrating, we obtain
\begin{equation}
 [\max_i E_i(t)]^{1/4}\le [\max_i E_i(0)]^{1/4}+Cg|t|.
 \label{eq:first-integrated-main}
\end{equation}
When the maximizing site changes, the same inequality holds for the upper right derivative of the maximum, and no additional cost arises. We illustrate the two exponents in the inequality~\eqref{eq:energy-first-main} in Fig.~\ref{fig:current}.

However, the first moment controls only the average energy, whereas a small error in the approximation of a bond requires that large fields be improbable. Therefore, we need an estimate like the inequality~\eqref{eq:first-integrated-main} for the $s$th moment with a prefactor controlled as $s\to\infty$. Even for the $s$th moment, the field at the site $j$ costs a quarter of an energy power, and the commutator at the site $i$ produces one momentum. The main difficulty lies in keeping this counting for all orderings of the noncommuting onsite operators, and the inequality~\eqref{eq:bond-main} is the precise form of this counting.

\subsection{Local energy calculus}
\label{sec:calculus}

We note that, for positive operators, an operator inequality for the first power does not imply the same inequality for an integer power $s>1$ in general. A direct expansion of $[H,h_i^s]$ shows the same difficulty: it contains $h_i^l\pi_i h_i^{s-1-l}$ for every $0\le l<s$, and moving $\pi_i$ through the powers of $h_i$ produces derivatives of the potential. If we count only the degree of each term, the constants cannot be controlled when $s$ is chosen according to the target precision.

Therefore, we leave the powers of $h_i$ unexpanded and move a single field or momentum through them at a time. The operator $A_{i,s}$ in Eq.~\eqref{eq:shift-main} is a function of $h_i$, and its powers commute with the onsite evolution. The following lemma provides a local energy calculus for these powers: between powers of $A_{i,s}$, a field costs a quarter of an energy power and a momentum costs one half, uniformly in the order $s$.

\begin{lemma}\label{lem:weighted}
There are constants $C_*$ and $C$ such that, for every integer $s\ge1$, every site $i$, and every real $r$ with $|r|\le s$,
\begin{equation}
 \big\|A_{i,s}^{r}\phi_iA_{i,s}^{-r-1/4}\big\|\le C,\quad
 \big\|A_{i,s}^{r}\pi_iA_{i,s}^{-r-1/2}\big\|\le C .
 \label{eq:weighted-main}
\end{equation}
\end{lemma}

At $r=0$, the two bounds follow from $\phi_i^4\preceq CA_{i,s}$ and $\pi_i^2\preceq CA_{i,s}$, which are derived from the inequality~\eqref{eq:coercive-main}. Here, for the field, we take the operator square root of the first inequality. For $r\ne0$, we suppress the site index for simplicity and use the two commutators
\begin{equation}
 [A_s,\phi]=-2\ii\mu\pi,\quad
 [A_s,\pi]=\ii V'(\phi)=\ii(4\lambda_2\phi^3+2\lambda_1\phi) .
 \label{eq:comm-main}
\end{equation}
Then, for an integer $k\ge1$, by moving one factor of $A_s$ through the field and factorizing the cube of the field, we obtain
\begin{align}
 A_s^k\phi A_s^{-k-1/4}
 &=A_s^{k-1}\phi A_s^{-k+3/4}\nonumber\\
 &\quad-2\ii\mu\big(A_s^{k-1}\pi A_s^{-k+1/2}\big)A_s^{-3/4},\nonumber\\
 A_s^{k-1}\phi^3A_s^{-k-1/2}
 &=\big(A_s^{k-1}\phi A_s^{-k+3/4}\big)
   \big(A_s^{k-3/4}\phi A_s^{-k+1/2}\big)\nonumber\\
 &\quad\times\big(A_s^{k-1/2}\phi A_s^{-k+1/4}\big)A_s^{-3/4} .
 \label{eq:step-main}
\end{align}
Here, in the second identity, the inserted powers cancel between neighboring factors, and this factorization is needed in the step for the momentum because the commutator in Eq.~\eqref{eq:comm-main} produces $\phi^3$. In both steps, each factor in parentheses is a weighted operator of the inequality~\eqref{eq:weighted-main} at a power between $k-1$ and $k$, and the remaining factor $A_s^{-3/4}$ has norm at most $a_s^{-3/4}=C_*^{-3/2}s^{-3}$. At each $k$, we first raise the power for the field, then interpolate to the powers between $k-1$ and $k$, and finally raise the power for the momentum. While the bounds stay below twice their values at $r=0$, each step adds at most $Ca_s^{-3/4}$ to them. After at most $s$ steps, the total increase is at most $CC_*^{-3/2}s^{-2}$, so that the bounds do stay below twice their initial values once $C_*$ is large enough. Negative powers follow by taking the adjoint. We give the details in Appendix~\ref{app:moments}, including the interpolation and the domain questions, for every even degree $2M\ge4$.

The point here is that each step adds a small amount to the bounds and does not multiply them by a constant. If each of the $s$ steps cost a constant factor, the moment derivative below would contain a factor $C^s$, and the moment order could no longer grow with the precision.

\subsection{Proof of the key bound}
\label{sec:key-bound}

We now prove the inequality~\eqref{eq:bond-main}. Because $[h_i,A_{i,s}]=0$ and $[\phi_i,A_{i,s}]=2\ii\mu_i\pi_i$, the onsite terms drop out of $\ii[H,A_{i,s}^s]$, and the bonds give the exact identity
\begin{equation}
 \ii[H,A_{i,s}^s]
 =-2\mu_i\sum_jJ_{ij}\sum_{l=0}^{s-1}A_{i,s}^{l}\pi_iA_{i,s}^{s-1-l}\phi_j .
 \label{eq:moment-current-main}
\end{equation}
For $s=1$, Eq.~\eqref{eq:moment-current-main} reduces to Eq.~\eqref{eq:current}. In the following, we bound each term by placing powers of the onsite energies on its two sides. With the positive operator $\Xi=A_{i,s}^{s/2-1/4}A_{j,s}^{1/8}$, the operator $\Xi^{-1}A_{i,s}^{l}\pi_iA_{i,s}^{s-1-l}\phi_j\Xi^{-1}$ is the product of $A_{i,s}^{r}\pi_iA_{i,s}^{-r-1/2}$ with $r=l-s/2+1/4$ and $A_{j,s}^{-1/8}\phi_jA_{j,s}^{-1/8}$, which act on different sites. Lemma~\ref{lem:weighted} bounds the norm of the first factor, and $|\phi_j|\preceq CA_{j,s}^{1/4}$ bounds that of the second. For a bounded operator $O$ and a normalized state $\sigma$, we have $|\tr(\sigma\Xi O\Xi)|\le\|O\|\tr(\sigma\Xi^2)$. By summing them over $l$, we obtain the inequality~\eqref{eq:bond-main}. For every fixed degree $2M\ge4$, the corresponding bound is the inequality~\eqref{eq:app-current-bound} in Appendix~\ref{app:moments}, where $A_{j,s}^{1/4}$ is replaced by $A_{j,s}^{1/(2M)}$.

\subsection{Polynomial growth and spatial propagation of the moments}
\label{sec:two-bounds}

We denote the moments by $m_{i,s}(t)=\tr[\rho(t)A_{i,s}^{s}]$ and their maximum by $m_s^*(t)=\max_i m_{i,s}(t)$. From the inequality~\eqref{eq:bond-main}, we derive two estimates. The first one follows the largest moment over a long time. From the commutativity of $A_{i,s}$ and $A_{j,s}$, we can apply the H\"older inequality to their joint spectral distribution in the state $\rho(t)$, even when the two sites are correlated. By choosing the weights $1-1/(2s)$, $1/(4s)$, and $1/(4s)$ on $A_{i,s}^s$, $A_{j,s}^s$, and the identity, we obtain
\begin{equation}
 |\dot m_{i,s}|\le Cs\sum_j |J_{ij}|
        m_{i,s}^{1-1/(2s)}m_{j,s}^{1/(4s)} .
 \label{eq:nonlinear-main}
\end{equation}
At a site attaining the maximum, the right-hand side is bounded by $Csg(m_s^*)^{1-1/(4s)}$. Then, because differentiating the $1/(4s)$th power cancels the factor $s$, we obtain the higher-moment version of the inequality~\eqref{eq:first-integrated-main} as follows:
\begin{equation}
 [m_s^*(t)]^{1/(4s)}
 \le[m_s^*(0)]^{1/(4s)}+Cg|t| .
 \label{eq:main-moment}
\end{equation}
We emphasize that the right-hand side contains no factor exponential in $s$ or $t$, which keeps the bound polynomial in time along a sequence of forward and backward evolutions under subset Hamiltonians. Each of these evolutions contains the same onsite term at every active site, and the sum of its couplings at a site is still bounded by $g$, so that the increments in the inequality~\eqref{eq:main-moment} add up according to the total absolute duration of the sequence.

The second estimate keeps track of the position of a disturbance over a short time, which the maximum over sites loses. For this purpose, we apply the weighted arithmetic--geometric mean inequality to the inequality~\eqref{eq:bond-main} in the joint spectral representation of $A_{i,s}$ and $A_{j,s}$: for $x,y\ge1$,
\begin{align}
 x^{s-1/2}y^{1/4}
 \le \left(1-\frac1{2s}\right)x^s
       +\frac{1}{4s}y^s+\frac{1}{4s}.
 \label{eq:young-main}
\end{align}
Here, after multiplication by $s$, the coefficient at the differentiated site is of order $s$, whereas the coefficient of the transfer from the other site is of order one. Therefore, with $G_{ij}=|J_{ij}|$ and $G_{ii}=0$, the comparison with the solution of the resulting linear system of inequalities gives
\begin{equation}
 m_{i,s}(t)\le e^{Csg|t|}
       \sum_j [e^{C|t|G}]_{ij}\,m_{j,s}(0).
 \label{eq:spatial-main}
\end{equation}
The great merit of this estimate is that the matrix that determines the spatial transfer is independent of the moment order. Although the prefactor grows as $e^{Cs}$ even for a unit time, this is harmless after taking the $s$th root. On the other hand, a factor $s$ in the spatial generator would make the distance covered by the comparison depend on the precision.

We estimate the matrix $e^{C|t|G}$ by a path expansion. Each matrix element of $G^k$ is a sum over paths of $k$ bonds, and the total weight of the paths starting at a fixed site is at most $g^k$. A path from $i$ to $j$ requires $kr_*\ge d(i,j)$, and hence by inserting the factor $e^{\eta kr_*-\eta d(i,j)}\ge1$ term by term, we obtain for an arbitrary fixed $\eta>0$
\begin{align}
 [e^{C|t|G}]_{ij}&\le\exp(Cge^{\eta r_*}|t|-\eta d(i,j)),\nonumber\\
 \sum_j[e^{C|t|G}]_{ij}&\le e^{Cg|t|}.
 \label{eq:path-main}
\end{align}
The row-sum bound propagates a spatially uniform background, and the first bound estimates the propagation of an excess that is initially localized in a finite set. We need both of them because applying the pointwise bound to the uniform background would introduce the volume of the system into the constants.

\subsection{From energy moments to field tails}

The cutoffs in Secs.~\ref{sec:localization} and \ref{sec:digital} are expressed in terms of the field and the occupation, and Lemma~\ref{lem:weighted} also allows us to convert the energy moments into these variables. For this purpose, we write
\begin{equation}
 \phi_i^{2s}A_{i,s}^{-s/2}
 =\prod_{\nu=0}^{2s-1}\big(A_{i,s}^{\nu/4}\phi_iA_{i,s}^{-(\nu+1)/4}\big),
 \label{eq:telescope-main}
\end{equation}
with the factors ordered from left to right by increasing $\nu$. By bounding each factor with Lemma~\ref{lem:weighted}, we obtain $\phi_i^{4s}\preceq C^sA_{i,s}^s$. For the occupation, we have $n_i+1=(\pi_i^2+\phi_i^2+1)/2$, and the lemma bounds $A_{i,s}^r(n_i+1)A_{i,s}^{-r-1}$ for $0\le r<\lceil s/2\rceil$. Then, the analogous product of $k=\lceil s/2\rceil$ such factors gives $(n_i+1)^{2k}\preceq C^{2k}A_{i,s}^{2k}$, and by using the operator monotonicity of $x\mapsto x^{s/(2k)}$, we obtain $(n_i+1)^s\preceq C^sA_{i,s}^s$.

From the condition~\eqref{eq:initial-moment}, the $s$th root of the initial energy moment is at most $B s^\kappa$, and the shift in Eq.~\eqref{eq:shift-main} adds at most $Cs^4$. Therefore, by combining the two comparisons with the inequality~\eqref{eq:main-moment}, we obtain
\begin{align}
 \max_i\langle|\phi_i|^{4s}\rangle_{\rho(t)}^{1/(4s)}
    &\le C(s^{\kappa/4}+|t|),\label{eq:field-main}\\
 \max_i\langle(n_i+1)^s\rangle_{\rho(t)}^{1/s}
    &\le C(s^\kappa+|t|^4),
 \label{eq:occupation-main}
\end{align}
where $\langle A\rangle_\sigma=\tr(\sigma A)$. The bound on the field grows linearly in time, whereas the bound on the occupation grows as the fourth power. The reason is that at the energy $E$, the quartic potential restricts the field to $|\phi|\lesssim E^{1/4}$, while the occupation can be as large as the kinetic part of the energy. Therefore, we cut off the fields in the intersite bonds, rather than the occupation, in the spatial proof.

Finally, we consider the effect of the displacement operator itself. From $W_X^\dagger\phi_iW_X=\phi_i-v_i$ and $W_X^\dagger\pi_iW_X=\pi_i+u_i$, we have at every $i\in X$
\begin{equation}
 W_X^\dagger A_{i,s}W_X-A_{i,s}
 =2\mu_iu_i\pi_i+\mu_iu_i^2+V_i(\phi_i-v_i)-V_i(\phi_i) ,
 \label{eq:W-diff-main}
\end{equation}
which is linear in $\pi_i$ and at most cubic in $\phi_i$. Then, by using Lemma~\ref{lem:weighted}, we can ensure that the operator $A_{i,s}^r(W_X^\dagger A_{i,s}W_X)A_{i,s}^{-r-1}$ differs from the identity by at most $C_Wa_s^{-1/4}$ in norm for $0\le r<\lceil s/2\rceil$, where $C_W$ is a constant depending on the bound on the displacement amplitudes. By taking the product of $\lceil s/2\rceil$ such factors and using the same operator monotonicity, we obtain $W_X^\dagger A_{i,s}^sW_X\preceq(1+C_Wa_s^{-1/4})^sA_{i,s}^s$. From $a_s^{-1/4}=C_*^{-1/2}s^{-1}$, the prefactor is at most $e^{C_W/\sqrt{C_*}}$ independently of $s$. Also, we have $W_X^\dagger A_{i,s}^sW_X=A_{i,s}^s$ for $i\notin X$. An operator obtained by repeatedly evolving $W_X$ is still a single displacement operator conjugated by a product of time evolutions. Therefore, this prefactor enters its energy moments only once, and the inequality~\eqref{eq:main-moment} accounts for the forward and backward durations on both sides. As a result, the short-step argument of Sec.~\ref{sec:stationary-cone} applies for arbitrarily long times.

\section{From field moments to a light cone}
\label{sec:localization}

In this section, we prove Theorem~\ref{thm:general}. If we remove the bonds that leave a region containing the support of $W_X$, the time-evolved operator changes. For spin systems, the norm of each bond controls the successive commutators along a path from the source to the boundary. Here, even a single boundary term $J_{ij}\phi_i\phi_j$ has an infinite norm, and the moment bound~\eqref{eq:main-moment} allows us to assign it a finite strength at a given accuracy. Because a local displacement can produce large fields near $X$ while leaving distant sites almost unaffected, we use a field bound only in a shell surrounding $X$. The same choice of the shell allows the improvement for stationary states in Sec.~\ref{sec:stationary-cone}.

\subsection{Cost of changing a bond}

We first consider a single site $i$ in a state $\sigma$. Let us suppose that the $4s$th root of the $4s$th field moment at site $i$ is at most $Q$. Then, for the spectral projection $\Pi_i^{>L}=\Pi_{\{|\phi_i|>L\}}$ with $L>Q$, we have
\begin{equation}
 \tr(\sigma\Pi_i^{>L})
 \le L^{-4s}\tr(\sigma |\phi_i|^{4s})
 \le (Q/L)^{4s}.
 \label{eq:ex-tail}
\end{equation}
The inequality~\eqref{eq:ex-tail} bounds the probability of a large field in a measurement of $\phi_i$. However, in order to compare two time evolutions, we need the size of the omitted part of the generator, which still contains the factor $\phi_i\phi_j$. For this purpose, we introduce the cutoff function
\begin{equation}
 f_L(q)=\max\{-L,\min(q,L)\}.
 \label{eq:ex-cap}
\end{equation}
If both fields in a bond are cut off, all the factors commute, and the difference satisfies
\begin{align}
 |\phi_i\phi_j-f_L(\phi_i)f_L(\phi_j)|
 \le |\phi_i\phi_j|(\Pi_i^{>L}+\Pi_j^{>L}).
 \label{eq:ex-bond-difference}
\end{align}
For a bond with one cut-off field, only the corresponding projection appears. In both cases, a large value of the field at the other endpoint can amplify the error, and we therefore assume the field moment bound at \emph{both} endpoints of a modified bond.

The squared state norm of $\phi_i\phi_j\Pi_i^{>L}$ is $\langle\phi_i^2\phi_j^2\Pi_i^{>L}\rangle_\sigma$. The field operators at different sites commute, and hence we can evaluate it in their joint spectral representation. By adapting the argument of Ref.~\cite[Eq.~(2.10)]{LS}, we use the pointwise inequality
\begin{equation*}
 u^2v^2\mathbf 1_{\{|u|>L\}}
 \le L^{4-4s}(|u|^{4s}+|v|^{4s}),
\end{equation*}
which holds for $s\ge1$. Then, by using the field moment bounds at both endpoints and taking the square root, we obtain
\begin{equation}
 \|\phi_i\phi_j\Pi_i^{>L}\|_{\sigma,2}
 \le \sqrt{2}\,Q^2(Q/L)^{2s-2}.
 \label{eq:ex-bond}
\end{equation}
For $s\ge2$ and a sufficiently large fixed ratio $L/Q$, the error of a bond is at most $C|J_{ij}|Q^2e^{-cs}$. Note that this estimate includes the correlations between $i$ and $j$, and it costs only a finite moment order because the bond contains a single field from each site.

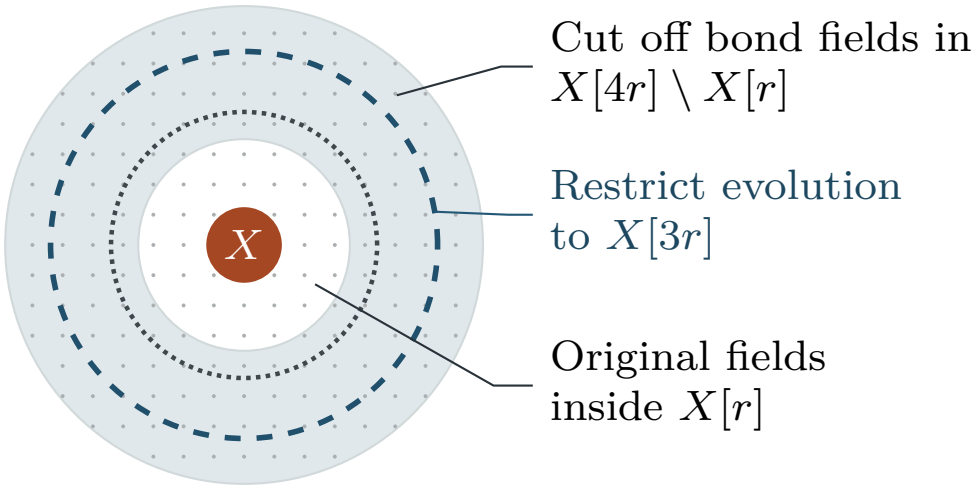
\begin{figure}[!htbp]
\centering
\begin{tikzpicture}[x=1cm,y=1cm,font=\footnotesize,>=Stealth]
  \fill[coneBlue!14] (0,0) circle(1.58);
  \fill[white] (0,0) circle(.70);
  \draw[gridgrey] (0,0) circle(1.58) (0,0) circle(.70);
  \begin{scope}
    \clip (0,0) circle(1.58);
    \foreach \x in {-1.6,-1.4,...,1.6}
     \foreach \y in {-1.6,-1.4,...,1.6}
       \fill[ink!39] (\x,\y) circle(.013);
  \end{scope}
  \draw[ink!90,line width=.85pt,densely dotted] (0,0) circle(.88);
  \draw[coneBlue!90!black,line width=1.05pt,dashed] (0,0) circle(1.28);
  \fill[coneRed] (0,0) circle(.25);
  \node[text=white] at (0,0) {$X$};
  \draw[thin,ink] (1.01,.99) -- (1.70,1.18) -- (1.91,1.18);
  \node[anchor=west,align=left] at (1.91,1.18) {Cut off bond fields in\\$X[4r]\setminus X[r]$};
  \draw[thin,coneBlue] (1.26,.22) -- (1.75,.20) -- (1.91,.20);
  \node[anchor=west,align=left,text=coneBlue!80!black] at (1.91,.20) {Restrict evolution\\to $X[3r]$};
  \draw[thin,ink] (.47,-.26) -- (1.65,-.93) -- (1.91,-.93);
  \node[anchor=west,align=left] at (1.91,-.93) {Original fields\\inside $X[r]$};
\end{tikzpicture}
\caption{Schematic picture of the localization of the time evolution. In the shaded shell $X[4r]\setminus X[r]$, each field in an intersite bond is cut off at $\pm L$. Between the inner cut (dotted) and the boundary of $X[3r]$ (dashed), all bonds are bounded. The onsite quartic terms are kept exactly everywhere.}
\label{fig:buffer}
\end{figure}

\subsection{Field cutoff in a shell and spatial cut}

In the following, we compare the time evolution under $H$ with those under three other Hamiltonians. Let $S=X[4r]\setminus X[r]$ and $Z=X[3r]$, where $r$ is larger than the interaction range. We denote by $K$ the Hamiltonian obtained by replacing $\phi_i$ with $f_L(\phi_i)$ for $i\in S$ in all intersite couplings, while keeping the onsite potentials and kinetic terms exactly. We denote by $K_Z$ and $H_Z$ the subset Hamiltonians of $K$ and $H$ on $Z$. For a bounded operator $O$ supported on $X$, we consider the sequence
\begin{equation}
 \tau_H^t(O)\ \longrightarrow\ \tau_K^t(O)
 \ \longrightarrow\ \tau_{K_Z}^t(O)
 \ \longrightarrow\ \tau_{H_Z}^t(O).
 \label{eq:ex-comparisons}
\end{equation}
The first and the last steps change the field variables and require moment estimates, and together they bring the approximation back to the original subset Hamiltonian. The middle step is a spatial cut and is estimated in operator norm.

For the changes of the field variables, we must specify the states on which the discarded terms act. Let $G$ be $H$ or $H_Z$, let $K_G$ be the corresponding Hamiltonian with cut-off fields, and write $U=e^{-\ii Gu}$ and $V=e^{-\ii K_Gu}$ for $u\ge0$. The difference $U^\dagger O U-V^\dagger O V$ contains two differences of unitaries. In the forward difference $(U-V)\rho^{1/2}$, the Duhamel formula applies $G-K_G$ to $e^{-\ii Gv}\rho^{1/2}$ with $0\le v\le u$. In the backward difference, the right input is $OU\rho^{1/2}$, and $G-K_G$ acts on $e^{\ii Gv}O e^{-\ii Gu}\rho^{1/2}$. Both are states reached by the original dynamics with at most one insertion of $O$. For $G=H_Z$, these are exactly the two states that the last step in Eq.~\eqref{eq:ex-comparisons} requires. The discarded terms always act on states evolved by the original dynamics, and hence we can use the same moment bound for the full and the subset Hamiltonians.

We next consider the spatial cut. An edge crossing the boundary of $Z$ has both endpoints in $S$, and its norm is at most $|J_{ij}|L^2$. By the Duhamel formula, its influence is given by the commutator of $O$ with this edge evolved backward in $Z$. Because the Hamiltonian deep inside $Z$ still has unbounded couplings, we remove a second set of edges, those crossing the boundary of $X[r+2r_*]$. In the disconnected system, an evolved outer edge stays outside the inner region and commutes with $O$ exactly. By restoring the inner edges, we obtain a second Duhamel integral, in which we need to bound the commutator between an inner edge and an outer edge. Their facing factors lie in the shell where \emph{all} edges are bounded (see Fig.~\ref{fig:buffer}).

In the interaction picture of the onsite terms, these bounded edges keep their supports and norms. A path of $k$ edges has length at most $kr_*$, its time integral gives $|t|^k/k!$, and the sum over the next edge along the path gives at most $2gL^2$. For $r\ge8r_*$, the two cuts are separated by at least $r$, and weighting the path expansion by an exponential in this separation gives the factor
\begin{equation}
 \exp\big(Cg|t|L^2-cr\big).
 \label{eq:ex-buffer-scale}
\end{equation}
The two time integrals and the sums over the boundary edges give the prefactor $C g^2 t^2 L^4 |X[5r]|^2$ (see Appendix~\ref{app:locality}). This estimate bounds how fast a signal crosses the shell, however strong the dynamics in the interior and the exterior may be. Note that the onsite energy at the cutoff would be of order $L^4$, but the propagation rate across the shell involves only $L^2$ because the onsite evolution preserves every spatial support.

\subsection{Proof of the cubic light cone}

We take $O=W_X$ in Eq.~\eqref{eq:ex-comparisons}. Each state on which the discarded terms act in the two time directions is obtained by full or subset evolutions of total duration at most $2|t|$ with at most one insertion of $W_X$. The displacement $W_X$ translates the field and the momentum at each site of $X$ by bounded amounts, and hence the moment bound gives the common field scale
\begin{equation}
 Q=C\big[s^{\kappa/4}+1+|t|\big]
 \label{eq:ex-Qt}
\end{equation}
for all these states. We emphasize that the bound $Q$ concerns an individual field in the actual state, and hence we do not need a joint occupation cutoff on all the oscillators, which would introduce the system size through a union bound over the lattice even for a single local operator.

We choose $L=CQ$ and sum the inequality~\eqref{eq:ex-bond} over all bonds incident to $S$, whose total absolute coupling is at most $g|S|$. Then, the error of the field changes is bounded by $Cg|t|\,|X[5r]|Q^2e^{-cs}$, while the error of the spatial cut contains the exponential factor~\eqref{eq:ex-buffer-scale}. By taking
\begin{equation}
 r=\left\lceil C(1+|t|)Q^2\right\rceil,
 \label{eq:ex-r-general}
\end{equation}
we make both errors exponentially small in $s$, up to the displayed prefactors. Here, because $Q^2$ grows at least as $s^2$ for $\kappa\ge4$, we can choose the constant in Eq.~\eqref{eq:ex-r-general} such that $cr-Cg|t|L^2\ge cs$ for all $s\ge2$. The volume factor satisfies $|X[5r]|\le C(1+r_0+5r)^D$, and its logarithm, together with the logarithms of the time and cutoff factors, is absorbed by choosing $s$ as a sufficiently large constant times $\mathcal L_{\epsilon,t}$ in Eq.~\eqref{eq:log}. After the three steps, $O$ evolves only under $H_{X[3r]}$, and hence by setting $R=3r$, we prove the inequalities~\eqref{eq:main-general} and \eqref{eq:main-cubic}. This completes the proof of Theorem~\ref{thm:general} (see Appendix~\ref{app:locality} for the details).

From the proof, we can see the origin of each power in the radius. For fixed $r_0$ and error, $s$ grows logarithmically with $|t|$, and the second term in Eq.~\eqref{eq:ex-Qt} eventually dominates. Then, the field contributes two powers of time through the two endpoints of a bond, and the time integral of the propagation rate gives the third. At fixed $t$ and increasing accuracy, the first term dominates, which gives $R=O(\log^{\kappa/2}(1/\epsilon))$. These powers come from the spatially uniform choice of $Q$ along the whole trajectory. In the next section, we obtain a sharper estimate by applying the field bound to short time steps on the same stationary background.

\section{Locality on a stationary background}
\label{sec:stationary-cone}

In this section, we prove Theorem~\ref{thm:stationary}. In a stationary state, the moments of every individual field are independent of time, and one might naively expect that the initial field scale can be used in Eq.~\eqref{eq:ex-buffer-scale} over the whole time interval. The difficulty lies in the backward difference in Sec.~\ref{sec:localization}. There, the state has been acted on by the local operator, and even if $\rho$ is an eigenstate of $H$, a displacement generally maps it to a superposition of different energies. Moreover, $\rho$ is in general not stationary under $H_Z$ because the boundary bonds are removed. The key point of our construction is that we use the stationarity only for the full time evolution, i.e., when we add the errors of the short steps, and we obtain the field scale in each short step from the spatial propagation estimate of the energy moments.

\subsection{Short step far from a previous disturbance}

Let $Y$ be the support of the approximation after some elapsed time. The operator at this stage has the form
\begin{equation}
 O=\mathcal U^\dagger W_X\mathcal U,
 \label{eq:ex-history}
\end{equation}
where $\mathcal U$ is a product of time evolutions under the original subset Hamiltonians with total duration at most $T$. Let $G=H$ or $H_Z$, and $0\le u,v\le1$. Before the insertion of $O$, the state $e^{-\ii Gu}\rho e^{\ii Gu}$ has the moments of $(h_i+a_s)^s$ bounded by $(Cs^\kappa)^s$ at every site. Right after the insertion, the same bound holds for $i\notin Y$ because $O$ commutes with $h_i$ there and $O^\dagger O=1$, irrespective of the correlations across the boundary of $Y$. Inside $Y$, the state is obtained from $\rho$ by evolutions of total duration at most $2T+u\le 2T+1$ and a single displacement operator, and the long-time moment bound gives $C(s^{\kappa/4}+1+T)^4$ for the $s$th root of the energy moment.

The last backward evolution lasts at most a unit time, and the short-time bound~\eqref{eq:spatial-main} for this evolution has a propagation matrix decaying as $e^{-\eta d(i,j)}$ for a fixed $\eta>0$, multiplied by a factor bounded by $C^s$. We bound the contribution of the uniform background by the row sum of this matrix, and the excess at the sites in $Y$ contributes at most $|Y|e^{-\eta d(i,Y)}$ times the largest excess. Then, relative to the scale $(Cs^\kappa)^s$, the contribution from $Y$ is bounded by
\begin{equation}
 |Y|e^{-\eta d(i,Y)} C^s(2+T)^{4s}.
 \label{eq:ex-screen}
\end{equation}
Here, $T$ enters through the possible excess in the interior, and the short evolution in the exterior gives the spatial decay. If
\begin{equation}
 d(i,Y)\ge C\big[s\log(2+T)+\log(2+|Y|)\big],
 \label{eq:ex-separation}
\end{equation}
the right-hand side of Eq.~\eqref{eq:ex-screen} is bounded by one, and the $4s$th root of the $4s$th field moment at site $i$ is at most $C s^{\kappa/4}$. This estimate holds for the backward input with both $G=H$ and $G=H_Z$. For the forward input, which contains no displacement, the same bound follows directly from the short-time comparison.

We place the inner edge of the shell with cut-off fields at the distance $r$ from $Y$. The other endpoint of a modified bond can be closer to the source by $r_*$, and hence we require that $r-r_*$ exceed the distance in the condition~\eqref{eq:ex-separation}. Then, for a short step, we can take
\begin{equation}
 L=C s^{\kappa/4}
 \label{eq:ex-short-L}
\end{equation}
in every shell. A shell of width of order $s^{\kappa/2}$ controls the propagation across the bounded bonds for $u\le1$. For $s$ proportional to $\mathcal L_{\epsilon,t}$, the term $s\log(2+|t|)$ in the condition~\eqref{eq:ex-separation} is $O(s^2)$. From $\kappa/2\ge2$, the same width also lets the field moments return to the background scale before the Lieb-Robinson bound for bounded bonds is applied, up to the last time step. For $\kappa=4$, the strength of the bonds with cut-off fields grows as $s^2$, which gives the squared logarithm in Theorem~\ref{thm:stationary}.

\subsection{Accumulation of errors under the full evolution}

\begin{figure}[b]
\centering
\begin{tikzpicture}[x=.98cm,y=.77cm,font=\footnotesize,>=Stealth]
 \foreach \x in {-2.55,-1.81,-1.07,-.33,.33,1.07,1.81,2.55}{
   \draw[gridgrey,densely dotted] (\x,-.23)--(\x,3.22);
 }
 \foreach \j/\v/\lab in {0/.33/0,1/1.07/u,2/1.81/{2u},3/2.55/{3u}}{
   \node[anchor=east] at (-2.85,\j) {$\lab$};
   \draw[coneBlue,line width=1.35pt] (-\v,\j)--(\v,\j);
   \draw[coneBlue] (-\v,\j-.10)--(-\v,\j+.10)
                  (\v,\j-.10)--(\v,\j+.10);
   \node[anchor=west] at (2.77,\j) {$X_{\j}$};
 }
 \draw[coneRed,line width=2.15pt] (-.33,0)--(.33,0);
 \draw[<->,ink,thin] (1.81,2.55)--(2.55,2.55) node[midway,below=1pt,fill=white,inner sep=.5pt] {$3r$};
 \node[anchor=east,font=\scriptsize] at (-2.83,3.53) {Time};
 \node[anchor=west,font=\scriptsize] at (2.75,3.53) {Support};
\end{tikzpicture}
\caption{Step-by-step approximation on a stationary background, drawn for an interval $X_0=X$. Each row shows the support of $O_j$ at the indicated time. The conjugation by the time evolution under the original Hamiltonian on $X_j=X_{j-1}[3r]$ adds a layer of width $3r$ on each side, with the same $r$ at every step. By stationarity, the errors made at earlier rows keep their norm.}
\label{fig:iteration}
\end{figure}
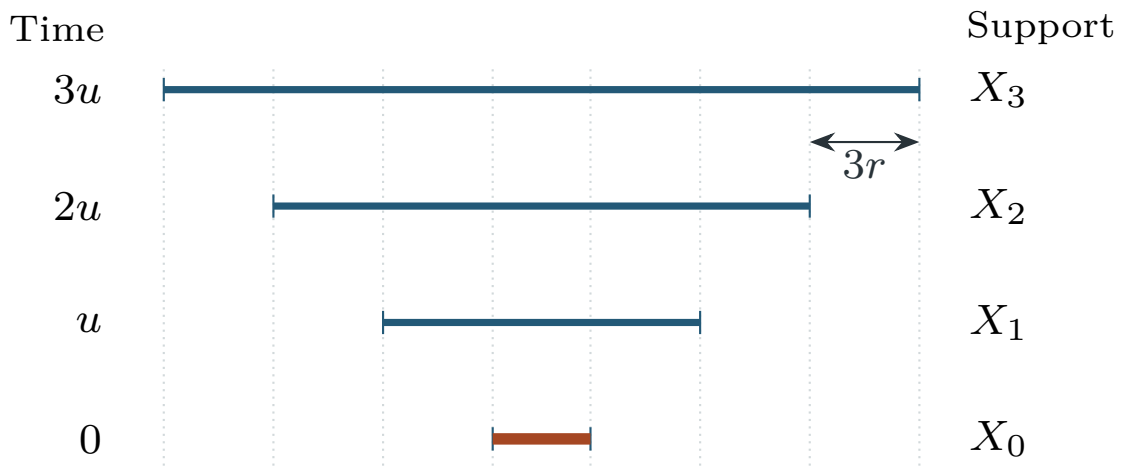

Following the step-by-step approximation of Ref.~\cite{KS}, we take $t>0$, $m=\max\{1,\lceil t\rceil\}$, and $u=t/m$. Starting from $X_0=X$, we define $X_j=X_{j-1}[3r]$ and
\begin{equation}
 V_j=e^{-\ii u H_{X_j}},\quad
 O_0=W_X,\quad O_j=V_j^\dagger O_{j-1}V_j .
 \label{eq:ex-step-product}
\end{equation}
The supports are shown in Fig.~\ref{fig:iteration} for an interval.

By iterating the conjugations, we have $O_j=(V_1\cdots V_j)^\dagger W_X(V_1\cdots V_j)$. Thus, $O_j$ contains a single physical displacement, regardless of the number of steps, and all the other factors are time evolutions under the original subset Hamiltonians. In the notation of Eq.~\eqref{eq:ex-history}, the product $\mathcal U=V_1\cdots V_j$ has total duration $ju\le t$. This structure relies on the last step in Eq.~\eqref{eq:ex-comparisons}, which replaces the evolution with cut-off fields by the original one. If $O_j$ contained evolutions with cut-off fields, we would need moment estimates along their trajectories as well.

Let $D_j=\tau_H^{ju}(W_X)-O_j$. By subtracting Eq.~\eqref{eq:ex-step-product} from the exact time evolution, we obtain
\begin{align}
 D_j={}&\tau_H^u(D_{j-1})
 +\tau_H^u(O_{j-1})-\tau_{H_{X_j}}^u(O_{j-1}).
 \label{eq:ex-telescope}
\end{align}
The last two terms are the one-step comparison above. For the first term, we use
\begin{align}
 \|\tau_H^u(D)\|_{\rho,2}^2
 &=\tr\!\left[e^{-\ii Hu}\rho e^{\ii Hu}D^\dagger D\right]
 =\|D\|_{\rho,2}^2,
 \label{eq:ex-isometry}
\end{align}
where the last equality follows from the stationarity of $\rho$. Thus, an error made at a previous step is carried forward by one more step without increase. Note that no stationarity under $H_{X_j}$ is needed.

From $X_j\subseteq X[3jr]$, every shell lies in a ball of radius $r_0+(3m+5)r$, and the logarithm of its volume is $O(\log(2+r_0)+\log(2+t)+\log(2+s))$ for $r=O(s^{\kappa/2})$. Therefore, a single value of $r$ suffices up to the last step. Adding the errors of $m$ steps costs another $\log m$ in the choice of $s$. Both contributions are absorbed in $s=\lceil K\mathcal L_{\epsilon,t}\rceil$ with a constant $K$ independent of $t$, $r_0$, $\epsilon$, and the volume of $\Lambda$. In Appendix~\ref{app:locality}, we show in which order the constants are fixed so that the separation condition and the total accuracy hold simultaneously. With $\mathcal U_R=V_1\cdots V_m$, the final operator is supported on $X[3mr]$, and the radius $3mr=O((1+t)\mathcal L_{\epsilon,t}^{\kappa/2})$ gives the inequality~\eqref{eq:main-almost}. By reversing the signs of all evolution times, we obtain the result for $t<0$. This completes the proof of Theorem~\ref{thm:stationary}.

\subsection{Response of a distant probe and local quench}

Both constructions also apply to $W_X^\dagger$, whose displacement has the same magnitude, with the same radii and unitaries. If $D$ denotes the difference between $\tau_H^t(W_X)$ and its local approximation, we thus have $\|D\rho^{1/2}\|_2,\|D^\dagger\rho^{1/2}\|_2\le\epsilon$. Let $B_Y$ be a bounded self-adjoint operator supported outside $X[R]$, which commutes with the local approximation. The two error bounds control the two orderings in the trace. For example, we have
\begin{equation}
 |\tr(\rho B_YD)|\le\|B_Y^\dagger\rho^{1/2}\|_2
                         \|D\rho^{1/2}\|_2
 \le \epsilon\|B_Y\|.
 \label{eq:ex-readout}
\end{equation}
The other ordering is treated in the same way, which proves the inequality~\eqref{eq:main-comm}. Operationally, let us suppose that a weak pulse $e^{-\ii\theta B_Y}$ is applied to the initial state and that the real and imaginary parts of $W_X$, which are Hermitian observables, are measured after the time $t$. The derivative of the signal at $\theta=0$ is $\ii\tr\rho[B_Y,\tau_H^t(W_X)]$, and its absolute value is at most $2\epsilon\|B_Y\|$. Note that the bound holds for a probe arbitrarily far outside $X[R]$, with no assumption on $B_Y$ other than its boundedness.

For a stationary state, Theorem~\ref{thm:stationary} also applies to a local quench. We prepare $W_X\rho W_X^\dagger$ at time zero, let it evolve under $H$, and measure the state outside $X[R]$. By stationarity, the evolved state is exactly
\begin{equation}
 e^{-\ii Ht}W_X\rho W_X^\dagger e^{\ii Ht}
 =\tau_H^{-t}(W_X)\rho\,\tau_H^{-t}(W_X)^\dagger .
 \label{eq:ex-quench}
\end{equation}
We apply the inequality~\eqref{eq:main-stationary} at time $-t$ and denote the local approximation by $W_R=\mathcal U_R^\dagger W_X\mathcal U_R$. The operators $\tau_H^{-t}(W_X)\rho^{1/2}$ and $W_R\rho^{1/2}$ both have unit Hilbert--Schmidt norm. By writing the difference of the two density matrices as a sum of two products, each containing the difference of these operators, we bound its trace norm by $2\epsilon$. The reduced state of $W_R\rho W_R^\dagger$ outside $X[R]$ is equal to that of $\rho$ because $W_R$ acts only on the traced-out degrees of freedom. By the contractivity of the trace norm under the partial trace, the reduced state outside $X[R]$ differs from its stationary value by at most $2\epsilon$. This bound applies to all bounded measurements outside $X[R]$, including those on disconnected sets of sites.

For a pure ground state $\Omega$ with energy $E_0$, we have $e^{-\ii Ht}W_X\Omega=e^{-\ii E_0t}\tau_H^{-t}(W_X)\Omega$. Up to this phase, Theorem~\ref{thm:stationary} gives a unitary supported on $X[R]$ that reproduces the disturbed vector within the error $\epsilon$, where the radius is determined by the moments of the undisturbed ground state and by the displacement amplitude. Therefore, for the ground states covered by Appendix~\ref{app:ground}, the radius $O((1+|t|)\mathcal L_{\epsilon,t}^2)$ controls all bounded measurements outside the region.

\section{Error at a given distance}
\label{sec:accuracy}

Theorems~\ref{thm:general} and \ref{thm:stationary} give the radius needed for a given error, which is the relevant quantity when we choose a simulation region. On the other hand, for a signal at a distant site, one fixes the distance and asks for the error. In this section, we derive the corresponding spatial tails, and we also treat the case in which only one local energy moment is known.

We first assume the condition~\eqref{eq:initial-moment} at all orders. For an integer $R$, we consider approximations of the form $U^\dagger W_X U$ with a unitary $U$ supported on $X[R]$. An approximation at a radius $R'\le R$ is also admissible at $R$, which allows us to invert the stationary light cone. Let
\begin{equation}
 \epsilon_R=C(2+|t|)(2+r_0)
 \exp\!\left[-c\left(\frac{R}{1+|t|}\right)^{2/\kappa}\right],
 \label{eq:accuracy-inversion}
\end{equation}
where the prefactor is chosen larger than the constant inside the logarithm in Eq.~\eqref{eq:log}. If $\epsilon_R<1/2$, then $\mathcal L_{\epsilon_R,t}\le c[R/(1+|t|)]^{2/\kappa}$, and the inequality~\eqref{eq:main-almost} gives $R'\le R$ for sufficiently small $c$. Therefore, the error at the distance $R$ is bounded by Eq.~\eqref{eq:accuracy-inversion} up to a constant factor. If $\epsilon_R\ge1/2$, we take the identity as the local unitary and use $\|\tau_H^t(W_X)-W_X\|_{\rho,2}\le2$, which is covered by increasing the prefactor.

For general initial states, the inequality~\eqref{eq:main-cubic} gives the same spatial tail for $R\ge C_0(1+|t|)^3$ because this condition implies
\begin{equation}
 1+|t|\le C_0^{-1/2}\sqrt{R/(1+|t|)}.
\end{equation}
For the above choice of $\epsilon_R$, the term $\mathcal L_{\epsilon_R,t}^{\kappa/4}$ in the inequality~\eqref{eq:main-cubic} is also bounded by a small multiple of $\sqrt{R/(1+|t|)}$. Therefore, for large $C_0$ and small $c$, the sufficient radius is at most $R$. The commutator expectation for a probe supported at a distance larger than $R$ obeys the same stretched-exponential bound multiplied by $2\|B_Y\|$, as in the inequality~\eqref{eq:main-comm}. In particular, for $\kappa=4$, the spatial decay is exponential in $\sqrt{R/(1+|t|)}$, and the polynomial prefactor determines from which distance this bound improves on the trivial one.

How the radius grows in time depends on how the required accuracy changes with time. Let us suppose that $X$ is fixed and the tolerated error is $(2+|t|)^{-b}$ for a fixed $b>0$. Then, $\mathcal L_{\epsilon,t}$ is bounded by a constant times $(1+b)\log(2+|t|)$. Increasing $b$ changes the radius increment in a short step, but the leading powers of $|t|$ in the two radii stay the same.

If we require $\epsilon=\exp[-|t|^b]$ at large $|t|$, then $\mathcal L_{\epsilon,t}$ is of order $|t|^b$, and the sufficient radii behave as
\begin{align}
 R_{\rm general}&=O\big(|t|^{1+2\max\{1,b\kappa/4\}}\big),\nonumber\\
 R_{\rm stationary}&=O\big(|t|^{1+b\kappa/2}\big).
 \label{eq:accuracy-time-target}
\end{align}
For $b\kappa/4<1$, the field scale for general states is determined by the elapsed time. For $b\kappa/4>1$, the moment order needed to suppress the discarded field tail costs more than the field growth during the time, and the two radii have the same leading exponent. Therefore, a comparison of light cones should specify how the accuracy is fixed. The stationary light cone is almost linear at a fixed or an inverse-polynomial accuracy.

Note that inverting Theorem~\ref{thm:general} gives a restricted region inside $X[R]$. The subset Hamiltonian on a larger region is different, and its error is in general not monotone in the support. Therefore, we fix the region $X[R]$ directly in Appendix~\ref{app:accuracy}, where we also consider the case in which only one finite moment is known. At fixed time and support, a single onsite energy moment of order $s\ge4$ with $s>D+1$ gives an error of order $R^{D-s+1}$ in this construction, and by choosing the order after fixing $R$, we recover the stretched-exponential decay under the condition~\eqref{eq:initial-moment}.

\section{Energy moments in several regions}
\label{sec:regional}

The local energies at different sites commute and can be measured jointly. The single-site estimate controls each of them separately, but it loses the information on where the initially excited sites are located relative to the measured regions. For instance, if only one site carries a large initial excitation, a bound on the maximum over sites assigns this excitation to all the measurements from the beginning. In this section, we derive an estimate that keeps the distances to the initial energies until the last step and applies to arbitrary products of regional energies, including overlapping regions. Note that Theorems~\ref{thm:general} and \ref{thm:stationary} do not use this estimate.

\subsection{Products of shifted energies}

We fix an integer $s\ge1$ and distribute $s$ energy factors over the sites, with $r_i\ge0$ factors at site $i$ and $\sum_i r_i=s$. We define
\begin{equation}
 \mathsf E_{\mathbf r}=\prod_i A_{i,s}^{r_i},\quad A_{i,s}=h_i+a_s .
 \label{eq:reg-product}
\end{equation}
Every site uses the shift for the total order $s$, even if only one factor is placed there, so that the shift does not change when a power moves from one site to another. Because all the factors commute, the product is a positive operator in their joint spectral representation, and the weighted arithmetic--geometric mean inequality bounds it by $\sum_i(r_i/s)A_{i,s}^{s}$. Therefore, the mixed moment is finite for a state with finite single-site moments of order $s$.

The single-site argument extends to these products. A bond acts on at most two of the factors, and Lemma~\ref{lem:weighted} controls this action uniformly in the number of sites that carry factors and in how the $s$ factors are distributed over them.

\subsection{Action of a bond on the product}

The onsite Hamiltonians commute with the product. For a bond $ij$, the Leibniz rule gives
\begin{align}
 [\phi_i\phi_j,\mathsf E_{\mathbf r}]
 &=\Big([\phi_i,A_{i,s}^{r_i}]\,\phi_jA_{j,s}^{r_j}
   +A_{i,s}^{r_i}\phi_i\,[\phi_j,A_{j,s}^{r_j}]\Big)\nonumber\\
 &\quad\times\prod_{k\ne i,j}A_{k,s}^{r_k} .
 \label{eq:reg-leibniz}
\end{align}
When the commutator $[\phi_i,A_{i,s}^{r_i}]$ is expanded as in Eq.~\eqref{eq:moment-current-main}, the first term becomes $2\ii\mu_i$ times a sum of $r_i$ products $A_{i,s}^{l}\pi_iA_{i,s}^{r_i-1-l}\phi_jA_{j,s}^{r_j}\prod_{k\ne i,j}A_{k,s}^{r_k}$, $0\le l<r_i$. This term vanishes for $r_i=0$, whereas $r_j=0$ is allowed. As in the single-site case, we place a positive operator on both sides, now
\begin{equation}
 \Xi=A_{i,s}^{(r_i-1/2)/2}A_{j,s}^{(r_j+1/4)/2}\prod_{k\ne i,j}A_{k,s}^{r_k/2} .
\end{equation}
The factors at the other sites cancel exactly. Those at $i$ and $j$ become $A_{i,s}^{r}\pi_iA_{i,s}^{-r-1/2}$ with $r=l-r_i/2+1/4$ and $A_{j,s}^{r'}\phi_jA_{j,s}^{-r'-1/4}$ with $r'=-r_j/2-1/8$, which are bounded by Lemma~\ref{lem:weighted}. Therefore, the expectation of each product is at most a constant times that of $A_{i,s}^{r_i-1/2}A_{j,s}^{r_j+1/4}\prod_{k\ne i,j}A_{k,s}^{r_k}$. By factoring out $A_{i,s}^{r_i-1}A_{j,s}^{r_j}$, we are left with $A_{i,s}^{1/2}A_{j,s}^{1/4}$, which is at most $A_{i,s}+A_{j,s}$ in the joint spectral representation, where we use $A_{i,s},A_{j,s}\ge1$. Thus, for every vector $\psi$ with finite moments, the first term in Eq.~\eqref{eq:reg-leibniz} satisfies
\begin{align}
 &\Big|\Big\langle\psi,J_{ij}[\phi_i,A_{i,s}^{r_i}]\,\phi_jA_{j,s}^{r_j}
   \prod_{k\ne i,j}A_{k,s}^{r_k}\psi\Big\rangle\Big|\nonumber\\
 &\qquad\le Cr_i|J_{ij}|\,\big\langle\psi,\big(\mathsf E_{\mathbf r}
     +\mathsf E_{\mathbf r-\mathbf e_i+\mathbf e_j}\big)\psi\big\rangle ,
 \label{eq:reg-transfer}
\end{align}
where $\mathbf e_i$ denotes the unit vector at site $i$. The second monomial on the right-hand side moves one power from $i$ to $j$. All the exponents remain integers, so that the hierarchy contains only integer powers of the onsite energies.

We treat the second term in Eq.~\eqref{eq:reg-leibniz} in the same way with $i$ and $j$ exchanged. It contributes, for example, to the evolution of $A_{i,2}A_{j,2}$ if the two measured sites are connected by the bond $ij$. Here, the commutator of the bond with $\mathsf E_{\mathbf r}$ is anti-Hermitian, and hence the bounds on its two terms give an operator inequality. By summing over the bonds and using $\sum_ir_i=s$ and $\sum_jG_{ij}\le g$, we obtain
\begin{align}
 \pm\ii[H,\mathsf E_{\mathbf r}]\preceq{}
 Csg\mathsf E_{\mathbf r}
 +C\sum_{i,j:\,r_i>0}G_{ij}r_i\,
          \mathsf E_{\mathbf r-\mathbf e_i+\mathbf e_j}.
 \label{eq:reg-closure}
\end{align}
The energy projections of Appendix~\ref{app:moments} commute with all the monomials in this estimate, which justifies the time derivatives before the projections are removed.

\subsection{Spatial spreading of regional energies}

The integral inequality corresponding to Eq.~\eqref{eq:reg-closure} has nonnegative coefficients. In order to solve it, we represent the distribution $\mathbf r$ by the monomial $\prod_i x_i^{r_i}$ in commuting scalar variables. Moving one power from $i$ to $j$ with the prefactor $r_i$ acts on this monomial as $x_j\partial_{x_i}$. Therefore, the transfer part of the comparison is solved by evolving each $x_i$ according to $\dot x_i=C\sum_jG_{ij}x_j$ and substituting the solution into the original polynomial, and the common diagonal part gives the factor $e^{Csg|t|}$. Let $K_t=e^{C|t|G}$, and for a region $X$, let $A_{X,s}=\sum_{i\in X}A_{i,s}$. Here, the expansion of the following product has only nonnegative coefficients even if some regions coincide. Therefore, we obtain
\begin{align}
 \!\tau_H^t\!\left(\prod_{b=1}^s A_{X_b,s}\right)
 \preceq e^{Csg|t|}\prod_{b=1}^s
   \left[\sum_{i\in X_b}\sum_j(K_t)_{ij}A_{j,s}\right].\!
 \label{eq:reg-regions}
\end{align}
The left-hand side is evolved by the full Hamiltonian, whereas all the energies on the right-hand side are evaluated at the initial time. Note that the product form is a comparison of positive moments and does not assume statistical independence between sites.

As an example, we consider two sites connected only by a bond of magnitude $g>0$ and the product $A_iA_j$ with $A_i=A_{i,2}$ and $A_j=A_{j,2}$. With $x=Cg|t|$, the diagonal and off-diagonal entries of $K_t$ are $\cosh x$ and $\sinh x$, and the inequality~\eqref{eq:reg-regions} gives
\begin{align}
 \tau_H^t(A_i A_j)
 \preceq e^{2Cg|t|}\big[&
      \cosh(2x)A_iA_j\nonumber\\
      &+\tfrac12\sinh(2x)(A_i^2+A_j^2)\big].
 \label{eq:reg-two}
\end{align}
The first term contains the actual joint moment of the initial energies. The second term, whose coefficient vanishes at $t=0$, describes a single excited oscillator that affects both measured factors. By the Markov inequality for the two commuting energies, the joint probability that the two onsite energies exceed $E_i,E_j>0$ is bounded by the expectation of the right-hand side divided by $(E_i+a_2)(E_j+a_2)$, which is determined by the initial joint distribution of the two local energies. A bound in terms of the largest second moment would not distinguish the two contributions in Eq.~\eqref{eq:reg-two}.

For a larger region $X$, we can also identify how the initial energies outside $X$ enter a short-time measurement of $A_{X,s}$. We denote by $\partial_{r_*}X$ the set of sites in $X$ within the interaction range from the complement. For $j\in X$, the column-sum bound gives $\sum_{i\in X}(K_t)_{ij}\le e^{Cg|t|}$. For $j\notin X$, every path from $j$ into $X$ crosses an edge whose inner endpoint $z$ belongs to $\partial_{r_*}X$. In order to sum these paths, we set all the bonds crossing the boundary to zero in $G$ and denote the resulting matrix by $G_0$. The Duhamel formula for $e^{C|t|G}-e^{C|t|G_0}$ places the crossing term $C(G-G_0)$ between two propagators. We sum over the final site in $X$ with the column sum of $e^{CuG_0}$, and at the other end, we use the inequality~\eqref{eq:path-main} and $d(y,j)\ge d(z,j)-r_*$ for the outer endpoint $y$ adjacent to $z$. For $|t|\le1$, the resulting coefficient satisfies
\begin{equation}
 \sum_{i\in X}(K_t)_{ij}
 \le C_\eta g |t|\sum_{z\in\partial_{r_*}X}
            e^{-\eta d(z,j)},\quad j\notin X .
 \label{eq:reg-boundary}
\end{equation}
The inequality~\eqref{eq:reg-boundary} gives a short-time bound in terms of the initial shifted energy in $X$ and the initial energies outside $X$ with weights decaying away from its boundary. However, the internal bonds also change the sum of the onsite energies in $X$ because their interaction energies are not included in the sum. For this reason, the factor $e^{Csg|t|}$ in the inequality~\eqref{eq:reg-regions} remains even if all the measured regions coincide. On the other hand, in hopping models, the conservation of the particle number allows a short-time change only through the boundary~\cite{KVS}.

As an application, we consider an energy measurement whose resolution is coarser than a single site. We set $X_b=Y$ for all $b$, with a nonempty region $Y$, and divide the measured energy by $|Y|$. By taking the expectation of the inequality~\eqref{eq:reg-regions} and applying the triangle inequality in $L^s$ of the joint distribution of the initial $A_{j,s}$, we obtain
\begin{align}
\!\left\langle\tau_H^t\!\left[
       (A_{Y,s}/|Y|)^s\right]\right\rangle^{1/s}
\le \frac{e^{Cg|t|}}{|Y|}
       \sum_{i\in Y,j}(K_t)_{ij}\,
           \langle A_{j,s}^{s}\rangle^{1/s}.\!
 \label{eq:reg-average}
\end{align}
The right-hand side requires only the local energy moments at the initial time. A site with an unusually large moment enters with its own weight, which is estimated by the inequality~\eqref{eq:reg-boundary} if the site is outside $Y$. If the initial bound is uniform, $\langle A_{j,s}^s\rangle^{1/s}\le C s^{\kappa}$, the row sum of $K_t$ bounds the right-hand side by $C e^{C g|t|}s^\kappa$, independently of the size and shape of $Y$. Then, the Markov inequality bounds the probability that the measured average $|Y|^{-1}\sum_{i\in Y}h_i$ exceeds $E>0$ by $[C e^{Cg|t|}s^\kappa/(E+a_s)]^s$ for every integer $s\ge1$. This bound does not improve with $|Y|$, because energy fluctuations shared by all the sites of $Y$ can survive the averaging.

\section{Examples of initial states and higher-degree onsite potentials}
\label{sec:applications}

We now give two classes of states that satisfy the moment condition~\eqref{eq:initial-moment}, and we extend the results to onsite polynomials of higher degree. For a quench specified in the harmonic basis, the initial occupation distribution is known, even if the eigenstates of the quartic Hamiltonian are not.
For ground states and low-energy stationary states of the interacting model, the situation is the opposite: the states are stationary, but their occupation distributions are generally unknown.

\subsection{Initial states specified in the harmonic basis}

A sufficient condition is that $\sup_i\tr(\rho e^{\theta n_i})<\infty$ for a fixed $\theta>0$, uniformly in the volume. Indeed, the maximum of $x^p e^{-\theta x}$ over $x\ge0$ is $(p/(e\theta))^p$, and by taking $x=n_i+1$ in the spectral measure, we obtain
\begin{equation}
 \big[\tr\rho(n_i+1)^p\big]^{1/p}
 \le \frac{p}{e\theta}
       \big[e^\theta\tr(\rho e^{\theta n_i})\big]^{1/p}.
 \label{eq:apps-exponential}
\end{equation}
Thus, $\kappa_n=1$ is admissible, and Eq.~\eqref{eq:kappa-main} gives $\kappa=4$. A tail bound $\Pr_\rho(n_i\ge k)\le C e^{-c k}$ gives the exponential moment for any $0<\theta<c$ by summing the geometric series. Note that this condition involves only measurements at the initial time, and the subsequent growth of the occupation is included in the time dependence of the radius in Theorem~\ref{thm:general}.

For example, the harmonic coherent state $|\alpha_i\rangle$ has the Poisson occupation distribution with the generating function
\begin{equation}
 \langle e^{\theta n_i}\rangle_{\alpha_i}
   =\exp\!\left[|\alpha_i|^2(e^\theta-1)\right].
 \label{eq:apps-coherent}
\end{equation}
Therefore, a product of coherent states with uniformly bounded amplitudes satisfies the condition with $\kappa=4$, although the state does not remain coherent under the quartic dynamics. The same holds for mixtures of such product states if the amplitudes of every component are uniformly bounded. For instance, the amplitudes may depend on a common classical random variable, which correlates distant sites.

Entangled initial states are also allowed. Let us prepare disjoint pairs of sites in the pure state
\begin{equation}
 (1-\eta)^{1/2}\sum_{j=0}^{\infty}\eta^{j/2}|j,j\rangle,
 \quad 0\le\eta\le\eta_*<1 .
 \label{eq:apps-pairs}
\end{equation}
Each single-site marginal has the exponential moment $(1-\eta)/(1-\eta e^\theta)$ for $\eta_* e^\theta<1$, and the two partners of a pair can be arbitrarily far apart. In this way, a quench can start with correlations across the boundary of the simulation region. Because the approximation in Theorem~\ref{thm:general} acts on the given state, it keeps these initial correlations, and its error measures only the effect of the Hamiltonian terms omitted during the time evolution.

On the other hand, a finite first moment does not imply the condition~\eqref{eq:initial-moment}, as can be seen already for a single site. Let us consider a mixture of harmonic levels with probabilities proportional to $(j+1)^{-4}$. For the quartic oscillator, Eq.~\eqref{eq:fock-exact} and the harmonic expectations of $\pi^2$ and $\phi^2$ give $\langle j|h_i|j\rangle$ of order $j^2$ at large $j$, so that the mean onsite energy is finite. However, $\langle j|h_i^2|j\rangle\ge\langle j|h_i|j\rangle^2$ by the Cauchy--Schwarz inequality, and the second moment diverges. The same holds for a product of these states. This example shows why the dependence of our estimates on the accuracy is tied to the tail of the initial local energy distribution, even in a short-range lattice.

\subsection{Ground states and low-energy stationary states}

We next consider a stationary state $\rho$ supported on the spectral subspace of $H$ corresponding to $[E_0,E_0+E_*]$, where $E_0$ is the ground-state energy and $E_*\ge0$ is fixed independently of the volume. This includes ground states for $E_*=0$. Here, we assume neither a uniform spectral gap nor the uniqueness of the ground state.

The starting point is a local lower bound on the energy above the ground state. In Appendix~\ref{app:ground}, we prove the quadratic-form inequality
\begin{equation}
 H-E_0\succeq c(\pi_i^2+\phi_i^4)-C
 \label{eq:apps-gap}
\end{equation}
for every site $i$, with constants independent of the volume. For the proof, we first bound the local energy in a ground state by replacing the state at one site with a fixed centered Gaussian state, retaining the reduced state on the other sites, and using the variational principle. Then, a comparison with the Hamiltonian in which that site is removed and the neighboring quadratic potentials are adjusted gives the inequality~\eqref{eq:apps-gap}.

For an eigenstate $|\psi\rangle$ with energy $E\in[E_0,E_0+E_*]$ and a self-adjoint polynomial $B$ of a single field or momentum, we use the identity
\begin{equation*}
 \langle B(H-E)B\rangle_\psi
 =\tfrac12\langle[B,[H,B]]\rangle_\psi .
\end{equation*}
By combining this identity with the inequality~\eqref{eq:apps-gap}, we obtain bounds on the coordinate and momentum moments without using a spectral gap. For $B=\phi_i^r$, only the kinetic term contributes to the double commutator, and the resulting recursion yields $\langle\phi_i^{2r}\rangle_\psi^{1/(2r)}\le C_{E_*}r$. For $B=\pi_i^r$, the bonds drop out in the second commutator, and the mixed expectations from the onsite potential are controlled by the coordinate moments. Then, we obtain $\langle\pi_i^{2r}\rangle_\psi^{1/(2r)}\le C_{E_*}r^2$ (see Appendix~\ref{app:ground} for the detailed estimates and the domain issues). Finally, we expand $h_i^s$ in the field and the momentum divided by their typical sizes $s$ and $s^2$ and order each product with the canonical commutation relation, as in Lemma~19 in the Supplementary Information of Ref.~\cite{Area}. By applying the Cauchy--Schwarz inequality to each ordered term, we obtain
\begin{equation}
 \sup_i[\tr(\rho h_i^s)]^{1/s}
 \le C_{E_*}s^4,
 \quad s=1,2,\ldots .
 \label{eq:apps-coordinate}
\end{equation}
The estimate extends from individual eigenstates to stationary mixtures supported on the same spectral subspace. The constant $C_{E_*}$ may depend on $E_*$ and the fixed model parameters, but it is independent of the volume. Hence, the squared logarithm in Theorem~\ref{thm:stationary} applies to these states, including ground states without a uniform spectral gap. Related estimates for bosonic coordinates and momenta appear in the study of the entanglement area law in gapped ground states~\cite{Area}.

For example, a negative quadratic coefficient gives an onsite double well, while the quartic coefficient stays positive. Note that the estimate remains uniform even if the many-body gap closes along a sequence of increasing lattices, provided that the uniform bounds on the Hamiltonian coefficients are maintained. For other stationary states, such as thermal states, Theorem~\ref{thm:stationary} applies once the moment condition is verified uniformly in the volume.

\subsection{Onsite polynomials of higher degree}

We now replace the quartic potential by a real polynomial of a fixed even degree,
\begin{equation}
 V_i(q)=\sum_{k=0}^{2M} v_{i,k}q^k,\quad
 M\ge2,\quad \inf_i v_{i,2M}>0 ,
 \label{eq:apps-general-potential}
\end{equation}
with uniformly bounded coefficients, while keeping the graph, the bilinear bonds, the kinetic terms, and the displacement operators. For $M=2$ without odd terms, $v_{i,4}=\lambda_{i,2}$ in Eq.~\eqref{eq:quartic}. Lower odd powers, such as a cubic or a linear term in a quartic potential, do not change the growth at large fields, and a scalar shift makes $h_i$ positive because every lower power is bounded by an arbitrarily small multiple of $|q|^{2M}$ plus a constant.

\begin{corollary}[Onsite polynomials of degree $2M$]\label{cor:degree}
Let us assume the moment condition~\eqref{eq:initial-moment} with $\kappa\ge2M$. For the Hamiltonian with the onsite potential~\eqref{eq:apps-general-potential}, the subset evolution in Eq.~\eqref{eq:main-general} achieves the error $\epsilon$ at a radius
\begin{align}
 R\le C(1+|t|)\big[(1+|t|)^{1/(M-1)}
                       +\mathcal L_{\epsilon,t}^{\kappa/(2M)}\big]^2 .
 \label{eq:apps-general-radius}
\end{align}
If $\rho$ is stationary, the unitary in Eq.~\eqref{eq:main-stationary} achieves the same error at a radius
\begin{equation}
 R\le C(1+|t|)\mathcal L_{\epsilon,t}^{\kappa/M},
 \label{eq:apps-stationary-radius}
\end{equation}
where $\mathcal L_{\epsilon,t}$ is given by Eq.~\eqref{eq:log}. For ground states and low-energy stationary states as specified above, the moment condition holds with $\kappa=2M$.
\end{corollary}
The argument in Appendix~\ref{app:ground} applies to every such potential, including asymmetric ones. Here, the constants in Corollary~\ref{cor:degree} may depend on the degree and on the lower bound on the leading coefficient.

The proof is essentially the same as for the quartic case. The current still contains one momentum and one neighboring field, but they now scale as the $1/2$ and $1/(2M)$ powers of the onsite energy. Therefore, the current of the $s$th energy power scales as the power $s-\delta$ of the energy, with $\delta=(M-1)/(2M)$, and the inequality~\eqref{eq:global-nonlinear} implements this counting for the powers of the onsite energy, with a shift of order $s^{2M}$. By taking the $2Ms$th root of the field moment, we obtain the time growth $|t|^{1/(2M\delta)}=|t|^{1/(M-1)}$, so that the field cutoff for a single interval is proportional to $s^{\kappa/(2M)}+(1+|t|)^{1/(M-1)}$. Crossing the shell of bonds with cut-off fields requires a radius proportional to the squared field scale times the duration, which gives the bound~\eqref{eq:apps-general-radius} and the large-time power $(M+1)/(M-1)$ at a fixed accuracy. For a stationary state, the field scale in a distant shell during one short step is $O(s^{\kappa/(2M)})$, and squaring it and summing over the steps gives the bound~\eqref{eq:apps-stationary-radius}. We prove the error estimates for both constructions in Appendix~\ref{app:locality}.

For example, for a sextic potential ($M=3$), the field scale for general states grows as $\sqrt{|t|}$ at a fixed moment order. A uniform exponential tail of the initial occupation gives $\kappa=6$, and so does a ground state. Then, the radius for general states is $O((1+|t|)[\sqrt{1+|t|}+\mathcal L_{\epsilon,t}]^2)$, which grows quadratically at a fixed accuracy, and $O((1+|t|)\mathcal L_{\epsilon,t}^2)$ suffices for stationary states. Compared with the quartic case, a potential that grows faster at large fields requires more onsite energy to sustain a large field in a bond, which lowers the power of time in the radius.

\section{Digital quantum simulation}
\label{sec:digital}

We now consider the time evolution of the entire lattice. Let $\Lambda$ be a rectangular box with $N$ sites in $D$ dimensions, and let $T\ge0$. A global simulation reproduces the joint state of the $N$ oscillators, including the correlations between distant parts of the box, which is a stronger requirement than approximating a fixed number of local observables. Therefore, we require that the evolved state be approximated within a trace-norm error $\epsilon$. If the system is initially entangled with a reference system, the same error is required with the reference included.

For finite-dimensional spin lattices, the HHKL construction divides the system into overlapping blocks and expresses the time evolution as a product of short evolutions on the blocks~\cite{HHKL}. To apply it to the quartic lattice, we need two estimates. First, we must bound the fields that determine the interaction strength between neighboring blocks. Second, each block evolution must be implemented with finitely many qubits. We first derive the block decomposition in the field representation and then give an elementary-gate construction in the harmonic basis. Each construction is compared with the original time evolution only once.

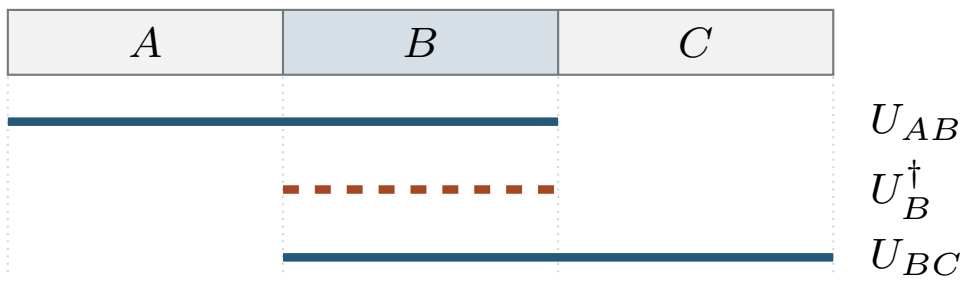
\begin{figure}[!htbp]
\centering
\begin{tikzpicture}[x=.91cm,y=.66cm,font=\footnotesize]
  \fill[black!5] (0,1.9) rectangle (2,2.55);
  \fill[coneBlue!19] (2,1.9) rectangle (4,2.55);
  \fill[black!5] (4,1.9) rectangle (6,2.55);
  \draw[ink!65] (0,1.9) rectangle (6,2.55) (2,1.9)--(2,2.55) (4,1.9)--(4,2.55);
  \foreach \x/\l in {1/A,3/B,5/C}{\node at (\x,2.22) {$\l$};}
  \foreach \x in {0,2,4,6}{\draw[gridgrey,thin,densely dotted] (\x,1.88)--(\x,-.12);}
  \draw[coneBlue,line width=1.6pt] (0,1.43)--(4,1.43);
  \node[anchor=west] at (6.14,1.43) {$U_{AB}$};
  \draw[coneRed,line width=1.6pt,dashed] (2,.75)--(4,.75);
  \node[anchor=west] at (6.14,.75) {$U_B^\dagger$};
  \draw[coneBlue,line width=1.6pt] (2,.07)--(6,.07);
  \node[anchor=west] at (6.14,.07) {$U_{BC}$};
\end{tikzpicture}
\caption{One spatial cut of the HHKL decomposition. The three bars show the supports of the factors in $U_{AB}U_B^\dagger U_{BC}$ for one time slice. The inverse evolution on $B$ removes the doubly counted overlap, and the error decays exponentially with the separation between the two boundaries of $B$.}
\label{fig:overlap}
\end{figure}

\subsection{Field cutoff and spatial cuts}

The error in our light-cone theorems is weighted by the initial state. If an approximation is made halfway through a product of block unitaries, the error acts on a vector that has already been changed by the earlier factors, some of which evolve backward in time. In general, this vector is not a state on the trajectory $e^{-\ii Hu}\rho e^{\ii Hu}$. To avoid this difficulty, we introduce a single field cutoff $L$ for the entire box and the entire time interval $[0,T]$. With $f_L(x)=\max(-L,\min(x,L))$, we define
\begin{equation}
 K_L=\sum_i h_i+\sum_{\{i,j\}}J_{ij}f_L(\phi_i)f_L(\phi_j).
 \label{eq:main-KL}
\end{equation}
The onsite propagator is a well-defined unitary although $h_i$ is unbounded, and only the bounded bonds of $K_L$ carry information across a spatial cut.

We evaluate the error of replacing $H$ by $K_L$ with the original evolution on the right of $H-K_L$, so that all the moments are taken along the actual trajectory. By using the Duhamel formula, we obtain
\begin{align}
 &\big\|(e^{-\ii HT}-e^{-\ii K_LT})\rho^{1/2}\big\|_2
 \nonumber\\
 &\qquad\le\int_0^T
   \big\|(H-K_L)e^{-\ii Hu}\rho^{1/2}\big\|_2\,du .
 \label{eq:main-KL-error}
\end{align}
In the quartic case, the $4s$th root of the field moment is bounded by $C(s^{\kappa/4}+T)$ on this interval. By taking $L$ as a sufficiently large multiple of this bound, we make the error of each bond exponentially small in $s$. Here, the sum of the absolute couplings is at most $Ng/2$, and the time integral gives a factor $T$. Therefore, it suffices to take $s$ of order $\log[CN(T+2)/\epsilon]$ for the whole box, and the number of sites enters the cutoff only through a logarithm. A bound in terms of the total initial energy would introduce a volume dependence already for a single bond.

We partition the lattice into consecutive slabs $A$, $B$, and $C$, as in Fig.~\ref{fig:overlap}, and denote by $U_Z(u)$ the time evolution under $K_L$ restricted to a region $Z$ for a time $u$. For one cut, we use the product
\begin{equation}
 U_{AB}(u)U_B(u)^\dagger U_{BC}(u).
 \label{eq:main-glue}
\end{equation}
If the interactions between $A$ and $B$ are set to zero, this product is equal to $U_{ABC}(u)$, where we use $U_{AB}(u)=U_A(u)U_B(u)$. The same holds if the interactions between $B$ and $C$ are set to zero. For nonzero couplings across both boundaries, the error contains a commutator between a bond at the first boundary and an evolved bond at the second. The two sites of this commutator in $B$ are separated by the width of the overlap up to twice the interaction range, and the commutator is controlled by a Lieb-Robinson bound within $B$. Therefore, the inverse evolution on $B$ reduces the error to commutators between the two boundaries of $B$, and a logarithmic width of the overlap makes these commutators sufficiently small.

The sum of the bond norms at a site is at most $gL^2$. For time steps with $ugL^2\le1$, the propagation distance in a single step is bounded, and the exponential decay across the overlap absorbs the total number of steps, blocks, and boundary bonds. Iterating Eq.~\eqref{eq:main-glue} in each coordinate direction gives blocks of diameter $O(\log[CN(T+2)(1+L)^2/\epsilon])$, and $O_D(N[1+T(1+gL^2)])$ forward and backward block evolutions suffice. All the spatial replacements are controlled in operator norm, and combining their errors with the inequality~\eqref{eq:main-KL-error} gives the state-weighted error bound for the full product. These blocks still act on oscillator Hilbert spaces. To count elementary gates, we next use a finite-dimensional representation with explicitly computable matrix elements.

\subsection{Occupation cutoff and gate count}

For each oscillator, we keep the states $|0\rangle,\ldots,|n_c\rangle$, as in quantum simulations of phonons and scalar fields~\cite{Macridin18,KlcoSavage19}. We denote by $\Pi_i$ the projection onto these levels and by $\Pi=\prod_i\Pi_i$ their product, and define $H_F=\Pi H\Pi$ on the range of $\Pi$, i.e., we truncate $H$ by this projection. Here, each factor $\phi_i$ raises or lowers the occupation by one. An onsite term changes the occupation by at most four, and a bond changes the occupation at each endpoint by at most one. Therefore, each term connects only nearby levels, so that the tail probability of the occupation bounds the error of the time evolution.

More explicitly, let $\Psi(u)$ be the exact time evolution of a purification of the initial state, where the Hamiltonian acts only on the system. The equation for $\Pi\Psi(u)$ contains the source term $\Pi H(1-\Pi)\Psi(u)$. An onsite term in this source maps an input with an occupation just above $n_c$ to an output with an occupation at most $n_c$. In this band, its matrix elements are $O((1+n_c)^2)$, and the norm of its input is bounded by the square root of the tail probability. The bonds have the smaller prefactor $O(|J_{ij}|(1+n_c))$. By integrating these source terms, we approximate $\Psi(T)$ by $e^{-\ii H_FT}\Pi\Psi(0)$, where the component outside the range of $\Pi$ is controlled by a union bound over the sites. This argument includes coherent transitions out of and back into the retained space.

Under the condition~\eqref{eq:initial-moment}, the $s$th root of the $s$th moment of $n_i+1$ is bounded by $C[s^\kappa+(1+T)^4]$. Choosing
\begin{align}
 s&=\left\lceil C\log\frac{CN(T+2)}{\epsilon}\right\rceil,\nonumber\\
 n_c&=\left\lceil C\big[s^\kappa+(1+T)^4\big]\right\rceil,
 \label{eq:main-fock}
\end{align}
we make the tail exponentially small in $s$, including the occupations within four levels of the cutoff. The polynomial factors from the estimate near the cutoff, the time integral, and the union bound are absorbed by increasing the constants in Eq.~\eqref{eq:main-fock}. The input of the circuit is the normalized projection of the initial state, or of the joint state of the system and the reference. We assume this encoded state to be given; its preparation from a physical oscillator state is a separate task. The error guarantee compares the output with the time evolution of the initial state before the projection.

In constructing the finite matrix, we must specify how products of fields are truncated. The two end levels of a matrix element lie below the cutoff, but intermediate levels in a product of fields may exceed it. For example,
\begin{equation}
 \langle n_c|\phi_i^2|n_c\rangle=n_c+\tfrac12,
\end{equation}
where one contribution comes from raising to $|n_c+1\rangle$ and lowering back to $|n_c\rangle$. The square of the truncated field misses this contribution and gives $n_c/2$ for the same matrix element. To obtain the dynamics estimated by the projection argument, we evaluate the onsite polynomial in the oscillator basis before keeping only the matrix elements between retained levels. The same applies to the fourth power and to the momentum term, and it fixes the matrix entries near the cutoff. A bond contains only one field per site, and hence its truncation is the product of the two truncated fields.

Two norms enter the cost. The quartic onsite energy on the retained levels has norm $O((1+n_c)^2)$, and the sum of the intersite norms at a site is $O(g(1+n_c))$. The intersite norm controls the spatial cut and gives $O_D(N[1+T(1+n_c)])$ block calls, while the onsite norm enters the simulation of the time evolution inside a block. A block of $b$ sites contains $O(b)$ local terms, each of which connects a configuration to only a fixed number of Fock configurations, with entries given by short products of harmonic-oscillator matrix elements. Thus, we obtain a block encoding with normalization $O(b(1+n_c)^2)$. For a time step of length $O((1+n_c)^{-1})$, the product of the normalization and the step is $O(b(1+n_c))$. This product determines the query cost per block in qubitization~\cite{LC}, up to an additive term logarithmic in the inverse of the error assigned to each block. Product formulas~\cite{Lloyd96,Childs21} could also be used inside a block, but their cost grows polynomially in the inverse error, whereas truncated Taylor series~\cite{BCCKS15} and quantum signal processing~\cite{LC17} also give a logarithmic dependence.

The block size $b$ grows as a fixed power of the overlap width, and hence as a power of $\log[CN(T+2)/\epsilon]$. We assume that each coefficient of the model at a specified site or bond can be computed to $p$ bits with $\operatorname{poly}(p,\log N)$ gates. The circuit acts on $\lceil\log_2(n_c+1)\rceil$ data qubits per site and on ancillary qubits for the arithmetic. Including the cost of these operations, we obtain the following number of elementary gates for a trace-norm error $\epsilon$:
\begin{equation}
 G_{\mathrm{gates}}\le C N(1+T)(1+n_c)^2
  \,\polylog\!\left(\frac{N(T+2)}{\epsilon}\right).
 \label{eq:main-gates}
\end{equation}
The error budget, the number of blocks, the normalization, and the bit precision are derived in Appendix~\ref{app:simulation}. The constants and the degree of the polylogarithmic factor may depend on the model bounds, $D$, $B$, $\kappa$, and the cost of computing the coefficients.

From the bound~\eqref{eq:main-gates}, we can see the different roles of the system size and the time. At a fixed accuracy and time, the numbers of registers and blocks grow in proportion to $N$, up to the logarithms needed to keep the total error fixed. At long times, Eq.~\eqref{eq:main-fock} allows an occupation of order $(1+T)^4$, and its square, multiplied by the factor $1+T$ in the bound~\eqref{eq:main-gates}, gives the ninth power of $1+T$, up to logarithmic factors. For a stationary input, the occupation distribution at every site is constant on $[0,T]$, and the same source estimate works with $n_c=O(s^\kappa)$, which gives $N(1+T)\polylog[N(T+2)/\epsilon]$ gates. This bound concerns the coherent evolution, not only the reduced density matrix. For a purification of a stationary mixture of energy eigenstates, the time evolution produces relative phases between the components labeled by the reference, and these phases are controlled through the error of the joint state.

\section{Circuit on a chain and local measurement}
\label{sec:chain-measurement}

We next consider an open chain with nearest-neighbor couplings and give two explicit examples. In the first, the entire chain is encoded, and we apply the block circuit for one time slice. In the second, we compute a single complex number, the expectation value of a displacement operator at time $t$, for which the number of data registers can be reduced before the local Hilbert spaces are truncated.

\subsection{Order of the forward and backward evolutions}

We divide the chain into five consecutive intervals $I_1,\ldots,I_5$ of width $\ell$. We denote by $U_{23}$, for example, the time evolution under the truncated Hamiltonian on $I_2\cup I_3$ for a time $u$, and by $U_2$ that on $I_2$ alone, where each interval keeps the onsite coefficients of the original chain. By applying Eq.~\eqref{eq:main-glue} first with $A=I_1$, $B=I_2$, and $C=I_3\cup I_4\cup I_5$, we obtain $U_{12}U_2^\dagger$ followed, in the written product, by the evolution on the remaining four intervals. Then, by expanding the last factor twice more, we obtain the following approximation for one time slice:
\begin{equation}
 U_{12}U_2^\dagger U_{23}U_3^\dagger U_{34}U_4^\dagger U_{45}.
 \label{eq:chain-five}
\end{equation}
On an input vector, $U_{45}$ acts first, followed by $U_4^\dagger$ and then $U_{34}$. The two forward evolutions covering $I_4$ both contain its onsite potentials and internal bonds, and the inverse evolution in between subtracts one copy of these terms at first order in $u$. The bond between $I_4$ and $I_5$ appears only in $U_{45}$. Hence, the sum of the signed generators of the seven factors contains every term of the chain Hamiltonian exactly once. At finite $u$, the generators of neighboring factors do not commute in general, and the error is estimated by the propagation across the overlap, in the order of Eq.~\eqref{eq:chain-five}.

For a longer chain, we use $k\ge2$ intervals, all of width $\ell$ except possibly the last one, which can be shorter. At each cut, the leftmost two intervals give one forward factor, the second interval gives one inverse factor, and the remaining part starts at the second interval. With $k-2$ cuts, the product has $k-1$ forward factors on pairs and $k-2$ inverse factors on single intervals. For $k=2$, the evolution on the pair is used directly, and so is the evolution on a single interval if the whole chain fits in it. The last, possibly shorter interval never separates the two boundaries, and hence the distance in the cut estimate is always the width of a full interval.

In one dimension, each boundary of a nearest-neighbor cut consists of one bond. With $J_*$ the maximal sum of the truncated bond norms at a site, the inequality~\eqref{eq:sim-glue} bounds the error of each substitution by $C(uJ_*)^2\exp(CuJ_*-c\ell)$. We take $u=T/m$ with $uJ_*\le1$ as in Appendix~\ref{app:simulation}. For the one-slice product $V$ on $k\ge2$ intervals, the telescoping sum of unitaries gives
\begin{equation}
 \big\|e^{-\ii H_FT}-V^m\big\|
 \le C m(k-2)e^{-c\ell}.
 \label{eq:chain-sequence-error}
\end{equation}
In the inequality~\eqref{eq:chain-sequence-error}, the factors on each interval are still exact evolutions of finite matrices. By choosing $\ell\ge C\log[2mN/\epsilon]$, we assign a fixed fraction of $\epsilon$ to the spatial replacements, and the elementary-gate implementation distributes another fraction over the $m(2k-3)$ block calls. If $\ell$ exceeds the length of the chain, we simulate the full retained block.

\subsection{Number of oscillators for a local measurement}

We next consider an interval $X$ in the chain and the expectation value $\tr[\rho\,\tau_H^t(W_X)]$. Let $Z=X[R]$, with $R$ given by Theorem~\ref{thm:general} for the accuracy $\epsilon/4$, and let $T=|t|$. Here, the subset evolution runs for the signed time $t$. The reduced state $\rho_Z=\tr_{\Lambda\setminus Z}\rho$ contains all the initial information needed. From the Cauchy--Schwarz inequality, the state-weighted error of Theorem~\ref{thm:general} bounds the error of the expectation value, and the subset evolution acts as the identity outside $Z$, so that
\begin{align}
 &\left|\tr[\rho\,\tau_H^t(W_X)]-
             \tr[\rho_Z\,\tau_{H_Z}^t(W_X)]\right|\le\epsilon/4,
 \nonumber\\[-2pt]
 &N_R=|Z|\le\min\{N,|X|+2R\}.
 \label{eq:chain-reduction}
\end{align}
This reduction also applies if $X$ is near an end of the chain, where the enlargement adds fewer sites. The partial trace keeps the mixedness caused by the entanglement across the cut, whereas a product of the single-site marginals would give a different expectation value in general.

From $\tr(\rho_Z h_i^s)=\tr(\rho h_i^s)$ for every $i\in Z$, the analysis of Sec.~\ref{sec:digital} applies to $H_Z$ with the same $B$ and $\kappa$ and with $N_R$ in place of $N$. We can take the occupation cutoff and the number of gates for this evolution as
\begin{align}
 s&=\left\lceil C\log\frac{C N_R(T+2)}{\epsilon}\right\rceil, \nonumber\\
 n_c&=\left\lceil C[s^\kappa+(1+T)^4]\right\rceil,
  \label{eq:chain-gates}\\
 G_{\mathrm{gates}}&\le C N_R(1+T)(1+n_c)^2
          \polylog\!\left(\frac{N_R(T+2)}{\epsilon}\right).\nonumber
\end{align}
In this gate count, the coefficients on $Z$ are supplied in local coordinates with the access cost assumed for the bound~\eqref{eq:main-gates}. If a coefficient routine uses the site address of the full chain, its dependence on the address length $\lceil\log_2 N\rceil$ remains in the cost of each call. The circuit uses $N_R\lceil\log_2(n_c+1)\rceil$ data qubits for the oscillators, together with the block and arithmetic ancillas of Appendix~\ref{app:simulation}. For fixed $X$, $T$, and accuracy, the bound on $N_R$ stays finite as the chain grows. If the chain is shorter than the enlarged interval, we use the whole chain. Note that $\rho_Z$ is in general not stationary under $H_Z$, even if $\rho$ is stationary under $H$, because the bonds across the cut are removed. Therefore, the bound~\eqref{eq:chain-gates} uses the occupation estimate for general states.

For example, consider a single probe site in a chain with a uniformly bounded exponential occupation moment at time zero, for which $\kappa=4$. At a fixed accuracy, the inequality~\eqref{eq:main-cubic} gives $N_R=O(\min\{N,(1+T)^3\})$, and the bound~\eqref{eq:chain-gates} gives $n_c=O((1+T)^4)$ at large $T$. Hence, a chain much longer than the enlarged interval needs at most $O((1+T)^3\log(2+T))$ data qubits in one run, and the time evolution costs $O((1+T)^{12})$ gates up to logarithmic factors. Three of these powers come from the number of oscillators and the remaining nine from the evolution on them. If the enlarged interval covers the whole chain, the actual length $N$ gives the smaller site count. This example uses only the initial harmonic occupations, and hence it applies to the evolution after a sudden switch to the quartic Hamiltonian.

The input on the qubits is the normalized projection of $\rho_Z$ onto the levels up to $n_c$ at every site of $Z$, and we assume access to copies of this state or to a routine preparing it. No normalization is needed if every occupied local level is already below the cutoff. For a general entangled state, the cost of obtaining the marginal may depend on the preparation circuit of the full system. Given this input, the output on $Z$ has a trace-norm error at most $\epsilon/4$ with respect to the evolution of the original $\rho_Z$, which adds at most $\epsilon/4$ to the error in the inequality~\eqref{eq:chain-reduction}, where we use $\|W_X\|=1$.

\subsection{Readout in the finite register}

The readout is performed on the same registers. On the retained space, the observable is the projected displacement operator: for $i\in X$, let $F_i=\Pi_i e^{\ii(u_i\phi_i+v_i\pi_i)}\Pi_i$ on the range of $\Pi_i$. Because both the displacement and the projection factorize over the sites, the finite observable is $\prod_{i\in X}F_i$. Each $F_i$ has norm at most one but is in general not unitary, because near the highest retained level, the physical displacement has a component above the cutoff even if its input lies entirely on the retained levels.

We can implement the readout explicitly with qubit operations. With $\alpha=(\ii u_i-v_i)/\sqrt2$, the single-site displacement is $e^{-|\alpha|^2/2}e^{\alpha b_i^\dagger}e^{-\bar\alpha b_i}$, and the entries of $F_i$ in the number basis are given by the finite sums
\begin{align}
 \!\langle j|F_i|n\rangle={}& e^{-|\alpha|^2/2}\sqrt{j!n!}
 \sum_{a=0}^{\min(j,n)}\frac{\alpha^{j-a}(-\bar\alpha)^{n-a}}
            {(j-a)!(n-a)!a!},\!
 \label{eq:chain-readout-matrix}
\end{align}
for $j,n\le n_c$. This formula follows by lowering $|n\rangle$ to $|a\rangle$ with the right exponential and then raising it to $|j\rangle$. For $d=n_c+1$, we embed $F_i$ as the upper-left block of a unitary of size $2d$, for example, by using the left and right singular vectors as basis changes and placing each singular value $x$ in a two-dimensional rotation with the complementary entry $\sqrt{1-x^2}$. We extend this unitary by the identity on the unused binary levels. The product of these unitaries, with a separate clean ancilla for each $i\in X$, has the upper-left block $\prod_iF_i$. Its controlled application in an interference measurement gives the real or imaginary part of the expectation value, depending on the measurement basis of the control qubit.

For the cost estimate, we compile each local unitary densely. Triangularization by two-level rotations eliminates the matrix entries column by column with $O(d^2)$ rotations, and each two-level operation on binary basis states uses a number of gates polynomial in $\log(2d)$ and in the logarithm of the inverse synthesis error. It suffices to approximate each clean block within $\epsilon/(8|X|)$ in norm because the blocks have norm at most one and the telescoping sum bounds the error of the complex expectation value by $\epsilon/8$. Therefore, the readout costs $O(|X|d^2\polylog(2d|X|/\epsilon))$ elementary gates per measurement in addition to the bound~\eqref{eq:chain-gates}. The precision needed for the classical preparation of the rotation data is given in Appendix~\ref{app:readout}.

Each run gives a binary outcome for the chosen component. By the Hoeffding inequality for averages of independent variables in $[-1,1]$ and a union bound over the two components, $O(\epsilon^{-2}\log(2/\eta))$ repetitions of each of the two measurements, with independent preparations, give a statistical error at most $\epsilon/8$ in each component with probability at least $1-\eta$. Finally, by combining this sampling error with the errors of the localization, the time evolution, and the readout, we obtain the complex expectation value within the accuracy $\epsilon$. The enlarged interval alone determines the size of the coherent evolution in a single run, and the number of repetitions enters only through the statistical error.

\section{Summary and future problems}
\label{sec:discussion}

In this work, we have established Lieb-Robinson bounds for lattice $\phi^4$ systems, in which both the bonds and the onsite terms are unbounded and the onsite term changes the harmonic occupation. Under the moment condition~\eqref{eq:initial-moment}, a local displacement operator spreads within a radius $O(t^3)$ for general initial states (Theorem~\ref{thm:general}) and within an almost-linear radius $O(t\log^2(t/\epsilon))$ for stationary states with $\kappa=4$ (Theorem~\ref{thm:stationary}). Ground states and stationary states supported within a fixed energy window above the ground-state energy satisfy the moment condition with $\kappa=4$, without requiring a uniform spectral gap. The key ingredient of our proof is the use of powers of the onsite energy. They commute with the onsite Hamiltonian, so that the onsite dynamics drops out, and after a scalar shift that depends on the order, a field or a momentum placed between them costs a fixed fractional power of the energy, independently of the order. These two properties give the commutator bound~\eqref{eq:bond-main} for a bond, from which we obtain a spatial bound whose propagation matrix does not depend on the moment order and a long-time field bound polynomial in time. Both estimates hold for the same family of operators, and hence we can iterate short steps on a stationary background. As an application, we have obtained a digital quantum simulation algorithm whose gate count is quasilinear in $N$ and polylogarithmic in $1/\epsilon$. For onsite polynomials of fixed degree $2M\ge4$ (Corollary~\ref{cor:degree}), the results depend only on the degree and on the bounds on the coefficients, including the lower bound on the leading coefficient. In particular, a cubic or linear term tilting a quartic double well does not change the time exponents. For the quadratic potential, the two ends of the energy current exhaust a full energy power, and the moment argument does not apply directly. However, the harmonic equations are linear and give a linear radius at a fixed accuracy for bounded inhomogeneous coefficients and a bounded local second moment (see Appendix~\ref{app:harmonic}).

Our results leave the following problems open. First, we do not know whether the radii in Theorems~\ref{thm:general} and \ref{thm:stationary} are optimal. For general initial states, the proof assigns the largest allowed field to all bonds in a shell over the whole time interval. To realize a cubic light cone, a mechanism would have to use the energy available along a path for a time long enough to transmit a disturbance across it, and a large field at a single site at a single time does not give such a mechanism. For stationary states, the logarithm also contains the cost of keeping each new shell away from the previously disturbed region. A smaller bound might follow from information on the correlations between successive crossings of the shell, whereas our estimates use only local moments. Numerical simulations of the lattice $\phi^4$ model, for example with matrix product states~\cite{MHO13} or with the methods used for correlation spreading in Bose-Hubbard models~\cite{LK08,BPCK12,Carleo14,Despres19}, could test whether the radius grows faster than linearly in time.

Second, the time dependence of the digital simulation may be improved. The two cutoffs play different roles there: the field in the intersite interactions determines the velocity in the spatial decomposition, and the harmonic occupation determines the size of the local registers and the cost of the block encoding. Neither the ninth power of time in the general gate count nor the fourth power in the occupation cutoff is known to be necessary. Improving these powers for a specified initial state, while keeping the logarithmic dependence on the accuracy, remains an algorithmic question even when a polynomial light cone is known.

\raggedbottom
\section*{Note added}
While completing the manuscript, we noticed a recent work by Lemm and Siebert~\cite{LS}, who obtained a polynomial light cone and a digital simulation algorithm for the nearest-neighbor lattice $\phi^4$ model on $\mathbb Z^D$ with a nonnegative mass term. Their Theorem~1.1 assumes one even onsite energy moment of order $p>D+1$. Using the cyclicity of the trace, as observed for other models in Ref.~\cite{FHLT26}, it bounds the error of expectation values of arbitrary bounded local observables, with the decay $R^{-(p-D-1)}$ at fixed time. It also bounds the norm in Eq.~\eqref{eq:error-norm} for observables that increase the local energy moments by at most a constant factor, such as displacement operators. At fixed accuracy, the time exponent $3p/(p-D-1)$ of their light cone approaches three as $p$ increases. Like ours, their proof combines a propagation bound on local energy moments, a cutoff of the field amplitudes in the bonds near the region, and the Lieb-Robinson bound for bounded interactions. They further construct the dynamics in the thermodynamic limit, as done for other lattice bosons in Refs.~\cite{Nac10,DLL25}. Their digital result treats initial states supported on finitely many occupation levels, and its gate count grows as the ninth power of time for a fixed initial cutoff, up to logarithmic factors, as does our bound~\eqref{eq:main-gates}.

For a single known moment of even order $s=p$, the bound obtained in Appendix~\ref{app:accuracy} has the same spatial decay $R^{-(s-D-1)}$ and the same large-time exponent $3s/(s-D-1)$ of the localization radius at fixed accuracy as their bound. This follows from adapting the pointwise estimate in Ref.~\cite[Eq.~(2.10)]{LS} to obtain the inequality~\eqref{eq:ex-bond}. Their local approximation is the evolution with cut-off fields in the bonds of $X[R]$, whereas Theorem~\ref{thm:general} uses the evolution under the subset Hamiltonian $H_{X[R]}$ itself. Note that our step-by-step construction for stationary states relies on this. In our work, a uniform bound on the full sequence of local moments gives a polylogarithmic dependence of the localization radius on the inverse accuracy and an almost-linear radius for stationary states. Our setting also includes finite-range couplings on graphs with polynomial volume growth, double-well potentials, and onsite polynomials of higher degree, and our circuit allows occupation tails in the initial state, given its normalized finite-dimensional encoding.

\begin{acknowledgments}
All three authors acknowledge support from the RIKEN Hakubi Fellows Program.
D.~K. was supported by the RIKEN Special Postdoctoral Researcher Program and JSPS KAKENHI Grant Number \mbox{JP26K17060}.
T.~K. was supported by the Japan Science and Technology Agency through its Exploratory Research for Advanced Technology program (JST ERATO Grant Number \mbox{JPMJER2302}) and by JSPS KAKENHI Grant Numbers \mbox{JP23K25796}, \mbox{JP25K24674}, \mbox{JP26K00019}, \mbox{JP26K00020}, and \mbox{JP26H02015}.
\end{acknowledgments}

\section*{Data availability}
The results are analytical. The equations for the plotted curves and the geometry of the schematic figures are given in the article.

\section*{AI Use Disclosure}
The authors developed the research project, its central questions, and the main results contained in the original research notes without AI assistance.

OpenAI Codex (GPT-6) assisted in developing the research notes into this manuscript, deriving the occupation-shell, fixed-distance, asymmetric-potential, and local-readout estimates, checking intermediate derivations, comparing the literature, and preparing the code for all figures. AI assistance was also used in developing and checking the extension of the moment estimates to ground states and low-energy stationary states without a uniform spectral-gap assumption.

Claude Opus 5.5 and Claude Fable 5.2 (Anthropic) assisted in revising the wording and the organization of the text, in selecting references and checking their bibliographic data, in drafting the comparison with Ref.~\cite{LS} in the Note added, and in checking the final manuscript for consistency. Following a proof outline provided by the authors, they also assisted in rewriting the proofs of the moment estimates in Secs.~\ref{sec:energy-main} and \ref{sec:regional}, Appendix~\ref{app:moments}, and the last step of Appendix~\ref{app:ground} as direct operator estimates.

The authors take full responsibility for the content of this work.

\clearpage
\flushbottom
\onecolumngrid
\appendix
\setlength{\abovedisplayskip}{7pt plus 2pt minus 2pt}
\setlength{\belowdisplayskip}{7pt plus 2pt minus 2pt}
\setlength{\abovedisplayshortskip}{3pt plus 1pt}
\setlength{\belowdisplayshortskip}{4pt plus 2pt minus 1pt}

\section{Propagation of local-energy moments}\label{app:moments}

In this appendix, we prove the moment estimates used in the two locality bounds. We consider the onsite potentials $V_i(q)=\sum_{k=0}^{2M}v_{i,k}q^k$ in Eq.~\eqref{eq:apps-general-potential}, of fixed even degree $2M$ with $M\ge2$. We write $h_i=\mu_i\pi_i^2+V_i(\phi_i)+c_i$ and $G_{ij}=|J_{ij}|$, with $\sum_jG_{ij}\le g$. The coefficients are real and uniformly bounded, with $\inf_i v_{i,2M}>0$ and $\inf_i\mu_i>0$. Here, the bounds $|q|^k\le\eta |q|^{2M}+C_{k,\eta}$ for $k<2M$ allow us to absorb all lower powers, including odd powers, into half the leading coefficient plus a site-independent constant. Therefore, we choose uniformly bounded shifts $c_i$ such that
\begin{equation}
 1+c|q|^{2M}\le V_i(q)+c_i\le C(1+|q|^{2M}) ,
 \label{eq:app-coercive}
\end{equation}
and in particular $h_i\ge1$. Constants in this appendix may depend on $M$, the coefficient bounds, and the displayed geometric parameters, but not on the number of sites or the moment order. Tables~\ref{tab:notation} and \ref{tab:proof-symbols} collect the recurring notation for the results and proofs.

\begin{table}[!htb]
\caption{Notation used in the main text. The last column gives the first definition or the main use.}
\label{tab:notation}
\centering
\begin{minipage}{0.95\linewidth}
\begin{ruledtabular}
\begin{tabular}{@{}p{.20\linewidth}p{.53\linewidth}p{.19\linewidth}@{}}
Symbol & Meaning & Definition or use \\ \hline
$\Lambda,N,D$ & Lattice, number of sites, exponent of ball-volume growth & Sec.~\ref{sec:model-main} \\
$X[r],r_0,R$ & Neighborhood, initial support radius, and support enlargement & Eq.~\eqref{eq:neighborhood} \\
$\phi_i,\pi_i,n_i$ & Field, conjugate momentum, and harmonic occupation & Sec.~\ref{sec:model-main} \\
$h_i,H_Z$ & Positive onsite energy and restriction retaining terms in $Z$ & Eqs.~\eqref{eq:model}, \eqref{eq:quartic} \\
$J_{ij},g,r_*$ & Bilinear coupling, bound on $\sum_j |J_{ij}|$, and interaction range & Eq.~\eqref{eq:model} \\
$\rho,\|A\|_{\rho,2}$ & Initial density matrix and state-weighted norm & Eq.~\eqref{eq:error-norm} \\
$W_X,\tau_G^t$ & Displacement operator and Heisenberg evolution under $G$ & Eq.~\eqref{eq:Weyl}, Sec.~\ref{sec:model-main} \\
$B,\kappa,s$ & Local moment scale, exponent, and integer order & Eq.~\eqref{eq:initial-moment} \\
$B_n,\kappa_n$ & Analogous parameters for occupation moments & Eq.~\eqref{eq:kappa-main} \\
$\epsilon,\mathcal L_{\epsilon,t}$ & Target error and logarithm in the local approximation & Eq.~\eqref{eq:log} \\
$L,n_c$ & Bond-field cutoff and largest retained occupation & Secs.~\ref{sec:localization}, \ref{sec:digital} \\
$A_{X,s},\mathsf E_{\mathbf r}$ & Sum over a region and product of shifted onsite energies & Sec.~\ref{sec:regional} \\
$\mathcal U_R,V_j$ & Local unitary and its restricted time steps & Eqs.~\eqref{eq:main-stationary}, \eqref{eq:ex-step-product} \\
$N_R,G_{\rm gates}$ & Sites retained for local readout and elementary-gate count & Sec.~\ref{sec:chain-measurement} \\
\end{tabular}
\end{ruledtabular}
\end{minipage}
\end{table}

\begin{table}[!htb]\small
\caption{Notation used in the proofs. The same $h_i$ is used in every restricted evolution.}
\label{tab:proof-symbols}
\setlength{\tabcolsep}{4pt}
\centering
\begin{minipage}{0.95\linewidth}
\begin{ruledtabular}
\begin{tabular}{@{}p{.15\linewidth}p{.32\linewidth}p{.13\linewidth}p{.33\linewidth}@{}}
Symbol & Meaning & Symbol & Meaning \\ \hline
$2M,\delta$ & Potential degree and missing energy power $(M-1)/(2M)$
 & $G_{ij},K_t$ & Absolute coupling $|J_{ij}|$ and propagation matrix $K_t=e^{C|t|G}$ \\
$v_{i,k}$ & Coefficient of $q^k$ in the general onsite potential
 & $E_0,E_*$
 & Ground-state energy and fixed excess-energy bound \\
$a_s,A_{i,s}$ & Scalar shift $(C_*s^2)^M$ and shifted onsite energy $h_i+a_s$
 & $m_{i,s},m_s^*$ & Moment of $A_{i,s}^s$ and its maximum over sites \\
$N_\phi,N_\pi$ & Weighted norms of the field and the momentum in Eq.~\eqref{eq:app-weighted}
 & $\Pi_E,\Pi_K$ & Projections onto bounded onsite energies and onto bounded $H_0$ \\
$S,Z$ & Shell with cut-off fields and retained region
 & $K_L,H_F$ & Hamiltonian with all bond fields cut off, and Hamiltonian truncated to Fock levels $0,\ldots,n_c$ \\
$T,\ell$ & Simulation time and width of a block overlap
 & $\Pi_i,\Pi$ & Local occupation projection and its product over the lattice \\
\end{tabular}
\end{ruledtabular}
\end{minipage}
\end{table}

\subsection{Field and momentum between powers of the onsite energy}
\label{appmom:weighted}

Throughout this subsection, we suppress the site index and write $h=\mu\pi^2+V(\phi)+c$. At each integer $s\ge1$, we choose
\begin{equation}
 a_s=(C_*s^2)^M,\quad A_s=h+a_s .
 \label{eq:app-shift-choice}
\end{equation}
The constant $C_*$ will be fixed below, independently of $s$. Here, $A_s$ is a function of $h$, and every power of $A_s$ commutes with $h$. We prove the following extension of Lemma~\ref{lem:weighted}, which is its case $M=2$.

\begin{lemma}\label{lem:weighted-app}
There are constants $C_*$ and $C$ such that, for every integer $s\ge1$ and every real $r$ with $|r|\le s$,
\begin{equation}
 \big\|A_s^{r}\phi A_s^{-r-1/(2M)}\big\|\le C,\quad
 \big\|A_s^{r}\pi A_s^{-r-1/2}\big\|\le C .
 \label{eq:app-weighted}
\end{equation}
\end{lemma}

We write $N_\phi(r)$ and $N_\pi(r)$ for the two norms. We first define the operators in the inequality~\eqref{eq:app-weighted} on finite linear combinations of eigenfunctions of $h$, and the norms refer to this domain. We return to the domains at the end of this subsection.

\paragraph{Two facts about positive operators.}
First, fractional powers are operator monotone: if $0\preceq X\preceq Y$ and $0<\theta\le1$, then $X^\theta\preceq Y^\theta$. The case $\theta=1$ is immediate. For $0<\theta<1$, we use
\begin{equation}
 X^\theta=\frac{\sin(\pi\theta)}{\pi}\int_0^\infty t^{\theta-1}
                 [1-t(X+t)^{-1}]\,dt .
\end{equation}
The variational principle for the resolvent shows $(X+t)^{-1}\succeq(Y+t)^{-1}$, and truncation of the positive integral and monotone convergence then give $X^\theta\preceq Y^\theta$.

Second, if an operator conjugated by $A^\theta$ is bounded at $\theta=0$ and $\theta=1$, it is bounded for all $0\le\theta\le1$. Precisely, let $A\succeq1$ be self-adjoint with compact resolvent, and let $O$ be an operator with $\|O\|\le1$ and $\|AOA^{-1}\|\le1$. Then,
\begin{equation}
 \|A^\theta OA^{-\theta}\|\le1,\quad 0\le\theta\le1 .
 \label{eq:app-interpolation}
\end{equation}
In a finite-dimensional space, the second assumption gives $O^\dagger A^2O\preceq A^2$, and the first gives $OO^\dagger\preceq1$. Hence,
\begin{equation}
 (O^\dagger AO)^2=O^\dagger A(OO^\dagger)AO\preceq O^\dagger A^2O\preceq A^2 ,
\end{equation}
and the operator monotonicity of the square root gives $O^\dagger AO\preceq A$, i.e., $\|A^{1/2}OA^{-1/2}\|\le1$. By applying this result with $A^{b-a}$ in place of $A$ and $A^aOA^{-a}$ in place of $O$, for $0\le a<b\le1$, we find that bounds at $\theta=a$ and $\theta=b$ imply the bound at $(a+b)/2$. Therefore, the bound holds at every dyadic rational $\theta$, and by continuity at every $\theta\in[0,1]$. In general, we compress $O$ with the finite-rank spectral projections of $A$, which commute with $A$, apply the finite-dimensional result, and remove the projections. Note that the inequality~\eqref{eq:app-interpolation} is a special case of the Heinz inequality~\cite{Heinz51,Kato52}.

\paragraph{Bounds at $r=0$.}
From the inequality~\eqref{eq:app-coercive}, we have $\phi^{2M}\preceq Ch\preceq CA_s$ and $\mu\pi^2\preceq A_s$. Then, the operator monotonicity of $x\mapsto x^{1/M}$ gives $\phi^2\preceq CA_s^{1/M}$, and that of $x\mapsto x^{1/(2M)}$ gives $|\phi|\preceq CA_s^{1/(2M)}$. In particular, there is a constant $\beta_0\ge1$, independent of $s$, with
\begin{equation}
 N_\phi(0)=\|\phi A_s^{-1/(2M)}\|\le\beta_0,\quad
 N_\pi(0)=\|\pi A_s^{-1/2}\|\le\beta_0 .
 \label{eq:app-start}
\end{equation}

\paragraph{Raising the power by one.}
From the canonical commutation relation, we have
\begin{equation}
 [A_s,\phi]=-2\ii\mu\pi,\quad
 [A_s,\pi]=\ii V'(\phi)=\ii\sum_{d=0}^{2M-1}(d+1)v_{d+1}\phi^d .
 \label{eq:app-comm}
\end{equation}
For an integer $1\le k\le s$, by moving one factor of $A_s$ through the field, we obtain
\begin{equation}
 A_s^k\phi A_s^{-k-1/(2M)}
 =A_s^{k-1}\phi A_s^{-(k-1)-1/(2M)}
  -2\ii\mu\big(A_s^{k-1}\pi A_s^{-(k-1)-1/2}\big)A_s^{-(M+1)/(2M)} .
 \label{eq:app-step-phi}
\end{equation}
For the momentum, the second commutator gives
\begin{equation}
 A_s^k\pi A_s^{-k-1/2}=A_s^{k-1}\pi A_s^{-(k-1)-1/2}
 +\ii\sum_{d=0}^{2M-1}(d+1)v_{d+1}A_s^{k-1}\phi^dA_s^{-k-1/2} ,
\end{equation}
and each term of the sum factorizes as
\begin{equation}
 A_s^{k-1}\phi^dA_s^{-k-1/2}
 =\prod_{\nu=0}^{d-1}\Big(A_s^{k-1+\nu/(2M)}\phi A_s^{-(k-1+\nu/(2M))-1/(2M)}\Big)\,
   A_s^{-3/2+d/(2M)} .
 \label{eq:app-step-pi}
\end{equation}
The factors are ordered from left to right by increasing $\nu$, and the product is the identity for $d=0$. Here, the inserted powers cancel between neighbors, and every factor in parentheses is a weighted field at a power in $[k-1,k)$. From $d\le2M-1$, the last factor has norm at most $a_s^{-3/2+d/(2M)}\le a_s^{-(M+1)/(2M)}$, which is also the norm bound on the last factor in Eq.~\eqref{eq:app-step-phi}.

\paragraph{Induction.}
We choose $\beta_1$, independent of $s$, such that, whenever all the weighted norms on the right-hand sides of Eqs.~\eqref{eq:app-step-phi} and \eqref{eq:app-step-pi} are at most $2\beta_0$, each of the two steps raises the corresponding bound by at most $\beta_1a_s^{-(M+1)/(2M)}$. We show by induction on $k=0,1,\ldots,s$ that
\begin{equation}
 N_\phi(r)\le\beta_0+k\beta_1a_s^{-(M+1)/(2M)}\quad(0\le r\le k),\quad
 N_\pi(k)\le\beta_0+k\beta_1a_s^{-(M+1)/(2M)} .
 \label{eq:app-induction}
\end{equation}
For $k=0$, this is the inequality~\eqref{eq:app-start}. Let us assume the statement for $k-1$. We first bound $N_\phi(k)$ by Eq.~\eqref{eq:app-step-phi}. Next, we apply the inequality~\eqref{eq:app-interpolation} to $A=A_s$ and to $O=A_s^{k-1}\phi A_s^{-(k-1)-1/(2M)}$ divided by the larger of $N_\phi(k-1)$ and $N_\phi(k)$, which bounds $N_\phi(r)$ for $k-1<r<k$. Finally, Eq.~\eqref{eq:app-step-pi} involves only $N_\pi(k-1)$ and $N_\phi$ on $[k-1,k)$, and hence bounds $N_\pi(k)$. All the bounds used stay below $2\beta_0$ for $k\le s$ if
\begin{equation}
 s\beta_1a_s^{-(M+1)/(2M)}=\beta_1C_*^{-(M+1)/2}s^{-M}\le\beta_0 ,
\end{equation}
which holds for every $s\ge1$ once $C_*$ is chosen large enough. By the same interpolation, we also bound $N_\pi(r)$ for $0\le r\le s$. Note that the final bound is uniform in $s$ because each step adds only $\beta_1a_s^{-(M+1)/(2M)}$ to the previous one.

\paragraph{Negative powers.}
Here, $\phi$ and $\pi$ are symmetric, and hence by taking adjoints, we obtain $N_\phi(r)=N_\phi(-r-1/(2M))$ and $N_\pi(r)=N_\pi(-r-1/2)$. These identities reduce the field at $-s\le r\le-1/(2M)$ and the momentum at $-s\le r\le-1/2$ to the nonnegative powers bounded above. Finally, the remaining intervals $-1/(2M)<r<0$ and $-1/2<r<0$ follow from the inequality~\eqref{eq:app-interpolation} between their endpoints, applied with $A_s^{1/(2M)}$ and $A_s^{1/2}$ in place of $A$. This completes the proof of Lemma~\ref{lem:weighted-app}.

\paragraph{Domains.}
The one-dimensional Schr\"odinger operator $h$ has compact resolvent because its form domain embeds compactly into $L^2$ by the tail estimate from the inequality~\eqref{eq:app-coercive} and local Rellich compactness. Its eigenfunctions are Schwartz functions by the regularity argument of Appendix~\ref{app:ground}. Let $\mathcal D$ denote their finite linear combinations. Real powers of $A_s$ map $\mathcal D$ into itself, $\phi$ and $\pi$ map it into Schwartz functions, and Schwartz functions belong to the domains of all powers of $A_s$. Hence, the operators in Eqs.~\eqref{eq:app-weighted}--\eqref{eq:app-step-pi} are defined on $\mathcal D$, the commutator identities hold there, and the bounds proved on $\mathcal D$ extend by continuity. When a bounded extension is multiplied by further weighted operators, as in the products below, we insert finite spectral projections of $A_s$ and remove them with the bounds already proved. The closedness of the powers of $A_s$ identifies the limits with the operators defined directly. The products of polynomials in $\phi$ and $\pi$ used below are treated in this way, and their norm bounds give the corresponding domain inclusions and quadratic-form inequalities.

\subsection{The spatial moment comparison and the all-time bound}

Let $m_{i,s}(t)=\operatorname{tr}[\rho(t)A_{i,s}^s]$, where $\rho(t)=e^{-\ii Ht}\rho e^{\ii Ht}$. In the following, we first compute the derivatives of moments in the finite-dimensional energy projections of Sec.~\ref{appmom:domains}. The integrated estimates hold for the original dynamics whenever the stated initial moments are finite. Because $A_{i,s}$ is a function of $h_i$, all onsite terms drop out of $\ii[H,A_{i,s}^s]$, and $[\phi_i,A_{i,s}]=2\ii\mu_i\pi_i$ gives, for a bond $ij$,
\begin{equation}
 \ii[J_{ij}\phi_i\phi_j,A_{i,s}^s]
 =-2\mu_iJ_{ij}\sum_{l=0}^{s-1}A_{i,s}^{l}\pi_iA_{i,s}^{s-1-l}\phi_j .
 \label{eq:app-current}
\end{equation}
Let $\Xi=A_{i,s}^{s/2-1/4}A_{j,s}^{1/(4M)}$. For each $l$, the operator $\Xi^{-1}A_{i,s}^{l}\pi_iA_{i,s}^{s-1-l}\phi_j\Xi^{-1}$ is the tensor product of $A_{i,s}^{r}\pi_iA_{i,s}^{-r-1/2}$ with $r=l-s/2+1/4$, $|r|\le s/2$, and $A_{j,s}^{-1/(4M)}\phi_jA_{j,s}^{-1/(4M)}$. We bound the first factor by Lemma~\ref{lem:weighted-app} and the second by $\pm\phi_j\preceq|\phi_j|\preceq CA_{j,s}^{1/(2M)}$. For a normalized state $\sigma$ with $\operatorname{tr}(\sigma\Xi^2)<\infty$ and a bounded operator $O$, $|\operatorname{tr}(\sigma\Xi O\Xi)|\le\|O\|\,\|\Xi\sigma^{1/2}\|_2^2=\|O\|\operatorname{tr}(\sigma\Xi^2)$. By summing over $l$, we obtain
\begin{equation}
 \big|\operatorname{tr}\big(\sigma\,\ii[J_{ij}\phi_i\phi_j,A_{i,s}^s]\big)\big|
 \le CsG_{ij}\operatorname{tr}\big(\sigma A_{i,s}^{s-1/2}A_{j,s}^{1/(2M)}\big) .
 \label{eq:app-current-bound}
\end{equation}
At $s=1$, Eq.~\eqref{eq:app-current} reduces to the current $-2\mu_iJ_{ij}\pi_i\phi_j$.

For $x,y>0$, the weighted arithmetic--geometric mean inequality applied to $x^s,y^s,1$ with weights $1-1/(2s),1/(2Ms),\delta/s$, respectively, where $\delta=(M-1)/(2M)$, gives
\begin{equation}
 x^{s-1/2}y^{1/(2M)}
 \le \left(1-\frac1{2s}\right)x^s+\frac{1}{2Ms}y^s+\frac{\delta}{s}.
\end{equation}
We apply this inequality to the commuting operators $A_{i,s}$ and $A_{j,s}$ in their joint spectral representation. Because $A_{i,s}\ge1$, inserting the result into the inequality~\eqref{eq:app-current-bound} and summing the bonds incident on $i$ yield
\begin{align}
 \pm\ii[H,A_{i,s}^s]
   &\preceq Csg A_{i,s}^s+C\sum_jG_{ij}A_{j,s}^s,\nonumber\\
 m_{i,s}(t)&\le e^{Csg|t|}\sum_j[e^{C|t|G}]_{ij}m_{j,s}(0).
 \label{eq:single-kernel}
\end{align}
Here, $P\preceq Q$ means $P[\psi]\le Q[\psi]$ on the form domain of $Q$ (an operator inequality in the sense of quadratic forms), and $\pm B\preceq Q$ means $|B[\psi]|\le Q[\psi]$ there. The second line follows by integrating the componentwise differential inequality in the first. The comparison matrix $Csg\,1+CG$ has nonnegative entries, and hence the iteration of its integral equation bounds every component by the corresponding matrix exponential. The two signs allow either direction of time. If $d(i,j)>k r_*$, then $(G^k)_{ij}=0$, while $\sum_j(G^k)_{ij}\le g^k$. Therefore, by summing the exponential series, we obtain, for $u\ge0$,
\begin{align}
 \sum_j[e^{CuG}]_{ij}&\le e^{Cgu},\quad
 [e^{CuG}]_{ij}\le e^{-\eta d(i,j)+Cgu e^{\eta r_*}}
 \quad (\eta>0).
 \label{eq:app-kernel-decay}
\end{align}
The factor proportional to $s$ in the inequality~\eqref{eq:single-kernel} multiplies the identity in the comparison matrix and therefore keeps the propagation matrix in the inequality~\eqref{eq:app-kernel-decay} independent of $s$.

For long times, we keep the missing energy power $\delta$ instead of absorbing it as in the arithmetic--geometric mean inequality above. H\"older's inequality for the joint spectral distribution of $A_{i,s}$ and $A_{j,s}$ in the state $\rho(t)$, using the same three weights, gives
\begin{align}
 \operatorname{tr}\big(\rho(t)A_{i,s}^{s-1/2}A_{j,s}^{1/(2M)}\big)
 &\le m_{i,s}^{1-1/(2s)}\,m_{j,s}^{1/(2Ms)},\nonumber\\
 |\dot m_{i,s}|&\le Cs\sum_jG_{ij}
       m_{i,s}^{1-1/(2s)}m_{j,s}^{1/(2Ms)} .
 \label{eq:mom-nonlinear}
\end{align}
Correlated states are allowed because only the commutativity of the two local energies enters. We define $m_s^*(t)=\max_i m_{i,s}(t)$. Its upper right derivative is bounded by the largest derivative among sites attaining this maximum. Then, the last line implies $D^+m_s^*\le Csg(m_s^*)^{1-\delta/s}$. Here, we have $m_s^*\ge a_s^s>0$, and hence by multiplying by $(\delta/s)(m_s^*)^{\delta/s-1}$ and integrating it, we obtain
\begin{equation}
 [m_s^*(t)]^{\delta/s}\le[m_s^*(0)]^{\delta/s}+Cg|t|.
 \label{eq:global-nonlinear}
\end{equation}
Every spatial restriction $H_Z$ satisfies the same estimates because dropping bonds decreases their absolute coupling matrix entrywise. Sites outside $Z$ have constant moments. On a sequence of restricted evolutions, the increment in the inequality~\eqref{eq:global-nonlinear} adds over the absolute step durations.

\subsection{Products of local-energy moments}

For a multi-index $\mathbf r=(r_i)$ with $r_i\ge0$ and $\sum_i r_i=s$, we define $\mathsf E_{\mathbf r}=\prod_i A_{i,s}^{r_i}$. All factors use the shift $a_s$ of the total order. For a bond $ij$, the Leibniz rule gives
\begin{equation}
 [\phi_i\phi_j,\mathsf E_{\mathbf r}]
 =\Big([\phi_i,A_{i,s}^{r_i}]\,\phi_jA_{j,s}^{r_j}
   +A_{i,s}^{r_i}\phi_i\,[\phi_j,A_{j,s}^{r_j}]\Big)
   \prod_{k\ne i,j}A_{k,s}^{r_k} .
 \label{eq:app-leibniz}
\end{equation}
Expanding $[\phi_i,A_{i,s}^{r_i}]$ as in Eq.~\eqref{eq:app-current}, the first term is $2\ii\mu_i$ times a sum of $r_i$ operators $A_{i,s}^{l}\pi_iA_{i,s}^{r_i-1-l}\phi_jA_{j,s}^{r_j}\prod_{k\ne i,j}A_{k,s}^{r_k}$. We place
\begin{equation}
 \Xi=A_{i,s}^{(r_i-1/2)/2}A_{j,s}^{(r_j+1/(2M))/2}\prod_{k\ne i,j}A_{k,s}^{r_k/2}
\end{equation}
on both sides. Here, the factors at the other sites cancel exactly, so that no constant depends on the number of sites that carry factors. Those at $i$ and $j$ become $A_{i,s}^{r}\pi_iA_{i,s}^{-r-1/2}$ with $r=l-r_i/2+1/4$ and $A_{j,s}^{r'}\phi_jA_{j,s}^{-r'-1/(2M)}$ with $r'=-r_j/2-1/(4M)$. Both are bounded by Lemma~\ref{lem:weighted-app}. As in the inequality~\eqref{eq:app-current-bound}, the expectation of each operator in a vector $\psi$ with finite moments is at most $C\langle\psi,A_{i,s}^{r_i-1/2}A_{j,s}^{r_j+1/(2M)}\prod_{k\ne i,j}A_{k,s}^{r_k}\psi\rangle$. We treat the second term in Eq.~\eqref{eq:app-leibniz} in the same way with $i$ and $j$ exchanged. For $x,y\ge1$, we have $x^{1/2}y^{1/(2M)}\le x+y$, and hence
\begin{equation}
 A_{i,s}^{r_i-1/2}A_{j,s}^{r_j+1/(2M)}\prod_{k\ne i,j}A_{k,s}^{r_k}
 \preceq \mathsf E_{\mathbf r}+\mathsf E_{\mathbf r-\mathbf e_i+\mathbf e_j},
\end{equation}
where $\mathbf e_i$ denotes the unit vector at site $i$. By summing over $l$ and over the bonds, and using $\sum_ir_i=s$ and $\sum_jG_{ij}\le g$, we obtain
\begin{equation}
 \pm\ii[H,\mathsf E_{\mathbf r}]\preceq Csg\mathsf E_{\mathbf r}
       +C\sum_{i,j:\,r_i>0}G_{ij}r_i
          \mathsf E_{\mathbf r-\mathbf e_i+\mathbf e_j}.
 \label{eq:mom-mixed}
\end{equation}

The comparison matrix acts on degree-$s$ monomials in commuting variables through $C\sum_{ij}G_{ij}x_j\partial_{x_i}$, apart from the common diagonal $Csg$. Therefore, its exponential replaces each $x_i$ by $\sum_j[e^{C|t|G}]_{ij}x_j$. Expanding products of regional sums into nonnegative integer combinations of monomials gives the regional bound
\begin{equation}
 \tau_H^t\!\left(\prod_{b=1}^s\sum_{i\in X_b}A_{i,s}\right)
 \preceq e^{Csg|t|}\prod_{b=1}^s
      \left(\sum_{i\in X_b}\sum_j[e^{C|t|G}]_{ij}A_{j,s}\right).
 \label{eq:app-region-kernel}
\end{equation}
In particular, no moment of total order exceeding $s$ is needed to propagate the left-hand side.

\subsection{Field and occupation moments}

We next derive the conversions used for the field cutoff and for the truncation to a finite Fock space. The operators $\phi^{Ms}A_s^{-s/2}$ and $\pi^sA_s^{-s/2}$ are the ordered products of the weighted operators $A_s^{\nu/(2M)}\phi A_s^{-(\nu+1)/(2M)}$, $0\le\nu<Ms$, and $A_s^{\nu/2}\pi A_s^{-(\nu+1)/2}$, $0\le\nu<s$, respectively. Lemma~\ref{lem:weighted-app} gives $\|\phi^{Ms}A_s^{-s/2}\|\le C^{Ms}$ and $\|\pi^sA_s^{-s/2}\|\le C^s$. For the occupation, $n+1=(\pi^2+\phi^2+1)/2$, and
\begin{align*}
 A_s^r\pi^2A_s^{-r-1}
 &=\big(A_s^r\pi A_s^{-r-1/2}\big)\big(A_s^{r+1/2}\pi A_s^{-r-1}\big),\\
 A_s^r\phi^2A_s^{-r-1}
 &=\big(A_s^r\phi A_s^{-r-1/(2M)}\big)\big(A_s^{r+1/(2M)}\phi A_s^{-r-1/M}\big)A_s^{-1+1/M} .
\end{align*}
Thus, $\|A_s^r(n+1)A_s^{-r-1}\|\le C$ for $0\le r<\lceil s/2\rceil$. With $k=\lceil s/2\rceil$, the ordered product of these $k$ factors is $(n+1)^kA_s^{-k}$, which has norm at most $C^k$. By squaring these bounds and, for the occupation at odd $s$, applying the operator monotonicity of $x\mapsto x^{s/(2k)}$, we obtain
\begin{equation}
 \phi_i^{2Ms}\preceq C^s A_{i,s}^s,\quad
 \pi_i^{2s}\preceq C^s A_{i,s}^s,\quad
 (n_i+1)^s\preceq C^s A_{i,s}^s .
 \label{eq:physical-moments}
\end{equation}
If $\sup_i[\operatorname{tr}(\rho h_i^s)]^{1/s}\le Bs^\kappa$ with $\kappa\ge2M$, the triangle inequality for the spectral distribution of $h_i$ gives $[m_s^*(0)]^{1/s}\le Bs^\kappa+a_s\le Cs^\kappa$. Then, the inequality~\eqref{eq:global-nonlinear} implies $[m_s^*(t)]^{1/s}\le C(s^{\kappa\delta}+g|t|)^{1/\delta}$. Taking the $2Ms$th and $s$th roots of the first and third inequalities in Eq.~\eqref{eq:physical-moments}, respectively, yields
\begin{align}
 \sup_i\langle|\phi_i|^{2Ms}\rangle_{\rho(t)}^{1/(2Ms)}
 &\le C\big[s^{\kappa/(2M)}+|t|^{1/(M-1)}\big],
 \label{eq:field-global}\\
 \sup_i\langle(n_i+1)^s\rangle_{\rho(t)}^{1/s}
 &\le C\big[s^\kappa+|t|^{2M/(M-1)}\big].
 \label{eq:mom-number-growth}
\end{align}
The powers of time follow from $2M\delta=M-1$ and $1/\delta=2M/(M-1)$.

To obtain the energy hypothesis from an initial occupation distribution, we express $h$ as a polynomial in $(\phi+\ii\pi)/\sqrt2$ and its adjoint. This polynomial has degree at most $2M$ and the sum of absolute coefficients is bounded by $C$. Expanding $h^r$ into products of at most $2Mr$ ladder operators costs total coefficient at most $C^r$. A fixed product of $\ell$ ladder operators sends $|j\rangle$ to a multiple of $|j+d\rangle$, or to zero, with $d$ fixed by the product. At each step, the occupation has increased by at most $\ell$, so the product of ladder matrix elements is bounded by $(j+\ell+1)^{\ell/2}$. Distinct input levels have orthogonal nonzero outputs for this product. Taking its norm on $\psi=\sum_j\psi_j|j\rangle$ and then using the triangle inequality gives
\begin{equation}
 \|h^r\psi\|\le C^r\|(n+2Mr+1)^{Mr}\psi\|.
\end{equation}
The finite Fock projections converge in the graph norm on the right. Therefore, the closedness of $h^r$ extends this estimate and its domain inclusion from the finite Fock span. Squaring gives $h^{2r}\preceq C^{2r}(n+2Mr+1)^{2Mr}$.

For odd as well as even $s$, take $r=\lceil s/2\rceil$ and $\theta=s/(2r)\le1$. By using the operator monotonicity of $x\mapsto x^\theta$ (see Sec.~\ref{appmom:weighted}) and $r\le s$, we obtain
\begin{equation}
 h_i^s\preceq C^s(n_i+C_1s)^{Ms}.
 \label{eq:energy-from-number}
\end{equation}
For $\sup_i\langle(n_i+1)^p\rangle^{1/p}\le B_n p^{\kappa_n}$ with $\kappa_n\ge1$, Minkowski's inequality for the number distribution gives
\begin{equation}
 \langle h_i^s\rangle^{1/s}
 \le C\bigl[\langle(n_i+1)^{Ms}\rangle^{1/(Ms)}+C_1s\bigr]^M
 \le C\bigl[B_n(Ms)^{\kappa_n}+C_1s\bigr]^M .
\end{equation}
Adding $a_s=O(s^{2M})$ yields the admissible exponent $\kappa=M\max\{\kappa_n,2\}$. Note that the operator comparison covers an arbitrary initial density matrix satisfying the occupation hypothesis.

\paragraph{Displacement operators and restricted evolutions.}
For $W=e^{\ii(u\phi+v\pi)}$, we have $W^\dagger\phi W=\phi-v$ and $W^\dagger\pi W=\pi+u$, and hence
\begin{equation}
 W^\dagger A_sW-A_s=2\mu u\pi+\mu u^2+V(\phi-v)-V(\phi) ,
\end{equation}
and $V(\phi-v)-V(\phi)$ is a polynomial in $\phi$ of degree at most $2M-1$ with coefficients bounded in terms of $|v|$. We factorize each power $\phi^d$ as in Eq.~\eqref{eq:app-step-pi}, with $k-1$ replaced by $r$, which leaves the factor $A_s^{-1+d/(2M)}$ of norm at most $a_s^{-1/(2M)}$. Together with $\|A_s^r\pi A_s^{-r-1}\|\le Ca_s^{-1/2}\le Ca_s^{-1/(2M)}$, these bounds give
\begin{equation}
 \big\|A_s^r(W^\dagger A_sW-A_s)A_s^{-r-1}\big\|\le C_Wa_s^{-1/(2M)},
 \quad 0\le r<\lceil s/2\rceil ,
\end{equation}
where $C_W$ depends on the bound on $|u|$ and $|v|$, and all the weighted powers involved are smaller than $s$. With $k=\lceil s/2\rceil$, the operator $(W^\dagger A_sW)^kA_s^{-k}$ is the ordered product of the $k$ factors $A_s^r(W^\dagger A_sW)A_s^{-r-1}$, $0\le r<k$, each of norm at most $1+C_Wa_s^{-1/(2M)}$. From $(W^\dagger A_sW)^{2k}=W^\dagger A_s^{2k}W$, by squaring it and applying the operator monotonicity of $x\mapsto x^{s/(2k)}$, we obtain $W^\dagger A_s^sW\preceq(1+C_Wa_s^{-1/(2M)})^sA_s^s$. As $a_s^{-1/(2M)}=C_*^{-1/2}s^{-1}$, we obtain
\begin{equation}
 W^\dagger A_{i,s}^s W\preceq C_W' A_{i,s}^s ,\quad
 C_W'=e^{C_W/\sqrt{C_*}} .
 \label{eq:W-moment}
\end{equation}
For the multisite $W_X$, equality with prefactor one holds outside $X$. We write $y=(m_s^*)^{\delta/s}$. A restricted evolution of duration $t_1$ gives $y\le y(0)+Cg|t_1|$, a displacement multiplies this bound by at most $(C_W')^{\delta/s}\le C_W'$, and a subsequent restricted evolution of duration $t_2$ adds $Cg|t_2|$. Repeated restricted steps obey the same additive estimate. For every sequence of total absolute time $T$ with one displacement and any number of original restricted evolutions, this gives $y\le C(s^{\kappa\delta}+1+T)$. Therefore, the inequalities~\eqref{eq:field-global} and \eqref{eq:mom-number-growth} apply to these sequences with $|t|$ replaced by $1+T$.

\subsection{Energy projection and removal of the cutoff}
\label{appmom:domains}

Let $H_0=\sum_i h_i$ and $V=H-H_0$. For distinct $i,j$, the fields commute, and the lower bound on $V_i$ with $2M\ge4$ implies on the Schwartz core
\begin{equation}
 \|\phi_i\phi_j\psi\|^2\le\tfrac12\langle\psi,(\phi_i^4+\phi_j^4)\psi\rangle
 \le C\langle\psi,(h_i+h_j)\psi\rangle .
\end{equation}
The tensor products of the local Schwartz eigenfunctions span an operator core for $H_0$ and for the commuting products of powers of the $h_i$. Summing the preceding estimate gives $\|V\psi\|\le C_\Lambda\|H_0^{1/2}\psi\|$, and hence $\|V\psi\|\le\epsilon\|H_0\psi\|+C_{\Lambda,\epsilon}\|\psi\|$ for every $\epsilon>0$. By the Kato--Rellich theorem, $H$ is self-adjoint on $D(H_0)$ and bounded below. Cutting off the field at either endpoint reduces its absolute value, so the same domain bound applies to bonds with cut-off fields. Restricted Hamiltonians are defined on their active tensor factors. All volume-dependent constants in this paragraph are used only for domain statements.

We set $\Pi_E=\prod_i\Pi_{\{h_i\le E\}}$ and $\widetilde H_E=H_0+\Pi_E V \Pi_E$. The finite-dimensional range of $\Pi_E$ reduces $\widetilde H_E$. For any energy monomial $B$ in the comparisons above, $[\Pi_E,B]=0$ and
\begin{equation}
 [\Pi_E H \Pi_E,B]\big|_{\operatorname{Ran}\Pi_E}
    =\Pi_E[H,B]\Pi_E\big|_{\operatorname{Ran}\Pi_E}.
\end{equation}
Consequently, this projection preserves the two signs of every linear comparison at each moment order. The nonlinear estimate follows because the inequality~\eqref{eq:app-current-bound} holds for every normalized state with finite moments, in particular for the normalized evolved state on this finite-dimensional range, and because H\"older's inequality applies to the joint spectral distribution of the local energies in this state. In particular, all constants in the inequalities~\eqref{eq:single-kernel} and \eqref{eq:global-nonlinear} apply at every $E$.

For $\psi\in D(H_0)$, the estimate
\begin{equation}
 \|(V-\Pi_E V \Pi_E)\psi\|\le\|(1-\Pi_E)V\psi\|
       + C_\Lambda\|H_0^{1/2}(1-\Pi_E)\psi\|
\end{equation}
tends to zero as $E\to\infty$. By applying the resolvent identity to $(H-z)^{-1}\psi\in D(H_0)$ with $\operatorname{Im}z\ne0$, we obtain the strong resolvent convergence, and hence the corresponding unitaries converge strongly on compact time intervals. The normalized projected initial states $\rho_E=\Pi_E\rho \Pi_E/\operatorname{tr}(\Pi_E\rho)$ converge to $\rho$ in trace norm, and their initial moments converge to those of $\rho$ by positivity, monotone convergence of $\Pi_E$, and commutation with $B$. Consequently, the evolved states also converge in trace norm. For $B\ge0$,
\begin{equation}
 \operatorname{tr}(\rho(t)B)
 =\sup_{K>0}\lim_{E\to\infty}\operatorname{tr}[\rho_E(t)\min(B,K)]
 \le\liminf_{E\to\infty}\operatorname{tr}[\rho_E(t)B].
\end{equation}
This completes the proof of the integrated comparisons in the original dynamics. By the same construction on the active tensor factors, we obtain the restricted evolutions.

Under the full sequence of input moments, one can also pass the differential identity to the original evolution. We fix $s$ and a compact time interval, and write $\mathcal J_{i,s}=\ii[H,A_{i,s}^s]$, which is a polynomial in the fields and the momenta. By applying the inequality~\eqref{eq:global-nonlinear} to the projected states at order $s+1$, we bound $\operatorname{tr}[\rho_E(t)A_{j,s+1}^{s+1}]$ uniformly in $E,t$ for every $j$. The same bound holds for $\rho(t)$ by the preceding limit. In finite volume, $(1+H_0)^{s+1}\preceq(|\Lambda|+1)^s(1+\sum_jh_j^{s+1})$ by commutation, so that $\operatorname{tr}[\sigma(1+H_0)^{s+1}]\le C_{\Lambda,s}$ for each of these states $\sigma$, with a constant $C_{\Lambda,s}$ that depends on the volume and on $s$. As in the inequality~\eqref{eq:app-current-bound}, Lemma~\ref{lem:weighted-app} gives $|\langle\psi,\mathcal J_{i,s}\psi'\rangle|\le C_{\Lambda,s}\|(1+H_0)^{s/2}\psi\|\,\|(1+H_0)^{s/2}\psi'\|$. Let $\Pi_K$ be the spectral projection of $H_0$ onto $[0,K]$, which has finite rank. We write $\mathcal J_{i,s}-\Pi_K\mathcal J_{i,s}\Pi_K=(1-\Pi_K)\mathcal J_{i,s}+\Pi_K\mathcal J_{i,s}(1-\Pi_K)$ and apply the Cauchy--Schwarz inequality in the eigenbasis of $\sigma$. From $(1-\Pi_K)(1+H_0)^s\preceq(1+H_0)^{s+1}/(1+K)$, we obtain
\begin{equation}
 \big|\operatorname{tr}[\sigma(\mathcal J_{i,s}-\Pi_K\mathcal J_{i,s}\Pi_K)]\big|
 \le 2C_{\Lambda,s}\{\operatorname{tr}[\sigma(1+H_0)^s]\}^{1/2}
      \{\operatorname{tr}[\sigma(1-\Pi_K)(1+H_0)^s]\}^{1/2}
 \le\frac{C_{\Lambda,s}}{\sqrt{1+K}} .
\end{equation}
The moment $A_{i,s}^s$ commutes with $\Pi_K$, and its truncation error is bounded by $C_{\Lambda,s}/(1+K)$. For fixed $K$, the truncated operators are bounded, and $\rho_E(t)\to\rho(t)$ in trace norm, uniformly on the compact time interval. Therefore, passing first $E$ and then $K$ to infinity preserves the time-integrated commutator identity. The current expectation $\operatorname{tr}[\rho(t)\mathcal J_{i,s}]$ is continuous in $t$, as a uniform limit of continuous functions. This gives the differentiated statement for the all-orders input. At a single finite order, the integrated comparisons follow directly from the lower semicontinuity argument above.

Finally, let $\xi$ be $\rho^{1/2}$ after left multiplication by a product of original evolutions and displacement operators as above. All relevant moments of $e^{-\ii Gv}\xi$ are bounded on compact intervals for $G=H$ or $H_Z$. In finite volume, $(\sum_i h_i)^4\le |\Lambda|^3\sum_i h_i^4$ by commutation, so the fourth local moments bound $\|H_0^2e^{-\ii Gv}\xi\|_2$. By applying $\|H_0\eta\|_2^2\le\|\eta\|_2\|H_0^2\eta\|_2$ to $\eta=(e^{-\ii Gv}-e^{-\ii Gu})\xi$, we obtain graph-norm continuity from strong continuity in the Hilbert--Schmidt space. For the corresponding Hamiltonian $K$ with cut-off fields, $G-K$ is bounded from this graph domain into Hilbert--Schmidt space. Differentiating $e^{-\ii K(t-v)}e^{-\ii Gv}\xi$ in $v$ and integrating gives
\begin{equation}
 (e^{-\ii Gt}-e^{-\ii Kt})\xi
 =-\ii\int_0^t e^{-\ii K(t-v)}(G-K)e^{-\ii Gv}\xi\,dv .
 \label{eq:mom-duhamel}
\end{equation}
The difference of the generators in this Bochner integral acts on the state obtained by evolution with $G$. Therefore, the field tails are always evaluated along the original evolution.

\section{Local approximation of displacement operators}\label{app:locality}

In this appendix, we prove the local approximation bounds on a finite graph of polynomial volume growth for the degree-$2M$ potentials of Appendix~\ref{app:moments}. We assume $M\ge2$, the condition~\eqref{eq:initial-moment} with $\kappa\ge2M$, and a uniform bound on the displacement at each site. All constants used below are independent of the volume. We give the estimates for $t\ge0$, and changing all evolutions from forward to backward or conversely preserves each estimate because the signs of the commutators can be reversed in the moment bounds.

\subsection{Local change of generator and the states in Duhamel's formula}

Let $S$ be a set of sites and $L\ge1$. We replace each occurrence of $\phi_i$ in a bond by $f_L(\phi_i)$ for $i\in S$, using the cutoff function in Eq.~\eqref{eq:ex-cap}, and denote by $K$ the resulting Hamiltonian and by $K_Z$ its restriction to $Z$. For a modified bond $\{i,j\}$, let $Q$ be an upper bound on both $\langle |\phi_i|^{2Ms}\rangle_\sigma^{1/(2Ms)}$ and $\langle |\phi_j|^{2Ms}\rangle_\sigma^{1/(2Ms)}$. We take $s\ge2$ and $Ms\ge4$. Here, $\phi_i^{(L)}$ denotes the cut-off field $f_L(\phi_i)$ for $i\in S$ and the original field otherwise. By adapting the pointwise argument of Ref.~\cite[Eq.~(2.10)]{LS}, we note that the difference between the original and cut-off field products vanishes when both fields have absolute values at most $L$, and that otherwise its absolute value is bounded by the product of the absolute values of the original fields. Therefore, by using the joint spectral measure of $\phi_i$ and $\phi_j$, we obtain
\begin{align}
 \langle(\phi_i\phi_j-\phi_i^{(L)}\phi_j^{(L)})^2
 \rangle_\sigma
 &\le L^{4-2Ms}
 \langle|\phi_i|^{2Ms}+|\phi_j|^{2Ms}\rangle_\sigma
 \nonumber\\
 &\le 2L^{4-2Ms}Q^{2Ms}.
\end{align}
Taking the square root and using $G_{ij}=|J_{ij}|$ gives the one-bond error
\begin{equation}
 \|J_{ij}(\phi_i\phi_j-\phi_i^{(L)}\phi_j^{(L)})
 \|_{\sigma,2}
 \le 2G_{ij}Q^2(Q/L)^{Ms-2}
 \le 2G_{ij}Q^2e^{-8s}.
 \label{eq:loc-bond}
\end{equation}
The last inequality holds, for example, if $L\ge e^{16}Q$, where we use $Ms-2\ge s$ for $M\ge2$ and $s\ge2$. The same estimate applies to an operator $\xi$ with $\xi\xi^\dagger=\sigma$, which represents a purification of $\sigma$ in the Hilbert--Schmidt space, because $\|B\xi\|_2^2=\tr(\sigma B^\dagger B)$.

Let $G=H$ or $H_Z$, let $K_G$ be the corresponding Hamiltonian with cut-off fields, and set $U=e^{-\ii Gu}$ and $V=e^{-\ii K_Gu}$ for $u\ge0$. The identity
\begin{equation}
 U^\dagger O U-V^\dagger O V=(U^\dagger-V^\dagger)O U+V^\dagger O(U-V)
\end{equation}
gives
\begin{equation}
 \|(\tau_G^u(O)-\tau_{K_G}^u(O))\rho^{1/2}\|_2
 \le\|(U^\dagger-V^\dagger)O U\rho^{1/2}\|_2
       +\|O\|\|(U-V)\rho^{1/2}\|_2 .
 \label{eq:loc-observable-duhamel}
\end{equation}
When we apply Eq.~\eqref{eq:mom-duhamel} separately to the two terms, we use the identities
\begin{align}
 (U-V)\xi &=-\ii\int_0^u e^{-\ii K_G(u-v)}(G-K_G)e^{-\ii Gv}\xi\,dv,\nonumber\\
 (U^\dagger-V^\dagger)\xi &=\ii\int_0^u e^{\ii K_G(u-v)}(G-K_G)e^{\ii Gv}\xi\,dv .
 \label{eq:loc-directions}
\end{align}
The right inputs in the first and second lines are $\xi=\rho^{1/2}$ and $\xi=Oe^{-\ii Gu}\rho^{1/2}$, respectively. Note that the graph-norm argument of Appendix~\ref{app:moments} applies to the original evolutions and displaced states considered here. Thus, in the inequality~\eqref{eq:loc-bond}, we need the moments in the states represented by the operators
\begin{equation}
 e^{-\ii Gv}\rho^{1/2},\quad
 e^{\ii Gv}Oe^{-\ii Gu}\rho^{1/2},\quad 0\le v\le u.
 \label{eq:loc-inputs}
\end{equation}
The unitaries multiplying $G-K_G$ from the left do not change the norm.

\subsection{Bounded interactions between the two cuts}

For a bounded observable $O$ supported on $Y$, we take
\begin{equation}
 S=Y[4r]\setminus Y[r],\quad Z=Y[3r],\quad r\ge8r_* .
 \label{eq:loc-annulus}
\end{equation}
We recall the bounded-interaction commutator estimate on an arbitrary subgraph. Let us suppose that every interaction on an edge $e=\{i,j\}$ of range $r_*$ has norm at most $G_{ij}L^2$. For arbitrary bounded $A_{X_1},B_{X_2}$ and every $\eta>0$,
\begin{equation}
 \|[\tau^v(A_{X_1}),B_{X_2}]\|
 \le 2\|A_{X_1}\|\|B_{X_2}\||X_1|
       e^{4gL^2e^{\eta r_*}|v|-\eta d(X_1,X_2)} .
 \label{eq:loc-bounded-LR}
\end{equation}
To see that the onsite terms do not affect this bound, we pass to the interaction picture of the sum of onsite terms. Each $\Phi_e(v)$ is supported on $e$, is strongly continuous, and retains its norm bound. The free onsite conjugation of the observable also preserves its support and norm. For a fixed $B_{X_2}$, let $C_B(X_1,v)$ be the supremum of the interaction-picture commutator norm over unit-norm first observables on $X_1$. By using the Jacobi identity in the commutator evolution, we bound it by
\begin{equation}
 C_B(X_1,v)\le 2\|B_{X_2}\|\mathbf1_{X_1\cap X_2\ne\varnothing}
 +2\sum_{e\cap X_1\ne\varnothing}\int_0^{|v|}\|\Phi_e(w)\|C_B(e,w)\,dw .
\end{equation}
Indeed, the homogeneous term is generated by commutation with the sum of evolved interactions touching $X_1$, and its propagator acts by unitary conjugation. The remaining terms are commutators of the evolved first observable with $[\tau^w(\Phi_e(w)),B_{X_2}]$. Each is bounded by twice the norm of the first observable times that second commutator norm. This derivation can be carried out using strong operator integrals throughout.

After $k$ iterations, only paths with $e_1$ meeting $X_1$, $e_k$ meeting $X_2$, and successive edges intersecting contribute. The sum of first-edge norms is at most $|X_1|gL^2$, and at each later step the sum of candidate edge norms is at most $2gL^2$. Ordered integration gives $|v|^k/k!$. A connecting path satisfies $kr_*\ge d(X_1,X_2)$. Multiplying the $k$th term by $e^{\eta(kr_*-d(X_1,X_2))}\ge1$ and summing gives the inequality~\eqref{eq:loc-bounded-LR}, including the $k=0$ term for overlapping supports. The bounded Dyson series in finite volume justifies the iteration and limit. This proves the version of the bounded-interaction argument~\cite{NRSS} used below.

We first remove the bonds $b$ crossing from $Z$ to $Z^c$. Both endpoints have distance from $Y$ between $3r-r_*$ and $3r+r_*$, so these bonds are bounded. With $K^0=K_Z+K_{Z^c}$, the Duhamel formula for a bounded perturbation gives
\begin{align}
 \|\tau_K^u(O)-\tau_{K_Z}^u(O)\|
 &\le\sum_b\int_0^u\|[b,\tau_{K^0}^v(O)]\|\,dv
 =\sum_b\int_0^u\|[\tau_{K_Z}^{-v}(b),O]\|\,dv .
 \label{eq:loc-first-cut}
\end{align}
The equality uses $\tau_{K^0}^v(O)=\tau_{K_Z}^v(O)$ and norm invariance under $\tau_{K_Z}^{-v}$. The exterior factor of $b$ stays fixed under this last evolution.

For the inner cut, we put $I=Y[r+2r_*]$, $F=Z\setminus I$, and $K_Z^0=K_I+K_F$. The boundary bonds $a$ crossing from $I$ to $F$ have both endpoints within $S$. In fact, the endpoint inside $I$ is at distance greater than $r+r_*$ from $Y$, and the endpoint in $F$ is at distance at most $r+3r_*$. Now, $[\tau_{K_Z^0}^{-v}(b),O]=0$ because $b$ lies outside $I$. Subtracting this zero commutator and applying the Duhamel formula a second time gives
\begin{align}
 \|[\tau_{K_Z}^{-v}(b),O]\|
 &\le2\|O\|\|\tau_{K_Z}^{-v}(b)-\tau_{K_Z^0}^{-v}(b)\|\nonumber\\
 &\le2\|O\|\sum_a\int_0^v\|[a,\tau_{K_Z^0}^{-w}(b)]\|\,dw .
 \label{eq:loc-second-cut}
\end{align}
The two cut identities follow from the Dyson formula for a bounded perturbation of a self-adjoint Hamiltonian. Therefore, they apply in norm to the resulting estimates even for bounded $O$ outside the domain of the unbounded onsite derivation.

We factor $a$ into its single-site operators on $I$ and $F$, and $b$ into those on $F$ and $Z^c$. Only the $F$ factor of $b$ evolves in the inequality~\eqref{eq:loc-second-cut}. The other two single-site factors, which lie outside $F$, commute with both $F$ factors, so their norms can be taken outside the commutator. The separation between the two sites in $F$ is at least
\begin{equation}
 (3r-r_*)-(r+3r_*)=2r-4r_*\ge r .
\end{equation}
As both fields of every edge within $F$ are cut off, the inequality~\eqref{eq:loc-bounded-LR} applies on $F$. Choosing a fixed $\eta>0$ bounds the integrand by $C\|a\|\|b\|e^{CgwL^2-cr}$. The sums of $\|a\|$ and $\|b\|$ at either cut are each at most $gL^2|Y[5r]|$ by the row sum of the couplings. Using $\int_0^u\int_0^v dw\,dv=u^2/2$ in the inequalities~\eqref{eq:loc-first-cut} and \eqref{eq:loc-second-cut} gives
\begin{equation}
 \|\tau_K^u(O)-\tau_{K_Z}^u(O)\|
 \le C\|O\|g^2u^2L^4 |Y[5r]|^2 e^{CguL^2-cr}.
 \label{eq:loc-buffer}
\end{equation}
If one of the boundaries is empty, its commutator sum vanishes, and the estimate also covers regions reaching the edge of the finite lattice.

\subsection{Localization under a single restricted Hamiltonian}

We take $Y=X$, $O=W_X$, and $u=t$. The operators in Eq.~\eqref{eq:loc-inputs}, for either $G=H$ or $G=H_Z$, are obtained by evolutions of total duration at most $2t$ and contain at most one displacement operator. From the final paragraph on displaced states following the inequality~\eqref{eq:W-moment}, we obtain
\begin{equation}
 Q=C\big[s^{\kappa/(2M)}+(1+t)^{1/(M-1)}\big]
\end{equation}
as a common upper bound on the $2Ms$th roots of all field moments needed in the inequality~\eqref{eq:loc-bond}. We take $L=e^{16}Q$ with $Q\ge1$. Summing $G_{ij}$ over all modified bonds gives at most $g|S|$ because each such bond has an endpoint in $S$. Combining the two state-dependent changes from the inequality~\eqref{eq:loc-observable-duhamel} with the spatial cut in the inequality~\eqref{eq:loc-buffer} yields
\begin{align}
 \|\tau_H^t(W_X)-\tau_{H_Z}^t(W_X)\|_{\rho,2}
 &\le Cgt|X[5r]|Q^2e^{-8s}
       + Cg^2t^2L^4|X[5r]|^2e^{CgtL^2-cr}.
 \label{eq:loc-general-error}
\end{align}
Here, $\|W_X\|=1$, and an operator-norm estimate bounds its state norm because $\tr\rho=1$.

We choose $r=\lceil A(1+t)Q^2\rceil$, increasing the fixed $A$ to ensure $r\ge8r_*$. From $Q^2\ge c_0s^2$, one can also arrange $cr-CgtL^2\ge8s$ for all $s\ge2$. The volume is bounded by $C(1+r_0+5r)^D$. Hence, both prefactors in the inequality~\eqref{eq:loc-general-error} are bounded by $C[(2+t)(2+r_0)(1+s)]^b$ with finite $b$ depending only on $D,M,\kappa$ and the fixed coefficients. We put $s=\lceil K\mathcal L_{\epsilon,t}\rceil\ge2$, with $\mathcal L_{\epsilon,t}$ from Eq.~\eqref{eq:log}. The logarithm of their sum plus $\log(1/\epsilon)$ is at most $C'(1+\mathcal L_{\epsilon,t}+\log(2K))$. Taking $K$ large gives an error below $\epsilon$. Substituting this $s$ in $R=3r$ proves
\begin{equation}
 R\le C(1+t)\big[(1+t)^{1/(M-1)}+\mathcal L_{\epsilon,t}^{\kappa/(2M)}\big]^2 .
 \label{eq:loc-general-M}
\end{equation}
From $\mathcal L_{\epsilon,t}\ge1$, the integer ceilings change only the constant. At $M=2$, this gives the inequalities~\eqref{eq:main-general} and \eqref{eq:main-cubic}.

\subsection{One short step with an evolved local observable}

Let $O=\mathcal U^\dagger W_X\mathcal U$ be supported in $Y$, where $\mathcal U$ is a product of original restricted evolutions of total absolute duration at most $T$. We set $0\le u,v\le1$ and let $G=H$ or $H_Z$. To control the operators in Eq.~\eqref{eq:loc-inputs}, we first evolve $\rho$ with $G$ for time $u$. By the row sum in the inequality~\eqref{eq:single-kernel}, all expectations of $A_{i,s}^s=(h_i+a_s)^s$ are at most $(Cs^\kappa)^s$. Inserting $O$ leaves each of these expectations unchanged for $i\notin Y$, as $O$ is a unitary supported on $Y$. On the support, one instead has the all-time bound
\begin{equation}
 \langle A_{i,s}^s\rangle^{1/s}\le C(s^{\kappa\delta}+1+T)^{1/\delta},
 \quad \delta=(M-1)/(2M).
\end{equation}
Indeed, the evolutions up to this point have total duration at most $2T+1$ and contain one displacement operator. From $s^{\kappa\delta}+1+T\le s^{\kappa\delta}(2+T)$ for $s\ge1$, dividing by the background bound on the moment costs at most another factor $C^s(2+T)^{s/\delta}$.

Let $\sigma=e^{\ii Gv}Oe^{-\ii Gu}\rho e^{\ii Gu}O^\dagger e^{-\ii Gv}$. To propagate these moments to $\sigma$, we apply the inequality~\eqref{eq:single-kernel} for time $-v$. The uniform bound propagates with the row sum of the matrix exponential $e^{Cv(|J_{ij}|)_{ij}}$, which is at most $e^{Cg}$, and for $v\le1$, the matrix elements are at most $e^{C_\eta g-\eta d(i,j)}$. With the additional diagonal prefactor in the inequality~\eqref{eq:single-kernel}, which is at most $C^s$, summing the contribution on $Y$ separately gives
\begin{equation}
 \tr(\sigma A_{i,s}^s)\le(Cs^\kappa)^s
 \left[1+|Y|e^{-\eta d(i,Y)}C^s(2+T)^{s/\delta}\right].
 \label{eq:loc-shield}
\end{equation}
We choose the coefficient in
\begin{equation}
 d(i,Y)\ge C\big[s\log(2+T)+\log(2+|Y|)\big]
 \label{eq:loc-shield-distance}
\end{equation}
so that the second term in brackets in the inequality~\eqref{eq:loc-shield} is at most one. Then, the field-to-energy comparison in the inequality~\eqref{eq:physical-moments} gives a $2Ms$th moment root bounded by $Q=Cs^{\kappa/(2M)}$. The forward input $e^{-\ii Gv}\rho^{1/2}$ has this bound at every site by the short-time comparison without an insertion.

We set $Z=Y[3r]$ and take $r-r_*$ at least the right side of the condition~\eqref{eq:loc-shield-distance}. Then, every bond incident to $S$ in Eq.~\eqref{eq:loc-annulus} has both endpoints beyond the required distance and inside $Y[5r]$. We choose $L=e^{16}Q$. The two comparisons between original and cut-off fields are bounded by $Cg u |Y[5r]| Q^2e^{-8s}$ each. With the inequality~\eqref{eq:loc-buffer}, $u\le1$, and $Q^4=C s^{2\kappa/M}$, the complete short-step error satisfies
\begin{equation}
 \|\tau_H^u(O)-\tau_{H_Z}^u(O)\|_{\rho,2}
 \le C|Y[5r]|^2(1+s)^{2\kappa/M}
 \left[e^{-8s}+e^{Cu s^{\kappa/M}-cr}\right].
 \label{eq:loc-step}
\end{equation}
These computations use the moments of $\rho$ and the support of $O$, and they hold for a nonstationary $\rho$ as well.

\subsection{Summation of short-step errors for a stationary state}

We assume that $e^{-\ii Hv}\rho e^{\ii Hv}=\rho$ for every $v$. Let $m=\max\{1,\lceil t\rceil\}$ and $u=t/m$. We define
\begin{equation}
 X_0=X,\quad O_0=W_X,\quad X_j=X_{j-1}[3r],\quad
 V_j=e^{-\ii uH_{X_j}},\quad O_j=V_j^\dagger O_{j-1}V_j .
 \label{eq:loc-iterates}
\end{equation}
Then, $O_j=(V_1\cdots V_j)^\dagger W_X(V_1\cdots V_j)$, where the product $V_1\cdots V_j$ has total duration $ju\le t$. If $D_j=\tau_H^{ju}(W_X)-O_j$, adding and subtracting $\tau_H^u(O_{j-1})$ gives
\begin{equation}
 \|D_j\|_{\rho,2}
 \le \|D_{j-1}\|_{\rho,2}
   + \|\tau_H^u(O_{j-1})-\tau_{H_{X_j}}^u(O_{j-1})\|_{\rho,2}.
\end{equation}
The first term uses Eq.~\eqref{eq:ex-isometry} for the full evolution. With $D_0=0$, it remains to control $m$ instances of the inequality~\eqref{eq:loc-step}, uniformly in $Y=X_{j-1}$.

We put $s=\lceil K\mathcal L_{\epsilon,t}\rceil$ and $r=\lceil A s^{\kappa/M}\rceil$. We fix $A$ first. From $\kappa/M\ge2$, we can choose it such that $r\ge8r_*$ and $cr-Cu s^{\kappa/M}\ge8s$ for every $s\ge2$. By the triangle inequality for the graph metric, $X_j\subseteq X[3jr]$, so $|Y[5r]|\le C[1+r_0+(3m+5)r]^D$. Therefore,
\begin{align}
 m\max_{0\le j<m}|X_j[5r]|^2(1+s)^{2\kappa/M}
 \le C_A(2+t)^{2D+1}(2+r_0)^{2D}(1+s)^{(2D+2)\kappa/M}.
 \label{eq:loc-prefactor}
\end{align}
Taking logarithms and adding $\log(1/\epsilon)$ gives at most $C_A'(1+\mathcal L_{\epsilon,t}+\log(2K))$. Consequently, we can choose $K$ such that the sum of the $m$ errors bounded by the inequality~\eqref{eq:loc-step} is at most $\epsilon$, provided the condition~\eqref{eq:loc-shield-distance} applies at each step.

To verify the distance condition at this same radius, note $s\log(2+t)\le s^2/K$ and $\log(2+|Y|)\le C_A'(1+\mathcal L_{\epsilon,t}+\log(2K))$ by the above volume estimate. Therefore, the required lower bound on $r-r_*$, divided by $s^2$, is at most
\begin{equation}
 C\left[\frac1K+
 \frac{C_A''(1+\log(2K))}{K^2}\right].
\end{equation}
Increasing $K$ brings this upper bound below $A/2$, while $r-r_*\ge (A/2)s^{\kappa/M}$. Both conditions now hold simultaneously with $A,K$ independent of the lattice size. The product $V_1\cdots V_m$ is supported on $X[3mr]$ and gives the approximation, with
\begin{equation}
 R=3mr\le C(1+t)\mathcal L_{\epsilon,t}^{\kappa/M}.
 \label{eq:loc-stationary-M}
\end{equation}
For $M=2$, this gives the inequalities~\eqref{eq:main-stationary} and \eqref{eq:main-almost}. For $t=0$, the identity unitary with $R=0$ suffices. All preceding bounds on positive times used absolute durations and hence apply at negative times after reversing all signs.

Both constructions use only the magnitude of the displacement when fixing their parameters, so the same local evolution works for $W_X^\dagger$. With $D$ denoting the approximation error for $W_X$, this bounds $\|D\rho^{1/2}\|_2$ and $\|D^\dagger\rho^{1/2}\|_2$ by $\epsilon$. For any bounded $B_Y$ supported outside $X[R]$, the two terms in $\tr\rho[D,B_Y]$ are bounded in absolute value by $\epsilon\|B_Y\|$ using Hilbert--Schmidt Cauchy--Schwarz. The local approximant commutes with $B_Y$, which proves the expectation-value commutator bound.

\subsection{An alternative proof using a local Fock cutoff}
\label{app:fock-shell}

The number moment in the inequality~\eqref{eq:mom-number-growth} also gives a polynomial light cone directly. In this subsection, we describe this route to quantify the velocity obtained when the usual bounded-interaction bound is applied after the projection onto oscillator levels. We fix the shell $S$ and the region $Z$ of Eq.~\eqref{eq:loc-annulus}, and at each $i\in S$, we let $\Pi_i=\Pi_{\{n_i\le n_c\}}$ and make the replacements
\begin{align}
 h_i&\longmapsto \Pi_i h_i \Pi_i+(1-\Pi_i)h_i(1-\Pi_i),\nonumber\\
 \phi_i&\longmapsto \phi_i^{\rm F}=\Pi_i\phi_i \Pi_i
 \quad\text{in every bond incident to }i .
 \label{eq:loc-fock-replacements}
\end{align}
We use $\phi_i^{\rm F}=\phi_i$ outside $S$. The resulting full Hamiltonian and its restriction to $Z$ commute with each $\Pi_i$, $i\in S$. Therefore, on their joint low-occupation sector, every site of the shell has precisely $n_c+1$ levels. The block-diagonal onsite term differs from $h_i$ by a bounded finite-rank operator because $h_i$ connects only levels at most $2M$ apart. A bond with a single projected endpoint has the form $\phi_i^{\rm F}\phi_j$ with $\phi_i^{\rm F}$ bounded and $\|\phi_j\psi\|\le C\|h_j^{1/2}\psi\|$. These facts give the same infinitesimal relative bound with respect to the sum of onsite energies on the active sites as in Appendix~\ref{appmom:domains}, for each fixed finite lattice and $n_c$. Hence, the two Duhamel formulas in Eq.~\eqref{eq:loc-directions} apply.

Let us suppose that the original states $\sigma$ appearing in Eq.~\eqref{eq:loc-inputs} satisfy $\langle(n_i+1)^s\rangle_\sigma^{1/s}\le U$ on $S$ and at all its bond neighbors, with $U\ge1$ and integer $s\ge4M$. We first estimate the error made at a single site. Let $D_i=h_i-\Pi_i h_i \Pi_i-(1-\Pi_i)h_i(1-\Pi_i)$. A product of at most $2M$ ladder operators changes the input level $m$ by at most $2M$, with matrix element bounded by $C(m+1)^M$. Accordingly, $D_i$ vanishes on $m<n_c-2M$. At each output level, Cauchy--Schwarz over the at most $4M+1$ contributing input levels gives
\begin{equation}
 D_i^\dagger D_i\preceq C(n_i+1)^{2M}\Pi_{\{n_i\ge n_c-2M\}} .
\end{equation}
Taking expectation and using $x^{2M}\mathbf 1_{x\ge b}\le x^s b^{2M-s}$ with $x=n_i+1$ gives
\begin{equation}
 \|D_i\|_{\sigma,2}
 \le C U^M\left(\frac{U}{n_c-2M+1}\right)^{(s-2M)/2},
 \quad n_c\ge2M .
 \label{eq:loc-fock-onsite}
\end{equation}

For a projected endpoint $i$, the two ladder terms similarly imply
\begin{equation}
 (\phi_i-\phi_i^{\rm F})^2\preceq C(n_i+1)\Pi_{\{n_i\ge n_c\}},
 \quad (\phi_i^{\rm F})^2,\ \phi_i^2\preceq C(n_i+1).
\end{equation}
Although $\phi_i^{\rm F}$ and $\phi_i$ need not commute, we use only the squares of the individual factors at each site. In fact,
$\phi_i\phi_j-\phi_i^{\rm F} \phi_j^{\rm F}=(\phi_i-\phi_i^{\rm F})\phi_j+\phi_i^{\rm F}(\phi_j-\phi_j^{\rm F})$.
The squared norm on $\sigma$ of the first term is at most
$C\langle(n_i+1)\Pi_{\{n_i\ge n_c\}}(n_j+1)\rangle_\sigma$,
by tensoring positive form bounds on distinct sites. In the joint distribution of the two numbers, Cauchy--Schwarz bounds this last expectation by
\begin{equation}
 \langle(n_i+1)^2\Pi_{\{n_i\ge n_c\}}\rangle_\sigma^{1/2}
 \langle(n_j+1)^2\rangle_\sigma^{1/2}
 \le U^2\left(\frac{U}{n_c+1}\right)^{(s-2)/2}.
\end{equation}
The second term has the same estimate with $j$ as the high-occupation endpoint. Finally,
\begin{equation}
 \|J_{ij}(\phi_i\phi_j-\phi_i^{\rm F} \phi_j^{\rm F})\|_{\sigma,2}
 \le C G_{ij} U\left(\frac{U}{n_c+1}\right)^{(s-2)/4}.
 \label{eq:loc-fock-bond}
\end{equation}
Each estimate applies also to an operator $\xi$ with $\xi\xi^\dagger=\sigma$.

We choose $n_c=\lceil 2M+C_0 U\rceil$ with $C_0$ a sufficiently large fixed constant. Then, both powers in the inequalities~\eqref{eq:loc-fock-onsite} and \eqref{eq:loc-fock-bond} contribute at most $e^{-8s}$. Summing onsite errors costs $|S|$, and summing incident bond weights costs at most $g|S|$. Deep inside the shell, $\|\phi_i^{\rm F}\|\le C\sqrt{n_c+1}$, so the inequality~\eqref{eq:loc-bounded-LR} applies between the two cuts with $L^2$ replaced by $C(n_c+1)$. In particular, the norm of the truncated onsite Hamiltonian does not enter the propagation rate. Let us suppose that the above number-moment bound holds on the two original trajectories for both $G=H$ and $G=H_Z$. Then, for the unitary $O=W_X$ or a restricted-evolution conjugate as in Eq.~\eqref{eq:loc-iterates}, combining both Duhamel comparisons with the two cuts in the inequality~\eqref{eq:loc-buffer} gives
\begin{align}
 \|\tau_H^u(O)-\tau_{H_Z}^u(O)\|_{\rho,2}
 \le C(1+g)|u|\,|Y[5r]|U^M e^{-8s}
 +Cg^2u^2(n_c+1)^2 |Y[5r]|^2
       e^{Cg|u|(n_c+1)-cr}.
 \label{eq:loc-fock-cut}
\end{align}
The proof used the block-diagonal extension on the entire Hilbert space. To use only its physical low sector on $S$, put $\Pi_S=\prod_{i\in S}\Pi_i$. The discarded part of the initial state satisfies
\begin{equation}
 \|(1-\Pi_S)\rho^{1/2}\|_2^2
 \le\sum_{i\in S}\langle1-\Pi_i\rangle_\rho
 \le |S|\big[U/(n_c+2)\big]^s .
\end{equation}
Normalization of the remaining part costs at most another copy of the discarded norm when the surviving probability is positive. The modified evolutions and $O$ preserve this sector because $Y\cap S=\varnothing$. Note that the spatial comparison itself requires no initial projection. In this optional projection, the initial tails enter only through the size of the shell.

For $O=W_X$ and $u=t$, the inequality~\eqref{eq:mom-number-growth} and the displacement comparison bound both original trajectories by
$U=C[s^\kappa+(1+|t|)^{2M/(M-1)}]$.
We choose $r=\lceil A(1+|t|)(n_c+1)\rceil$ and $s=\lceil K\mathcal L_{\epsilon,t}\rceil\ge4M$.
Fixing $A$ large ensures $r\ge8r_*$ and $cr-Cg|t|(n_c+1)\ge8s$.
Each prefactor in Eq.~\eqref{eq:loc-fock-cut} is a fixed polynomial in $2+|t|,2+r_0,1+s$ by the volume growth bound. Choosing $K$ large as for the bound~\eqref{eq:loc-general-M} gives error at most $\epsilon$. Thus, $R=3r$ for the original restricted Hamiltonian may be chosen to satisfy
\begin{equation}
 R\le C(1+|t|)\big[(1+|t|)^{2M/(M-1)}+\mathcal L_{\epsilon,t}^\kappa\big].
 \label{eq:loc-fock-radius}
\end{equation}
For $M=2$ at fixed $X$ and fixed accuracy, this construction gives $O((1+|t|)^5)$. The field cutoff in the bound~\eqref{eq:loc-general-M} gives $O((1+|t|)^3)$ under the same assumptions. The difference comes from the scale of the bounded bond: the harmonic occupation includes a kinetic contribution that scales as the first power of the onsite energy, whereas $|\phi|^2$ scales as its $1/M$th power.

For stationary $\rho$, one can also use Eq.~\eqref{eq:loc-fock-cut} for the short steps in Eq.~\eqref{eq:loc-iterates}. Beyond the distance in the condition~\eqref{eq:loc-shield-distance}, the inequality~\eqref{eq:loc-shield} and the number comparison in the inequality~\eqref{eq:physical-moments} give $U=Cs^\kappa$ for each original trajectory. The forward trajectory requires only the short-time moment bound. We set $r=\lceil A s^\kappa\rceil$ and $s=\lceil K\mathcal L_{\epsilon,t}\rceil\ge4M$. From $\kappa\ge2M$, this width covers $C[s\log(2+|t|)+\log(2+|Y|)]$ by the same volume estimate as in the inequality~\eqref{eq:loc-prefactor}. For sufficiently large fixed $A$ and then $K$, the two errors in Eq.~\eqref{eq:loc-fock-cut} sum to at most $\epsilon$ over all $\max\{1,\lceil|t|\rceil\}$ steps. The resulting product of restricted original evolutions has radius $R\le C(1+|t|)\mathcal L_{\epsilon,t}^\kappa$. Both bounds in this subsection are uniform in the total number of sites.

\subsection{Error at a given cut radius in the quartic model}
\label{app:accuracy}
\paragraph{One finite moment.}

Throughout this subsection, we set $M=2$ and assume a uniform bound on one initial onsite energy moment of integer order $s\ge4$. All constants below may depend on the fixed moment bound and $s$. We first keep the dependence on the moment explicit. With the shift $a_s$ of Appendix~\ref{app:moments}, the $4s$th field moment root needed in the quartic comparison is at most
\begin{equation}
 Q=C\left[1+|t|+
       \max_i\langle(h_i+a_s)^s\rangle_\rho^{1/(4s)}\right] .
 \label{eq:accuracy-finite-Q}
\end{equation}
This follows by integrating the differential inequality at order $s$ for the original evolutions of total duration at most $2|t|$ and using the fixed-displacement comparison once. The shift has finite size at each fixed order. The condition $s\ge4$ also supplies the domain control for the two Duhamel comparisons. In finite volume, sums of commuting onsite energies have fourth moments bounded on every compact time interval along these evolutions. Interpolation between the Hilbert-space norm and the graph norm of the square of that sum gives the graph continuity used in Appendix~\ref{app:moments}. Equivalently, one may first project the initial density matrix onto bounded onsite energies and pass to the original state with the uniform estimates of that appendix.

We put $r=\lfloor R/3\rfloor$, take $R$ large enough that $r\ge8r_*+4$, and cut at $Z=X[R]$ while cutting off the fields in $S=X[4r]\setminus X[r]$. For $R=3r,3r+1,3r+2$, the outer crossing bonds have both endpoints in $S$. The distance between the facing endpoints of the inner and outer cut bonds is at least $R-r-4r_*\ge r$. Thus, the geometry and the factors in the inequality~\eqref{eq:loc-buffer} work at the given radius with uniform constants. In this calculation, we write $V=|X[5r]|$. Before tying $L$ to $Q$, the inequalities~\eqref{eq:ex-bond} and \eqref{eq:loc-buffer} give
\begin{align}
 \big\|\tau_H^t(W_X)-\tau_{H_{X[R]}}^t(W_X)
 \big\|_{\rho,2}
 \le Cg |t| VQ^2(Q/L)^{2s-2}
       +C g^2 t^2 L^4V^2 e^{Cg|t|L^2-cr}.
 \label{eq:accuracy-joint}
\end{align}
The first prefactor contains one sum over modified bonds. The second contains a sum over each of the two cuts, hence two volume factors. A larger $L$ reduces the error of the field cutoff on the state but increases the propagation rate across the shell. At fixed $R$ and $t$, we spend a fixed fraction of the negative spatial exponent on the time evolution. We choose $L^2=c_0 R/(1+|t|)$, with $c_0>0$ small enough that $Cg|t|L^2-cr\le-c_1R$. We take $R\ge C_1(1+|t|)Q^2$ to ensure $L\ge Q\ge1$. It follows that
\begin{align}
 \big\|\tau_H^t(W_X)-\tau_{H_{X[R]}}^t(W_X)
 \big\|_{\rho,2}
 \le C(1+|t|)VQ^2
 \left[\frac{C(1+|t|)Q^2}{R}\right]^{s-1}
  + C R^2V^2e^{-c_1R}.
 \label{eq:accuracy-one-moment}
\end{align}
All volume factors are local. In particular, $V\le C(1+r_0+R)^D$. Once $X[R]$ includes the entire lattice, the approximation by its restriction is exact.

At fixed time and for fixed $X$, the first term in Eq.~\eqref{eq:accuracy-one-moment} decays as $R^{D-s+1}$. The loss of $D$ powers of distance comes from counting all modified bonds using the volume of the shell. A decaying estimate from this procedure requires $s>D+1$. For instance, in $D=1$, a fixed eighth energy moment gives an error of order $R^{-6}$ at fixed time by this calculation. The second term is exponentially small in the distance for every fixed $D$. Therefore, the dimension-dependent threshold comes from the present volume estimate and does not contradict the dimension-independent leading time power obtained under the assumption at all orders.

As an example, consider $|t|\ge1$ and fix $s>D+1$, $s\ge4$, and the size of the initial support. Equation~\eqref{eq:accuracy-finite-Q} gives $Q\le C_s(1+|t|)$. Therefore, for $R$ larger than the support radius, the leading term on the right in Eq.~\eqref{eq:accuracy-one-moment} is bounded by
\begin{equation}
 C_s(1+|t|)^{3s}R^{-(s-D-1)}.
\end{equation}
Consequently, one sufficient choice for error $\epsilon$ grows as
\begin{equation}
 R=O_s\!\left((1+|t|)^{\frac{3s}{s-D-1}}
              \epsilon^{-\frac{1}{s-D-1}}\right).
 \label{eq:accuracy-finite-radius}
\end{equation}
Indeed, the time exponent exceeds three, so a sufficiently large constant also enforces $R\ge C_1(1+|t|)Q^2$. We can bound the exponential term in Eq.~\eqref{eq:accuracy-one-moment} by the same negative power of $R$ by increasing the constant once more. Note that the constants in Eq.~\eqref{eq:accuracy-finite-radius} can vary with $s$, so taking a formal limit of its exponents at $s\to\infty$ would not justify a precision estimate.

\paragraph{Choosing the moment order.}

Under the full hypothesis~\eqref{eq:initial-moment}, Eq.~\eqref{eq:accuracy-finite-Q} holds with $Q=C(1+|t|+s^{\kappa/4})$ and a common $C$ for all $s$. Therefore, we can choose an integer moment order after specifying $R,t$. In the range $R\ge C_0(1+|t|)^3$, we take
\begin{equation}
 s=\left\lfloor c_2
       \left(\frac{R}{1+|t|}\right)^{2/\kappa}\right\rfloor .
 \label{eq:accuracy-opt-s}
\end{equation}
We choose $c_2$ small and then $C_0$ sufficiently large that $s\ge4$. With $L^2=c_0 R/(1+|t|)$ as above, the two terms in $Q$ are each at most $L/4$. For the time-dependent term, this follows from the lower bound on $R$, while for the moment-dependent term, it follows from $s^{\kappa/4}\le c_2^{\kappa/4}\sqrt{R/(1+|t|)}$. Hence, $Q/L\le1/2$ and $(1+|t|)Q^2\le C R$. Substituting in the inequality~\eqref{eq:accuracy-joint} proves a stretched-exponential bound for the exact specified restriction. Its prefactor is at most $C(1+R)^2(1+r_0+R)^{2D}$ and its exponential is $\exp[-c(R/(1+|t|))^{2/\kappa}]$ after changing $c$. The powers in the prefactor come from finite geometric sums. The choice of the moment order in Eq.~\eqref{eq:accuracy-opt-s} turns the algebraic tail of a single-moment estimate into a stretched exponential.

\subsection{The quadratic case}
\label{app:harmonic}
We consider a quadratic onsite potential $V_i(q)=v_{i,2}q^2+v_{i,1}q+v_{i,0}$ with real bounded coefficients and the same finite-range bonds. We assume that the quadratic lattice is stable, so that the usual harmonic Hamiltonian is bounded below. We record its locality bound separately because the missing energy power $\delta$ in the inequality~\eqref{eq:global-nonlinear} vanishes at $M=1$. The standard harmonic argument~\cite{NRSS} has a direct finite-volume form here.

The affine Heisenberg equations read
\begin{equation}
 \dot\phi_i=2\mu_i\pi_i,\quad
 \dot\pi_i=-2v_{i,2}\phi_i-\sum_jJ_{ij}\phi_j-v_{i,1}.
\end{equation}
For a finitely supported vector of real coefficients $f=(u_i,v_i)_i$, let $W(f)$ denote Eq.~\eqref{eq:Weyl}. The solution has the form $\tau_H^t(W(f))=e^{\ii\gamma(t)}W(f_t)$ with real scalar phase $\gamma(t)$. Indeed, the quadratic part maps the canonical variables by a linear symplectic flow, and the constant force adds a scalar to the exponent of the displacement operator. If $A$ is the linear matrix in the displayed equations, then $f_t=e^{tA^{\mathsf T}}f$. For fixed $\eta>0$ and $f$ supported in $X$, the weighted sum $\sum_i e^{\eta d(i,X)} (|u_i|+|v_i|)$ increases by a factor at most $C_\eta$ on applying $A^{\mathsf T}$. This follows by summing each block column of the absolute matrix with the weight ratio, at most $e^{\eta r_*}$ on a nonzero entry. Summing the exponential series gives
\begin{equation}
 \sum_{i\notin X[R]} (|u_i(t)|+|v_i(t)|)
  \le e^{C_\eta |t|-\eta R}\sum_{i\in X}(|u_i|+|v_i|).
 \label{eq:harmonic-tail}
\end{equation}
We keep $f_t$ only on $X[R]$ and retain the scalar phase. The discarded and retained displacement factors commute because their sites are disjoint. For the discarded linear combination $B$ of canonical variables, $|e^{\ii x}-1|\le |x|$ in its spectral measure gives $\|(e^{\ii B}-1)\rho^{1/2}\|_2\le\|B\rho^{1/2}\|_2$. The latter is bounded by the left side of the inequality~\eqref{eq:harmonic-tail} times the supremum of the local root-mean-square fields and momenta in $\rho$. Therefore, uniformly bounded local second moments give a local approximation with radius $O(|t|+\log(C|X|/\epsilon))$ for bounded displacement amplitudes. This harmonic estimate requires neither a number cutoff nor a hierarchy of high energy moments.

\section{Spatial decomposition and digital simulation}
\label{app:simulation}

In this appendix, $\Lambda$ is a finite rectangular box in $\mathbb Z^D$, and $N=|\Lambda|$. We prove the simulation estimates for the onsite polynomials of fixed even degree $2M$ in Appendix~\ref{app:moments}, which may contain odd terms of lower degree, under the condition~\eqref{eq:initial-moment} with $\kappa\ge2M$. The onsite and bond bounds, $D$, $M$, and the moment constants are fixed throughout, and we take $T\ge0$ and $0<\epsilon<1/2$. The case $T=0$ requires only the initial encoding. For each cutoff below, a single Hamiltonian is used throughout the interval $[0,T]$.

\subsection{One cut of an evolution with bounded intersite terms}

Let $K$ be a Hamiltonian with self-adjoint onsite terms and finite-range bounded product bonds $\Phi_e$, let $K_Z$ denote its restriction to a region $Z$, and put $U_Z(u)=e^{-\ii u K_Z}$ and $J_*=\sup_i\sum_{e\ni i}\|\Phi_e\|$. We partition a rectangular region into disjoint consecutive slabs $A,B,C$ with no bond from $A$ to $C$, and we write $AB=A\cup B$, and similarly for other unions. We denote the sums of bonds crossing the two cuts by $V_{AB}$ and $V_{BC}$, write $\Sigma_{AB}=\sum_{e:A\leftrightarrow B}\|\Phi_e\|$, and define $\Sigma_{BC}$ in the same way. Let $d$ be the separation between the supports in $B$ of the two families of bonds. If either family is empty, the decomposition identity is exact.

To derive the identity with its error, we set $K_0=K_A+K_B+K_C$ and factor $U_{AB}(u)U_C(u)$ out on the left of both the exact evolution and the three-factor approximation. The remaining unitaries are
\begin{align}
 [U_{AB}(u)U_C(u)]^\dagger U_{ABC}(u),
 \quad [U_B(u)U_C(u)]^\dagger U_{BC}(u).
\end{align}
The first is generated in the interaction picture by $\tau_{K_0+V_{AB}}^v(V_{BC})$, and the second by $\tau_{K_0}^v(V_{BC})$. Hence, for $u\ge0$, the norm difference is at most the integral of the difference of these generators from $0$ to $u$. For fixed $v$, we differentiate
$\tau_{K_0+V_{AB}}^{v-w}(\tau_{K_0}^w(V_{BC}))$ in $w$, as in the Duhamel formula for a bounded perturbation. Unitary invariance removes the outer evolution and gives
\begin{align}
 \|U_{ABC}(u)-U_{AB}(u)U_B(u)^\dagger U_{BC}(u)\|
 &\le\int_0^u dv\int_0^v dw\,
        \|[V_{AB},\tau_{K_0}^w(V_{BC})]\| .
 \label{eq:sim-glue-integral}
\end{align}
With unbounded onsite terms, these are strong integral identities, whose operator norms can be estimated after integration. The interaction picture involves bounded, strongly continuous intersite terms.

We expand the commutator into pairs of bonds. A crossing bond $a$ has one factor in $A$ and the other in $B$, and under $K_0$ the factors of a crossing bond $b$ on the other boundary evolve separately under $K_B$ and $K_C$. After the norms of the $A$ and $C$ factors are taken out, the two remaining single-site operators in $B$ have initial separation at least $d$. Because the interaction picture of the onsite Hamiltonians preserves each support and bond norm, the commutator estimate for bounded bonds of Appendix~\ref{app:locality} applies to $K_B$ with velocity at most $CJ_*$. Consequently, the integrand is at most $C\Sigma_{AB}\Sigma_{BC}\exp(CJ_*w-cd)$. Integrating over the triangle in the inequality~\eqref{eq:sim-glue-integral} yields the HHKL estimate~\cite{HHKL}
\begin{equation}
 \|U_{ABC}(u)-U_{AB}(u)U_B(u)^\dagger U_{BC}(u)\|
 \le C |u|^2\Sigma_{AB}\Sigma_{BC}
                       \exp(CJ_*|u|-cd).
 \label{eq:sim-glue}
\end{equation}
The same estimate holds in both time directions, as one sees by running the integral for the opposite sign of $K$. One may implement an inverse block evolution by taking the adjoint of the product used for the forward block, including the reversed order of its factors.

\subsection{Counting cuts and block calls on a rectangle}

For a time slice, we choose $m=\max\{1,\lceil T(1+J_*)\rceil\}$ and $u=T/m$, so that $J_*u\le1$. Let $\ell\ge4r_*$ be the width of an overlap. Starting with the first coordinate, we split a rectangle of length greater than $2\ell$ in that direction into two strips $A,B$ of width $\ell$ followed by the remaining strip $C$, and the inequality~\eqref{eq:sim-glue} replaces its evolution by three factors. The $AB$ and $B$ factors have width at most $2\ell$. We continue along the same coordinate with $BC$, whose width has decreased by $\ell$. For an initial side of length $w$, at most $1+2\lceil w/\ell\rceil$ factors result, and a side of length at most $2\ell$ needs only one factor. We repeat this procedure on every current factor in the next coordinate until each block has all side lengths at most $2\ell$. The number of final blocks is bounded by a constant times $\prod_{j=1}^D w_j=N$ because every initial side length $w_j$ is a positive integer and $D$ is fixed. Each cut replaces one factor by three, so the number of cuts is at most the number of final blocks. The final block diameter is $O_D(\ell)$, and a block contains at most $O_D(\ell^D)$ sites.

The distance of the $B$ endpoints of the two boundaries is at least $\ell-2r_*\ge\ell/2$. Also, $\Sigma_{AB},\Sigma_{BC}\le NJ_*$. Therefore, each cut costs at most $CN^2e^{-c\ell}$ in operator norm, with a changed $c$. For any two lists of unitaries $(V_j)$ and $(W_j)$, the telescoping identity
\begin{equation}
 V_1\cdots V_k-W_1\cdots W_k
 =\sum_{j=1}^k V_1\cdots V_{j-1}(V_j-W_j)W_{j+1}\cdots W_k
\end{equation}
bounds the norm error by $\sum_j\|V_j-W_j\|$. Applying the same identity as each cut replaces a unitary by a unitary product bounds the accumulated errors from the decomposition tree. Summing over at most $C_DN$ cuts per slice and over $m$ slices gives $C_DmN^3e^{-c\ell}$. Choosing
\begin{equation}
 \ell=\left\lceil c^{-1}\log\frac{8C_DmN^3}{\epsilon}\right\rceil
                  +\lceil4r_*\rceil,
 \label{eq:sim-overlap-width}
\end{equation}
we make the global operator-norm error at most $\epsilon/8$. The entire circuit uses at most $C_DNm$ block calls. This conservative count includes thin boxes whose shorter directions require no cuts.

\subsection{Field cutoff over the whole time interval}

For the Hamiltonian $K_L$ in Eq.~\eqref{eq:main-KL}, $J_*\le gL^2$. We take
\begin{equation}
 s=\left\lceil C\log\frac{CN(T+2)}{\epsilon}\right\rceil,
 \quad L=C'\left[s^{\kappa/(2M)}+(1+T)^{1/(M-1)}\right].
 \label{eq:sim-field}
\end{equation}
The constant $C'$ is chosen so that the right-hand side of the inequality~\eqref{eq:field-global} is a sufficiently small fixed fraction of $L$ on $0\le v\le T$. Then, by applying the inequality~\eqref{eq:loc-bond} to $\rho(v)=e^{-\ii Hv}\rho e^{\ii Hv}$, we obtain a state-weighted error at most $C|J_{ij}|L^2e^{-cs}$ for each bond. Using Eq.~\eqref{eq:mom-duhamel} and summing the bond strengths gives
\begin{equation}
 \|(e^{-\ii HT}-e^{-\ii K_LT})\rho^{1/2}\|_2
 \le\int_0^T\|(H-K_L)e^{-\ii Hv}\rho^{1/2}\|_2\,dv
 \le CNgT L^2e^{-cs}\le\epsilon/8 .
 \label{eq:sim-capping}
\end{equation}
Indeed, $L^2$ grows polynomially in $s$ and $1+T$. The logarithm of the prefactor divided by $\epsilon$ is bounded by a constant times $1+\log[N(T+2)/\epsilon]+\log s$. Increasing $C$ ensures the final inequality. We may divide time into $m=\max\{1,\lceil T(1+gL^2)\rceil\}$ slices. Equation~\eqref{eq:sim-overlap-width} now gives $\ell=O(\log[CN(T+2)(1+L)^2/\epsilon])$. If $V$ denotes the resulting block product, $\|e^{-\ii K_LT}-V\|\le\epsilon/8$. From $\|\rho^{1/2}\|_2=1$, by adding this to the inequality~\eqref{eq:sim-capping}, we bound the state-weighted error of $V$ by $\epsilon/4$. This construction uses $O_D(N[1+T(1+gL^2)])$ block calls with full onsite oscillator spaces.

\subsection{Leakage through the Fock cutoff}

For the digital implementation, we use the original polynomial Hamiltonian. Let $\Pi_i=\Pi_{\{n_i\le n_c\}}$, $\Pi=\prod_i\Pi_i$, and $H_F=\Pi H\Pi\big|_{\Pi\mathcal H_\Lambda}$. By the inequality~\eqref{eq:mom-number-growth},
\begin{equation}
 \max_{0\le v\le T}\max_i\langle(n_i+1)^s\rangle_{\rho(v)}^{1/s}
 \le C\big[s^\kappa+(1+T)^{2M/(M-1)}\big].
 \label{eq:sim-number}
\end{equation}
With $s$ from Eq.~\eqref{eq:sim-field}, we choose
\begin{equation}
 n_c=\left\lceil C'\big[s^\kappa+(1+T)^{2M/(M-1)}\big]\right\rceil,
 \quad n_c\ge4M .
 \label{eq:sim-nc}
\end{equation}
If $n_i>n_c-2M$, then $n_i+1\ge n_c/2$. Markov's inequality with the inequality~\eqref{eq:sim-number} bounds its probability by $(2C/C')^s$, which is at most $e^{-cs}$ for $C'$ large enough, uniformly in $v$ and $i$. Let $\Psi(v)=(e^{-\ii Hv}\otimes I)\Psi(0)$ for any normalized purification of $\rho$, with all lattice operators acting as the identity on the reference. Here, the $\Pi_i$ commute, and hence $1-\Pi\le\sum_i(1-\Pi_i)$. It follows that
\begin{equation}
 \|(1-\Pi)\Psi(v)\|\le \sqrt N e^{-cs/2}.
 \label{eq:sim-outside}
\end{equation}

To bound $\Pi H(1-\Pi)$, we consider a local summand $h$ with support $Z$. An input Fock configuration giving a nonzero matrix element must have every site outside $Z$ below or at the cutoff. At least one site in $Z$ has occupation greater than $n_c$, and all sites in $Z$ have occupation at most $n_c+2M$ because a local term shifts each index by at most $2M$. Consequently, $\Pi h(1-\Pi)$ equals its product on the right with the diagonal projection onto these configurations. By the same union bound, the norm of this projection applied to $\Psi(v)$ is bounded by $\sqrt{|Z|}e^{-cs/2}$. For $|Z|=1$, a product of at most $2M$ ladder operators evaluated on the boundary band has absolute matrix element at most $C_M(n_c+4M+1)^M$. A fixed product has at most one output per input, and at most one input per output. Summing the fixed number of such products bounds both the absolute row sums and the absolute column sums by $C(1+n_c)^M$. For a bond, the same argument gives $C|J_{ij}|(1+n_c)$, using one ladder factor on each site. The matrix norm is bounded by the square root of the product of the maximal row and column sums. Summing the resulting bounds gives
\begin{equation}
 \|\Pi H(1-\Pi)\Psi(v)\|
 \le CN(1+n_c)^M e^{-cs/2}.
 \label{eq:sim-boundary-source}
\end{equation}

We project the Schr\"odinger equation onto $\Pi\mathcal H_\Lambda$, where the projected vector evolves with $H_F$ and the source $\Pi H(1-\Pi)\Psi(v)$. Thus,
\begin{align}
 \Pi\Psi(T)-e^{-\ii H_FT}\Pi\Psi(0)
 &=-\ii\int_0^T e^{-\ii H_F(T-v)}\Pi H(1-\Pi)\Psi(v)\,dv,\nonumber\\
 \|\Psi(T)-e^{-\ii H_FT}\Pi\Psi(0)\|
 &\le C N[1+T(1+n_c)^M]e^{-cs/2}.
 \label{eq:sim-fock-error}
\end{align}
The inequality~\eqref{eq:sim-outside} supplies the component outside the range of $\Pi$ in the second line. The projected equation can also be derived by taking matrix elements with the finitely many retained Fock basis vectors, each of which lies in the domain of the polynomial Hamiltonian. This justifies the formula for arbitrary purifications satisfying the moment assumption.

Let $p_0=\|\Pi\Psi(0)\|^2$. The vector supplied in the finite encoding is $\Pi\Psi(0)/\sqrt{p_0}$. Its distance from the unnormalized vector $\Pi\Psi(0)$ is $1-\sqrt{p_0}\le1-p_0\le N e^{-cs}$. We enlarge the constant in $s$ so that this distance and the right-hand side of the inequality~\eqref{eq:sim-fock-error} are each at most $\epsilon/8$, which is possible because $(1+n_c)^M$ is polynomial in $s$ and $1+T$. In particular, $p_0>0$. After tracing out the reference, the supplied lattice state is $\Pi\rho\Pi/\tr(\Pi\rho)$. For a stationary lattice marginal, the inequality~\eqref{eq:sim-number} can be replaced by $Cs^\kappa$ throughout the same argument, which gives $n_c=\lceil C's^\kappa\rceil$.

\subsection{Digital block simulation and finite precision}

On the retained levels, $\|\Pi_i h_i \Pi_i\|\le C(1+n_c)^M$ by the row and column bounds. Each truncated bond is exactly $J_{ij}(\Pi_i\phi_i \Pi_i)(\Pi_j\phi_j \Pi_j)$ on the truncated tensor product. Its norm is at most $C|J_{ij}|(1+n_c)$, so we can use $m=\max\{1,\lceil C T(1+n_c)\rceil\}$ time slices with $u=T/m\le C/(1+n_c)$. From Eq.~\eqref{eq:sim-overlap-width}, we have $\ell=O(\log[CN(T+2)/\epsilon])$, where we use the fact that $n_c$ is polynomial in $1+T$ and $s$. We allocate $\epsilon/8$ to the error of the block product, as above. There are at most $C_DNm$ calls, and each block acts on $b\le C_D\ell^D$ sites.

We now describe the circuit for each block. We store the local occupation in binary using $q=\lceil\log_2(n_c+1)\rceil$ qubits. We can write a local onsite matrix as a sum over the integer shifts $-2M\le k\le2M$, including shifts with identically zero amplitude, of a shift by $k$ times a diagonal matrix. Its entry on $|n\rangle$ is $\langle n+k|h_i|n\rangle$, which we evaluate by expanding $\phi=(b+b^\dagger)/\sqrt{2}$ and $\pi=(b-b^\dagger)/(\ii\sqrt{2})$ and keeping products in their specified order. Intermediate occupations in such a product can exceed $n_c$. We set the matrix element to zero if its input or output index lies outside $[0,n_c]$. In the ladder-operator expansion, we discard each individual product in which a lowering operator annihilates the vacuum. Bonds have the analogous list of paired shifts $(\pm1,\pm1)$. The list length per term depends only on $M$. We can implement the binary shift modulo $2^q$ because the diagonal entry is set to zero for any illegal transition. Equivalently, these matrices extend the truncated system to the binary register with its physical subspace invariant.

We choose a common power-of-two per-shift normalization $\beta=O((1+n_c)^M)$ at least twice the uniform upper bound on the entry magnitude. The matrix entries of this real Hamiltonian in the harmonic basis are real, including the entries of $\pi_i^2$. We reversibly compute the signed ratio $x$ of an entry to $\beta$, rotate a signal qubit so that its zero-to-zero amplitude is $x$, and uncompute the ratio before shifting the data register. On the zero-signal branch, the cyclic shift gives the desired weighted transition. This unitary has a clean-ancilla block equal to the weighted shift divided by $\beta$. There are $O(b)$ such shifts in a block. Selecting over them in a uniform ancilla superposition and unpreparing that superposition gives a block encoding of the sum with normalization $O(b(1+n_c)^M)$. One may pad the selection list to a power of two with terms having zero clean-ancilla amplitude. These operations use a number of elementary gates polynomial in $b$, $q$, the arithmetic precision, and $\log N$, when each site or bond coefficient is computable to $p$ bits at cost $\operatorname{poly}(p,\log N)$. Site locations are encoded by their lattice coordinates, and each site has only a bounded number of candidate neighbors. Reversing or controlling the elementary gates gives the inverse and controlled oracles at the same cost up to a constant factor.

Unitary block simulation by qubitization~\cite{LC} to error $\eta$ requires a number of calls to this encoding and its inverse bounded by
\begin{equation}
 C\big[b(1+n_c)^M |u|+\log(1/\eta)\big]
 \le C'\big[b(1+n_c)^{M-1}+\log(1/\eta)\big].
 \label{eq:sim-block-calls}
\end{equation}
For the coherent composition, we distinguish the accuracy of the clean block from the error of the whole output vector. Let $S$ be the clean block of the signal-processing unitary and let $U$ be the target block evolution. By using the construction of Ref.~\cite{LC}, we obtain $\|S-U\|\le\zeta$ at a query cost with logarithmic dependence on $1/\zeta$. On any unit vector $\psi$, the component orthogonal to the clean workspace has squared norm $1-\|S\psi\|^2\le2\zeta$. Therefore, the orthogonality of the two components bounds the total vector error by $\sqrt{\zeta^2+2\zeta}$. Taking $\zeta=\eta^2/4$ gives error at most $\eta$ for $0<\eta<1$, with the logarithmic cost stated in the bound~\eqref{eq:sim-block-calls}. The same operator estimates hold with an arbitrary reference. In the telescoping sum, the ideal prefixes leave the workspace clean, so the bound on this input subspace suffices even if the arithmetic and signal registers are reused.

We choose $\eta=\epsilon/(16C_DNm)$ for the ideal block algorithm, so that at most $\epsilon/16$ accumulates over its $C_DNm$ uses. The same allowance is available for the finite-precision implementation. By summing the bound~\eqref{eq:sim-block-calls} over all blocks, we bound the total number of encoding calls and signal-processing rotations by
\begin{equation}
 Q_{\rm circ}= C_DNm\big[b(1+n_c)^{M-1}
             +\log(16C_DNm/\epsilon)\big],
\end{equation}
where $b=C_D\ell^D$ is sufficient here.

The block-encoding normalization is $\beta$ times the length of the padded selection list. We denote it by $\alpha$, so that $\|H_{F,\mathrm{block}}\|\le\alpha=O(b(1+n_c)^M)$. If the encoded slice duration $\widetilde u$ satisfies $\alpha|u-\widetilde u|\le\epsilon/(64C_DNm)$, the Duhamel estimate for a bounded generator bounds the resulting error by $\epsilon/64$ across all block calls. By using the largest normalization, we can take the same rounded duration for every block. The signal-processing rotations are generated at the corresponding signed normalized time $\alpha\widetilde u$. Their classical computation can use, for example, the polynomial factorization for Hamiltonian simulation in Ref.~\cite{HaahQSP}, which is a preprocessing step polynomial in the degree of the signal polynomial and in the requested number of precision bits. Blocks assigned a common normalized time and precision use the same rotation list. The quantum gate estimate below counts the implementation of these rotations and of the coefficient oracles.

Each complete block-encoding call and its inverse, as well as each signal-processing rotation, is implemented with a total operator-norm error at most $\epsilon/(32Q_{\rm circ})$. Within each call, this allowance is divided between arithmetic rounding and elementary-gate synthesis, with the polynomial number of elementary gates contributing only logarithmically to the required precision. Telescoping then bounds the accumulated error by $\epsilon/32$, which together with the time approximation stays within the $\epsilon/16$ allowance. Because the ratio in the ancilla rotation stays away from unit modulus, fixed absolute precision in that ratio gives the same order of precision in its angle. A fixed-length product of ladder operators uses finitely many square roots and multiplications of numbers of size polynomial in $1+n_c$, and guard bits of order $O_M(\log(2+n_c))$ suffice for intermediate magnitudes. For the reversible arithmetic and elementary-gate synthesis, $O(\log(Q_{\rm circ}/\epsilon)+\log(2+n_c)+\log(2+b))$ bits with a sufficiently large constant meet this target, at a cost polynomial in these bit lengths and in $b$ and $\log N$. The time precision specified above also falls in this range because the logarithm of the largest normalization is bounded by $C[\log(2+b)+M\log(2+n_c)]$. For fixed $D,M,\kappa$, all of these logarithms are $O(\log[CN(T+2)/\epsilon])$. By substituting the bounds on $b$ and $m$ into the bound~\eqref{eq:sim-block-calls}, we obtain
\begin{equation}
 G_{\rm gates}\le
 C N(1+T)(1+n_c)^M
       \operatorname{polylog}\!\left(\frac{N(T+2)}{\epsilon}\right).
 \label{eq:sim-gates}
\end{equation}

The four vector-error allowances, $\epsilon/8$ for the inequality~\eqref{eq:sim-fock-error}, $\epsilon/8$ for the initial normalization, $\epsilon/8$ for the ideal spatial cuts, and $\epsilon/8$ in total for block simulation and finite precision, sum to $\epsilon/2$. The trace-norm distance between the projectors of two unit vectors at distance $d$ is at most $2d$. Tracing out simulation ancillas is contractive, which proves the target trace-norm error $\epsilon$, also when the reference is retained. Note that the circuit cost does not include the preparation of the normalized projected input, which is assumed to be given. Substituting $M=2$ in Eqs.~\eqref{eq:sim-nc} and \eqref{eq:sim-gates} gives Eqs.~\eqref{eq:main-fock} and \eqref{eq:main-gates}. For a stationary marginal, one uses the smaller cutoff derived after the inequality~\eqref{eq:sim-fock-error}.

\subsection{Compiling the readout of a displacement operator}
\label{app:readout}
For the local measurement in Sec.~\ref{sec:chain-measurement}, we set $d=n_c+1$ at each site. The target single-site operator is the projected displacement operator $F_i$, a $d\times d$ matrix. For classical preprocessing, suppose the displacement amplitudes are specified to selectable precision. Then, Eq.~\eqref{eq:chain-readout-matrix} gives the target entries. A singular-value decomposition of their approximations produces the rotation data, with singular values truncated to $[0,1]$. We can verify the required precision directly on the resulting clean block because an entrywise error $\delta$ bounds its operator-norm error by $d\delta$. One may compute the target entries and the compiled clean block to increasing precision until their certified difference is below $\epsilon/(16d|X|)$ per entry, reserving the other half of the per-site allowance for gate synthesis. For bounded displacement amplitudes, the individual terms of the factorial sum have magnitudes at most $\exp[C d\log(2d)]$. Extra working bits of order $d\log(2d)$ suffice to bound cancellation when evaluating the finite sum. This classical work is performed before the measurements, and its cost is separate from the gates applied to the quantum registers.

\section{Local moments of ground states and low-energy stationary states}
\label{app:ground}

In this appendix, we verify the moment condition without a spectral-gap assumption. For the Hamiltonian in Appendix~\ref{app:moments}, let $E_0=\inf\operatorname{spec}H$, fix $E_*\ge0$ independently of the volume, and let $\psi$ be a normalized eigenstate satisfying $H\psi=E\psi$ with $0\le E-E_0\le E_*$.
The onsite potentials have real bounded coefficients and fixed even degree $2M\ge4$ as in Eq.~\eqref{eq:apps-general-potential}, and the intersite couplings are real and bilinear. Lower powers of either parity are allowed. We show that for every positive integer $s$,
\begin{equation}
 \sup_i\langle h_i^s\rangle_\psi\le (Cs^{2M})^s .
 \label{eq:ground-energy}
\end{equation}
Here, $C$ may depend on $E_*$, $M$, the row-sum bound $g$, and the uniform coefficient bounds, but not on the volume, the site, the moment order, the choice of eigenstate in this energy window, or a spectral gap.
The same bound holds for stationary density matrices supported in $[E_0,E_0+E_*]$, as shown below.
In particular, $E_*=0$ includes ground states, and the inequality~\eqref{eq:ground-energy} gives $\kappa=4$ for the quartic model. Ground-state occupation and field tails
also enter the area-law analysis of Ref.~\cite{Area}.
We give the derivation needed for the specific potentials and couplings considered here.

\subsection{Regularity and the eigenstate identity}

We denote by $\langle\cdot\rangle$ the expectation in $\psi$.
We first justify the use of polynomial observables in this finite-volume eigenstate. In finite volume, Young's inequality absorbs each lower-order term and each bilinear term into a small fraction of the positive onsite leading powers plus a constant. From $\sum_i |x_i|^{2M}\ge |\Lambda|^{1-M}|x|^{2M}$, the total potential obeys $\mathcal V(x)\ge c_\Lambda(1+|x|^2)^M-C_\Lambda$.
Let $f_R=\min(R,b(1+|x|^2)^{(M+1)/2})$, choosing $b>0$ sufficiently small in this volume.
By testing the weak eigenvalue equation with $e^{2f_R}\psi$ and taking its real part, we obtain
\begin{equation}
 \sum_i\mu_i\|\partial_i(e^{f_R}\psi)\|^2+
 \int\left(\mathcal V-E-\sum_i\mu_i|\partial_if_R|^2\right)
                |e^{f_R}\psi|^2\,dx=0.
 \label{eq:gnd-agmon}
\end{equation}
The identity follows by expanding the square of the differentiated weight. A spatial cutoff can be inserted in the test function and removed at fixed $R$.
The quantity in parentheses exceeds one outside a fixed ball, where we use
$\sum_i\mu_i|\partial_if_R|^2
 \le C_\Lambda b^2(1+|x|^2)^M$.
On the ball, both the negative part and $e^{f_R}$ are bounded independently of $R$. Therefore, Eq.~\eqref{eq:gnd-agmon} and monotone convergence control
$e^{b(1+|x|^2)^{(M+1)/2}}\psi$ in $L^2$.
The derivative term bounds $\|\partial_i(e^{f_R}\psi)\|$ uniformly.
In $e^{f_R/2}\partial_i\psi
 =e^{-f_R/2}\partial_i(e^{f_R}\psi)
  -e^{f_R/2}(\partial_if_R)\psi$, the second term has uniformly bounded norm.
On the set where $\partial_i f_R\ne0$, $|\partial_i f_R|e^{-f_R/2}$ is bounded independently of $R$, and $\|e^{f_R}\psi\|$ is bounded.
Then, Fatou's lemma shows that all polynomially weighted first derivatives lie in $L^2$.

For the higher derivatives, we put $L=-\sum_i\mu_i\partial_i^2$.
Fourier transformation gives $\|D^2u\|_2\le C\|Lu\|_2$ for the constant-coefficient elliptic operator $L$, with $D^2u$ denoting all second derivatives.
For a polynomial weight $w$, $L(w\psi)=w(E-\mathcal V)\psi+[L,w]\psi$ has finite $L^2$ norm by the preceding bounds, and hence $wD^2\psi\in L^2$.
For the induction at derivative order $k+2$, we apply the same estimate to $w\partial^\alpha\psi$, $|\alpha|=k$.
Its image under $L$ is $w\partial^\alpha[(E-\mathcal V)\psi]
 +[L,w]\partial^\alpha\psi$, involving polynomially weighted derivatives only up to
order $k+1$. Cutoffs and local elliptic regularity justify each application. Thus, every polynomially weighted derivative is square integrable, which gives
$\psi\in\mathcal S$ by Sobolev embedding.
This regularity argument applies at any fixed eigenvalue, including that of the single-site operator used in Appendix~\ref{app:moments}.
Volume-uniform moment bounds will follow from the local quadratic-form estimate below.

For a self-adjoint polynomial observable $B$, the preceding regularity justifies expanding the double commutator.
From the eigenvalue equation, we obtain
\begin{equation}
 \langle B(H-E)B\rangle
 =\tfrac12\langle[B,[H,B]]\rangle .
 \label{eq:ground-gap}
\end{equation}

\subsection{Local energy and coordinate moments}

We first prove a local quadratic-form bound relative to the ground energy. The onsite shifts give $h_i\succeq a(\pi_i^2+|\phi_i|^{2M})$ and $h_i\succeq1$ with a uniform $a>0$.
Let $\Omega$ be a normalized ground state, and let $\gamma_i$ be a fixed normalized centered Gaussian at site $i$. By replacing that site while retaining the reduced state
on all other sites, we obtain the trial state
\begin{equation}
 \sigma_i=
 |\gamma_i\rangle\langle\gamma_i|
 \otimes\operatorname{tr}_i|\Omega\rangle\langle\Omega|.
\end{equation}
The variational principle and $\langle\phi_i\rangle_{\gamma_i}=0$ imply
\begin{equation}
 \langle h_i\rangle_\Omega
 +\sum_jJ_{ij}\langle\phi_i\phi_j\rangle_\Omega
 \le \langle h_i\rangle_{\gamma_i}\le C.
\end{equation}
By the Cauchy--Schwarz inequality, scalar moment monotonicity, and the
onsite lower bound,
\begin{equation}
 |\langle\phi_i\phi_j\rangle_\Omega|
 \le C\langle h_i\rangle_\Omega^{1/(2M)}
       \langle h_j\rangle_\Omega^{1/(2M)}.
\end{equation}
By taking a site with maximal onsite expectation and using the row-sum bound, we obtain
\begin{equation}
 \max_i\langle h_i\rangle_\Omega
 \le C+C\bigl(\max_i\langle h_i\rangle_\Omega\bigr)^{1/M}.
 \label{eq:gnd-qrec}
\end{equation}
Because $M>1$, these first moments are uniformly bounded.
The same argument applies after deleting a site and making uniformly bounded changes to the remaining quadratic coefficients.

We define
\begin{equation}
 D_i=\frac12\sum_j|J_{ij}|\phi_j^2,\quad
 K_i=H_{\Lambda\setminus\{i\}}-D_i,\quad
 E_i^-=\inf\operatorname{spec}K_i,
\end{equation}
where $K_i$ is regarded as an operator on $\mathcal H_{\Lambda\setminus\{i\}}$.
The inequality $2|\phi_i\phi_j|\le\phi_i^2+\phi_j^2$ and the positive
leading onsite coefficient give, as quadratic forms,
\begin{equation}
 H\succeq
 c(\pi_i^2+|\phi_i|^{2M})+K_i-C.
\end{equation}
Let $\Phi_i$ be a normalized ground state of $K_i$.
Its onsite potentials differ from the original ones only by uniformly bounded quadratic terms. By applying the first-moment argument above, with uniformly bounded
auxiliary scalar shifts to make these onsite energies positive if necessary, we obtain
$\langle\phi_j^2\rangle_{\Phi_i}\le C$.
These auxiliary shifts do not change $\Phi_i$ and are not included in the definition of $E_i^-$.
Therefore, the product trial state $\gamma_i\otimes\Phi_i$ gives
\begin{equation}
 E_0\le E_i^-+\langle h_i\rangle_{\gamma_i}
                 +\langle D_i\rangle_{\Phi_i}
 \le E_i^-+C.
\end{equation}
Consequently,
\begin{equation}
 H-E_0
 \succeq c(\pi_i^2+|\phi_i|^{2M})-C,
 \label{eq:gnd-force}
\end{equation}
with constants independent of the site, the volume, and a spectral gap.

We now return to the eigenstate $\psi$, write $q=\phi_i$ and $p=\pi_i$, and define $Q_r=\langle q^{2r}\rangle$ with $Q_0=1$. For $B=q^r$, the double commutator in
Eq.~\eqref{eq:ground-gap} is $2\mu_i r^2q^{2r-2}$.
By applying the inequality~\eqref{eq:gnd-force} to $q^r\psi$, discarding the nonnegative kinetic contribution, and using $E-E_0\le E_*$, we obtain
\begin{equation}
 cQ_{r+M}\le(C+E_*)Q_r+\mu_i r^2Q_{r-1},
 \quad r\ge1.
 \label{eq:gnd-mean}
\end{equation}
For $S=Q_{r+M}^{1/[2(r+M)]}>0$, scalar moment monotonicity gives
$Q_r\le S^{2r}$ and $Q_{r-1}\le S^{2r-2}$. Hence,
\begin{equation}
 cS^{2M+2}\le(C+E_*)S^2+\mu_i r^2,
\end{equation}
which implies $S\le Cr^{1/(M+1)}$ by Young's inequality.
The case $S=0$ is immediate.
For $1\le k\le M$, by taking the expectation of the inequality~\eqref{eq:gnd-force} in $\psi$, we obtain $c(\langle p^2\rangle+Q_M)\le C+E_*$, and scalar moment monotonicity bounds $Q_k^{1/(2k)}$.
Thus, all coordinate moments are controlled, and we retain the weaker form sufficient for the argument below:
\begin{equation}
 \langle q^{2r}\rangle^{1/(2r)}
 \le C_qr,\quad r\ge1,\quad C_q\ge1 .
 \label{eq:ground-field}
\end{equation}

\subsection{Mixed moments at a fixed order of momentum}

Applying Eq.~\eqref{eq:ground-gap} with $B=p^r$ generates products of $q$ and $p$. A direct Cauchy--Schwarz estimate on these products would require momentum moments of order larger than $2r$. We now bound every product used in that double commutator by the momentum moment at the same order and the known coordinate moments. We fix integers $m,K\ge1$
and put
\begin{equation}
 P_m=\langle p^{2m}\rangle,\quad A=4C_q Km,\quad
 B=\max\{P_m^{1/(2m)},A\}.
\end{equation}
In this subsection, $A$ and $B$ are positive numbers.
For integers $1\le d\le2m$ and $0\le a\le Kd$, we claim
\begin{equation}
 |\langle p^{2m-d}q^a\rangle|\le3A^aB^{2m-d}.
 \label{eq:ground-mixed}
\end{equation}
Here, $d$ counts the number of powers of $p$ missing from the order $2m$. For $d\ge m$, we have $2(2m-d)\le2m$, and the Cauchy--Schwarz inequality followed by scalar
moment monotonicity and the inequality~\eqref{eq:ground-field} gives
\begin{equation}
 |\langle p^{2m-d}q^a\rangle|
 \le\langle p^{2(2m-d)}\rangle^{1/2}
      \langle q^{2a}\rangle^{1/2}
 \le B^{2m-d}(C_q a)^a
 \le B^{2m-d}A^a,
\end{equation}
where we use $a\le2Km$. A zeroth power has value one.

For $1\le d<m$, we assume the inequality~\eqref{eq:ground-mixed} at all larger $d$, split $p^{2m-d}=p^mp^{m-d}$ in the inner product, and set $j=2m-2d$. Then, the Cauchy--Schwarz inequality gives
\begin{equation}
 |\langle p^{2m-d}q^a\rangle|
 \le P_m^{1/2}\langle q^a p^j q^a\rangle^{1/2}.
 \label{eq:gnd-csordered}
\end{equation}
Here, the second expectation is nonnegative because $j$ is even. To bring it into the order of the inequality~\eqref{eq:ground-mixed}, we repeatedly use $f(q)p=p f(q)+\ii f'(q)$.
From the binomial recurrence, we obtain
\begin{equation}
 q^a p^j q^a
 =\sum_{k=0}^{\min(a,j)}
   \ii^k\binom{j}{k}\frac{a!}{(a-k)!}\,
   p^{j-k}q^{2a-k}.
 \label{eq:gnd-normalorder}
\end{equation}
In the $k$th term, the number of missing powers of $p$ is $2d+k>d$, it is at most $2m$, and the new coordinate degree satisfies $0\le2a-k\le K(2d+k)$.
Taking the absolute value of each expectation and using the induction hypothesis, we obtain
\begin{align}
 \langle q^a p^j q^a\rangle
 &\le3 A^{2a}B^j
   \sum_{k=0}^{\min(a,j)}
   \binom{j}{k}\frac{a!}{(a-k)!}(AB)^{-k}
   \nonumber\\
 &\le3A^{2a}B^j\exp(ja/(AB))
 \le3e^{1/8}A^{2a}B^j .
 \label{eq:gnd-order-bound}
\end{align}
The last line uses $\binom{j}{k}\le j^k/k!$, $a!/(a-k)!\le a^k$, $j\le2m$, $a\le Km$, and $AB\ge16 C_q^2K^2m^2$.
By inserting the result into the inequality~\eqref{eq:gnd-csordered}, we obtain the coefficient $\sqrt{3e^{1/8}}<3$ and the power $m+j/2=2m-d$ of $B$.
This proves the inequality~\eqref{eq:ground-mixed} by descending induction.

\subsection{Momentum and energy moments}

Let $P_r=\langle p^{2r}\rangle$.
The commutator of a bond touching $i$ with $p^r$ is proportional to $\phi_j p^{r-1}$, which commutes with $p^r$. Hence, the double commutator in Eq.~\eqref{eq:ground-gap} receives only the onsite potential contribution.
By applying the normal-ordering formula underlying Eq.~\eqref{eq:gnd-normalorder} twice, first to $[q^k,p^r]$ and then to $[[q^k,p^r],p^r]$, we obtain
\begin{align}
 [q^k,p^r]
 &=\sum_{u=1}^{\min(k,r)}
   \ii^u\binom{r}{u}\frac{k!}{(k-u)!}\,
   p^{r-u}q^{k-u},
   \nonumber\\
 [[q^k,p^r],p^r]
 &=\sum_{\substack{1\le u,v\le r\\ u+v\le k}}
   \ii^{u+v}\binom{r}{u}\binom{r}{v}
   \frac{k!}{(k-u-v)!}\,
   p^{2r-u-v}q^{k-u-v}.
 \label{eq:gnd-double}
\end{align}
In Eq.~\eqref{eq:ground-gap}, $[p^r,[H,p^r]]=-[[V_i(q),p^r],p^r]$.
For a monomial with $k\le2M$, we bound each term in Eq.~\eqref{eq:gnd-double} in absolute value and write $d=u+v$. Then, $2\le d\le\min(k,2r)$, the coefficient in
Eq.~\eqref{eq:gnd-double} has absolute value at most $C_Mr^d$, and $a=k-d\le Md$.
Thus, the inequality~\eqref{eq:ground-mixed} applies with $m=r$ and $K=M$.
By writing $C_A=4C_qM$, so that $A=C_A r$ and $B=\max(P_r^{1/(2r)},C_A r)$, we obtain
\begin{equation}
 C_M r^d|\langle p^{2r-d}q^{k-d}\rangle|
 \le3C_M r^d(C_A r)^{k-d}B^{2r-d}
 \le C r^{2M}B^{2r-2}.
\end{equation}
For fixed $M$, there are only a bounded number of terms.
By combining the preceding double-commutator estimate with Eq.~\eqref{eq:ground-gap} and applying the inequality~\eqref{eq:gnd-force} to $p^r\psi$, we obtain
\begin{equation}
 cP_{r+1}
 \le(C+E_*)P_r+Cr^{2M}B^{2r-2}.
 \label{eq:gnd-prec}
\end{equation}
Here, we discarded the nonnegative term $c\langle p^r|q|^{2M}p^r\rangle$.
Let $z=P_r^{1/(2r)}$.
If $z\le C_A r$, then $z\le C_A r^M$.
Otherwise, $B=z$, and scalar moment monotonicity gives $P_{r+1}\ge z^{2r+2}$.
By dividing the inequality~\eqref{eq:gnd-prec} by $z^{2r-2}$, we obtain
\begin{equation}
 cz^4\le(C+E_*)z^2+Cr^{2M},
\end{equation}
and hence $z\le Cr^{M/2}$.
In either case, because $M\ge2$, we obtain the bound needed below:
\begin{equation}
 \langle p^{2r}\rangle^{1/(2r)}
 \le C_pr^M .
 \label{eq:gnd-pmom}
\end{equation}

It remains to combine the inequalities~\eqref{eq:ground-field} and \eqref{eq:gnd-pmom} into a bound on the energy moment without raising an operator inequality to a power. We use the ordering argument of Lemma~19 in the Supplementary Information of Ref.~\cite{Area}. We fix $s$ and measure the field and the momentum in units of their typical sizes $s$ and $s^M$, writing $\hat q=q/s$ and $\hat p=p/s^M$. These operators satisfy $[\hat q,\hat p]=\ii\,s^{-(M+1)}$, and
\begin{equation}
 \frac{h_i}{s^{2M}}=\mu_i\hat p^2+\sum_{k=0}^{2M}v_{i,k}s^{k-2M}\hat q^k+\frac{c_i}{s^{2M}} ,
 \label{eq:gnd-rescaled}
\end{equation}
where the sum of the absolute values of the coefficients is bounded uniformly in $s$. For $0\le r\le s$, we expand $(h_i/s^{2M})^r=\sum_{a,b}c^{(r)}_{a,b}\hat q^a\hat p^b$ with all the fields to the left of the momenta. Only exponents with $a+Mb\le2Mr$ occur. To pass from $r$ to $r+1$, we multiply by Eq.~\eqref{eq:gnd-rescaled} from the left and reorder the momentum term using
\begin{equation}
 \hat p^2\hat q^a=\hat q^a\hat p^2-2\ii\,s^{-(M+1)}a\,\hat q^{a-1}\hat p
 -s^{-2(M+1)}a(a-1)\hat q^{a-2} .
\end{equation}
From $a\le2Ms$, we have $as^{-(M+1)}\le2M$, and the reordering multiplies the sum of the absolute values of the coefficients by at most $(1+as^{-(M+1)})^2\le(1+2M)^2$. Hence, $\sum_{a,b}|c^{(s)}_{a,b}|\le C^s$, with $a\le2Ms$ and $b\le2s$ in every term. For each term, the Cauchy--Schwarz inequality and the inequalities~\eqref{eq:ground-field} and \eqref{eq:gnd-pmom} give
\begin{equation}
 |\langle\hat q^a\hat p^b\rangle|
 \le\langle\hat q^{2a}\rangle^{1/2}\langle\hat p^{2b}\rangle^{1/2}
 \le\left(\frac{C_qa}{s}\right)^a\left(\frac{C_pb^M}{s^M}\right)^b\le C^s ,
 \label{eq:gnd-ordered-term}
\end{equation}
where a factor with a zero exponent is read as one. The Schwartz regularity of $\psi$ justifies these algebraic identities in the eigenstate. By summing over the terms and multiplying by $s^{2Ms}$, we obtain the inequality~\eqref{eq:ground-energy}, which completes the proof for eigenstates. Because $\hat q$ and $\hat p$ are scaled separately, the bound has the exponent $2M$ in the inequality~\eqref{eq:ground-energy}.

Let $\rho$ be a stationary density matrix supported in $[E_0,E_0+E_*]$.
In finite volume, this spectral subspace is finite dimensional. Here, $\rho$ commutes with $H$, and hence it can be diagonalized within the eigenspaces of $H$ and is a convex combination of normalized eigenstates in this
interval.
The constants in the inequality~\eqref{eq:ground-energy} are uniform over these eigenstates, and hence by taking the convex combination, we obtain the same bound for $\operatorname{tr}(\rho h_i^s)$.
Thus, the condition~\eqref{eq:initial-moment} holds with $\kappa=2M$ for these stationary states, including ground states, without a spectral-gap assumption.

\end{document}